\documentclass[a4paper,11pt]{article}
\ifdefined\pdfminorversion\pdfminorversion=7\fi
\usepackage[T1]{fontenc}
\usepackage[utf8]{inputenc}
\usepackage{lmodern}
\usepackage{jheppub}
\usepackage{mathtools}
\usepackage{microtype}
\usepackage{booktabs,array,multirow,caption}
\usepackage{enumitem}
\usepackage{needspace}
\usepackage{placeins}
\usepackage[table]{xcolor}
\definecolor{muted}{gray}{0.32}
\usepackage{diagbox}
\allowdisplaybreaks[1]
\setlist[itemize]{leftmargin=1.8em,itemsep=2pt,topsep=4pt}
\makeatletter
\renewcommand\paragraph{\@startsection{paragraph}{4}{\z@}%
  {-2.75ex \@plus -1ex \@minus -.2ex}%
  {1.1ex \@plus .2ex}%
  {\normalfont\normalsize\bfseries}}
\renewcommand*\l@paragraph{\@dottedtocline{4}{7.0em}{4.6em}}
\makeatother
\hypersetup{pdftitle={Goal zero in MC@NLO: here we are},
            bookmarksnumbered=true}

\def\beq{\begin{equation}}
\def\eeq{\end{equation}}
\def\beqn{\begin{eqnarray}}
\def\eeqn{\end{eqnarray}}
\def\abs#1{\left|#1\right|}
\newcommand\as{\alpha_{\scriptscriptstyle S}}

\newcommand\clH{{\mathbb H}}
\newcommand\clS{{\mathbb S}}
\newcommand\clW{{\mathbb W}}
\newcommand\clF{{\mathbb F}}
\newcommand\meas{\chi}
\newcommand\phsp{d\phi}
\newcommand\phspnpo{\phsp_{n+1}}
\newcommand\Phsp{\Phi}
\newcommand\Phspnpo{\Phsp^{(n+1)}}
\newcommand\ep{\epsilon}
\newcommand\ord{{\cal O}}

\newcommand\kt{k_{\scriptscriptstyle T}}
\newcommand\pt{p_{\scriptscriptstyle T}}
\newcommand{\ptcut}{p_{\scriptscriptstyle\rm T}^{(cut)}}
\newcommand{\ptgen}{p_{\scriptscriptstyle\rm T}^{(gen)}}
\newcommand{\ptdef}{p_{\scriptscriptstyle\rm T}^{(\rm def)}}
\newcommand{\Cdef}{C^{\rm def}}
\newcommand\sigmaH{\sigma^{(\clH)}}
\newcommand\sigmaS{\sigma^{(\clS)}}
\newcommand\sigmaDH{\sigma^{(\Delta,\clH)}}
\newcommand\sigmaDS{\sigma^{(\Delta,\clS)}}
\newcommand\sigmaDHS{\sigma^{(\Delta,\clH+\clS)}}
\newcommand\sigmaB{\sigma^{(B)}}
\newcommand\sigmaV{\sigma^{(V)}}
\newcommand\sigmaE{\sigma^{({\rm NLO},E)}}
\newcommand\sigmaC{\sigma^{({\rm NLO},c)}}
\newcommand\sigmaMC{\sigma^{({\rm MC})}}
\newcommand{\evH}{\clH}
\newcommand{\evS}{\clS}
\newcommand{\F}{\mathcal F}
\newcommand{\K}{\mathcal K}
\newcommand{\KH}{\K^{(\evH)}}
\newcommand{\KS}{\K^{(\evS)}}
\newcommand{\FMC}{\mathcal F}
\newcommand{\FN}{\mathcal F_{\text{MC@NLO}}}
\newcommand{\FD}{\mathcal F_{\text{MC@NLO-}\Delta}}
\newcommand{\FDr}{\mathcal F_{\text{MC@NLO-}\rho}}
\newcommand{\Drmatch}{MC@NLO-$\rho$}
\newcommand{\comb}{\evH+\evS}

\newcommand{\Dmatch}{MC@NLO-$\Delta$}
\newcommand{\density}[2]{\frac{d#1}{d#2}}
\newcommand{\Splain}{\Sigma^{(\evS)}}
\newcommand{\Stot}{\Sigma^{(\Delta,\evS)}}

\newcommand{\Sc}{\mathcal S}
\newcommand{\mc}{\mathrm{MC}}
\newcommand{\nlo}{\text{MC@NLO}}
\newcommand{\nd}{\text{MC@NLO-}\Delta}

\newcommand{\Rf}{R_{\mathrm{fin}}}
\newcommand{\sigs}{\Sigma^{(\Delta,\clS)}}
\newcommand{\dels}{\delta^{(\Delta,\clS)}}
\newcommand{\hardshower}[1]{\F(\K^{(\clH)}(z;#1);u)}
\newcommand{\twoshower}[1]{\F(\K^{(\clH)}(x;#1,#1);u)}
\newcommand{\fromshower}[2]{\frac{d\sigma_{#1}^{(\clS\to\clH)}}{d #2}}
\newcommand{\aaa}{Nn}
\newcommand{\bbb}{Ny}
\newcommand{\ccc}{Yn}
\newcommand{\ddd}{Yy}
\newcommand{\qR}{q_{\rm R}}
\newcommand{\rR}{r_{\rm R}}

\def\ptz{p_{\scriptscriptstyle T0}}
\def\densSrho#1{\density{\Sigma^{(\rho,\clS)}(#1)}{\phi_n}}
\def\mgBorn{\varsigma^{(\mathrm B)}}
\def\mgVC{\varsigma^{(\mathrm V,c)}}
\def\mgW{\varsigma^{(\rho,\mathbb W)}}
\def\mgF{\varsigma^{(\rho,\mathbb F)}}
\def\mgSud{\Delta^{(\mathrm{MG})}}
\def\mgSudSq#1{\big[\mgSud(#1)\big]^2}
\def\mgReal{\varsigma^{(\mathrm{NLO},E)}}
\def\mgPaired{\overline{\varsigma}^{(\mathrm{NLO},E)}}
\def\mgMCcase#1{\varsigma^{(\mathrm{MC},#1)}}
\def\mgMC{\mgMCcase{\mathrm{\ccc}}}
\def\mgCt{\varsigma^{(\mathrm{NLO},\mathrm{ct})}}
\def\mgOmega{\Omega^{(\mathrm{NLO},E)}}

\DeclareRobustCommand{\tthreecode}{\texttt{T3~Code}}

\newsavebox{\RhoBox}
\newenvironment{intextblock}[1]{%
  \par\addvspace{\intextsep}%
  \begin{lrbox}{\RhoBox}%
    \begin{minipage}{\linewidth}%
      \captionsetup{type=#1}%
      \centering
}{%
      \par
    \end{minipage}%
  \end{lrbox}%
  \noindent\makebox[\linewidth][c]{%
    \ifdim\dimexpr\ht\RhoBox+\dp\RhoBox\relax>.98\textheight
      \resizebox*{!}{.98\textheight}{\usebox{\RhoBox}}%
    \else
      \usebox{\RhoBox}%
    \fi}%
  \par\addvspace{\intextsep}%
}

\title{Goal zero in MC@NLO: here we are}

\author[a]{Stefano Frixione,}
\author[b]{Valentin Hirschi}

\affiliation[a]{INFN, Sezione di Genova, Via Dodecaneso 33, I-16146, 
Genoa, Italy}
\affiliation[b]{
  Institute of Theoretical Physics,
  University of Bern,
  Hochschulstrasse 4,
  3012 Bern, Switzerland
}

\emailAdd{Stefano.Frixione@cern.ch}
\emailAdd{valentin.hirschi@unibe.ch}

\abstract{
We present MC@NLO-$\rho$, a new matching technique for combining NLO
fixed-order computations with parton shower simulations. It builds on
the existing MC@NLO-$\Delta$ method, and reduces the fraction of
negative-weight events to a negligible level, in conjunction with
other ${\mathbb S}$-event minimisation techniques such as folding.  We
find less than one percent of negative-weight events for all the $2\to
2$ and $2\to 3$ processes we have investigated.  Exceptions are
processes with final-state jets in their definitions, where that
fraction is a few per cent for $\pt^{\min}(j)\simeq 20$~GeV at the
LHC, only to decrease very rapidly with $\pt^{\min}(j)$. The
FxFx-merged samples which we have considered, namely
$W+\{0,1,2\}$~jets and $t\bar{t}+\{0,1\}$~jets, feature a fraction of
negative weights equal to about $0.07\%$ and $0.5\%$, respectively.  }

\keywords{NLO matching, MC@NLO}

\begin{document}
\maketitle

\section{Introduction\label{sec:introduction}}
Simulations of high-energy processes are an essential component
of modern experimental physics, where they play crucial roles in
the planning of scientific programs, in the analyses (e.g.~to
compute acceptance corrections), and in helping quantify the conclusions
of such analyses -- comparisons with theoretical predictions, measurements
of fundamental parameters, definitions of exclusion limits for theories
beyond the Standard Model -- see e.g.~refs.~\cite{Buckley:2011ms,
Campbell:2022qmc}. With the constant increase of the sheer quantity
of experimental measurements, Monte Carlo (MC) simulations have
been forced to improve not only their intrinsic precision, in order to
match that of the data, but also their predictive capabilities,
in order to have a solid understanding of what is under control and
what is not, should experiments find an unexpected feature.

The canonical way to increase the precision of simulations is that of
including as much theoretical information as possible in MC programs.
Such information is invariably derived from perturbation
theory, and is relevant to various aspects of the latter, of which two are
predominant. Namely, the logarithmic accuracy of parton
showers~\cite{Dasgupta:2020fwr,vanBeekveld:2022ukn,vanBeekveld:2024wws,
Hamilton:2023dwb,vanBeekveld:2025lpz,Dasgupta:2018nvj,Bewick:2019rbu},
through which one aims at improving the description of the bulk of
the cross sections, for example the shape in the vicinity of its
peak; or the accuracy of the underpinning expansion in the coupling
constant of the theory (most often the strong coupling), which targets
improvements relevant to both absolute total rates, and large-scale,
small-statistics corners of the accessible phase space~\cite{Frixione:2002ik,
Nason:2004rx,Frixione:2007vw,Hamilton:2013fea,Hoche:2014uhw,Monni:2019whf,
Jadach:2015mza}. These two aspects can, and generally do, co-exist.

Here we focus on the latter type of improvements. From an MC viewpoint,
perturbative results beyond the leading-order (LO) ones have a very
annoying characteristic; namely, they are not positive definite, in
spite of the positivity of the cross sections they are expected to predict.
Generally, it is impossible to exploit such positivity before accumulating
weights in a histogram, or propagating events through a detector
simulation. This is unpleasant since, if $f$ denotes the fraction of
negative weights in a sample of $N$ events with identical weights (in
absolute value), the statistical power of such a sample is equivalent
to that of a sample of
\beq
N(1-2f)^2
\label{fcost}
\eeq
positive-only events. This formula quantifies the obvious fact that
a sample describing a strictly positive distribution and with as many
negative-weight as positive-weight events is worthless, and this remains
true unless $f$ is significantly different from $1/2$.

Reducing $f$ to the largest extent possible is our
goal~\cite{Frederix:2023hom,Frederix:2026qsf,Beccatini:2026jdh,
Shyamsundar:2025nzn,Shyamsundar:2025mfw,Nason:2021xke,Frederix:2020trv}
in this paper, in the context of the MC@NLO~\cite{Frixione:2002ik} matching
method. We remind the reader that the philosophy of MC@NLO, and of its more
recently proposed variant, \Dmatch~\cite{Frederix:2020trv}, is that of
increasing the precision of its predictions without compromising its
predictive power: results have the accuracy of either the underlying
parton shower, or the underlying NLO matrix elements, in their
respective regions of dominance -- no effects are allowed which
perturbatively would be associated with coefficients whose numerical
values were sharply different from unity.

In this work we adhere to this principle, whereby we propose a new
matching prescription, that we call \Drmatch\ and which we derive
from \Dmatch. In spite of this constraint, we show that \Drmatch\
for all practical purposes returns events which are positive-definite.
An important fact to bear in mind is that events are {\em not} guaranteed
to have positive weights -- this is a feature which arises naturally
as a consequence of a well-behaved perturbation series.
In essence, we reshuffle the contributions to the \Dmatch\
cross section so as to combine, before unweighting, the first
emissions off $\clS$ events with $\clH$ events. We consider
several ways of addressing the complications that arise in
the presence of multiple singularity sectors, and present an
automated implementation of \Drmatch\ in
MadGraph7~\cite{Argyropoulos:2026dte}. An added benefit of the
close relationship with \Dmatch\ is the possibility of employing
\Drmatch\ in the generation of FxFx-merged
samples~\cite{Frederix:2012ps}.

The idea of exploiting the first shower emission off $\clS$ events
to compensate negative $\clH$-event contributions also underlies
the ARCANE reweighting technique~\cite{Shyamsundar:2025nzn,Shyamsundar:2025mfw}
and the matching prescription of ref.~\cite{Nason:2021xke}
(see also ref.~\cite{Che:2026mep}).
A distinctive feature of \Drmatch\ is that such a compensation
emerges from an exact rearrangement of the \Dmatch\ cross section.
We shall discuss the similarities and differences between these
approaches in sect.~\ref{sec:rho:comparison}.

Another crucial fact to bear in mind is that we now live in a world
in which machines are incomparably better than us at writing computer
codes. By design, we therefore delegated from the very beginning the
implementation of \Drmatch\ in MadGraph7, for which we have trusted
a variety of AI agents; but we have firmly maintained the ownership
of the ideas that constitute its foundations. Ultimately, we believe
that a code written by a machine is not inherently more suspicious
than one written by us; probably, the contrary. Regardless, we
trade any form of understanding of the AI-written code for a robust
procedure of checks, to which we invite the community as well, through
making our detailed results publicly available -- this is detailed
in sect.~\ref{sec:public}.

This work is organised as follows: in sect.~\ref{sec:AI:alt} we
discuss our approach towards the usage of AI. In sect.~\ref{sec:toy}
we reconsider the original MC@NLO toy model, which we exploit in
sect.~\ref{sec:MCDR} to define our new matching prescription \Drmatch\
in this context. Since the model is too simple to accommodate some
features which are essential to understanding what happens in QCD, in
sect.~\ref{sec:toy2} we extend the model in a minimal way, and
discuss its implication for the construction of \Drmatch. We 
deal with the porting of toy-model \Drmatch\ to QCD in
sect.~\ref{sec:qcd:CD}, and we present actual QCD results in
sect.~\ref{sec:res}. We finally give our conclusions in sect.~\ref{sec:concl}.

\section{Public results and codes\label{sec:public}}
The code implementing the \Drmatch\ method presented in
this work is publicly available at
\url{https://github.com/MadGraphTeam/madGraph7/tree/mcatnlo\_rho},
and relies on a mildly customised {\tt Pythia8} shower fork available
at \url{https://github.com/ValentinHirschi/pythia8/tree/mcatnlo\_deltar}.
A consolidation of \Drmatch\ into the official MadGraph7 release is
planned, together with further refinements of the method---such as
generating the first emission directly from the parton shower and
implementing the full conditional-shower structure
(sects.~\ref{sec:qcd:combine} and~\ref{sec:impl}), as well as
replacing folding with the machine learning techniques of
ref.~\cite{Beccatini:2026jdh} (sect.~\ref{sec:MMr}).
Readers can explore the differential distributions, numerical tables
and validation studies in the interactive benchmark viewer at
\url{https://mcatnlo-rho.pages.dev}. In particular, the exhaustive
list of settings for the \Drmatch\ method is available at
\url{https://mcatnlo-rho.pages.dev/papers/MCatNLO-rho-settings.pdf}.
The Zenodo DOI for a self-contained copy of the viewer and its
underlying data is
\href{https://doi.org/10.5281/zenodo.25571734}{\texttt{10.5281/zenodo.25571734}}.
The online results may change as the simulations are refined. The
curated numerical results quoted in this paper are authoritative and
take precedence in the event of a discrepancy.

\section{The role of AI in this work\label{sec:AI:alt}}

Agentic AI workflows have played a substantive role throughout this
project, predominantly for implementation and large-scale numerical
validation. When we prompted AI models to explore ways of reducing
negative weights in MC@NLO, the seed of one of the ideas which have
led to \Drmatch\ was already present. However, it was buried in awkward
language alongside several other proposals and directions that were neither
relevant nor fruitful.  That idea was also not novel to the authors,
although they never worked it out in the context of MC@NLO.  This is
perhaps the most important takeaway: AI proved helpful in ideation by
facilitating discussions between the authors, and floating the most
promising directions, enabling us to formalise and test them far more
rapidly and efficiently than we had managed on our own.  Regarding the
follow-up work of completing MC@NLO-$\rho$ implementation inside
MadGraph7~\cite{Argyropoulos:2026dte}, and executing the numerical
benchmarking campaigns using a mix of coding agents, it will surprise
no one at this point that agentic performance was truly super-human.

This experience highlights the difference between \emph{answering a
question} and \emph{coming up with it}. Current models are already
capable of genuine ideation, as well as rapid code and text
generation; what remains most conspicuously lacking is the judgement
needed to tell what matters from what does not, i.e. ``research
taste''. Our role as researchers was therefore sifting the sound
physical core out of noisy or awkwardly phrased early proposals,
recasting it into a clean, transparent formalism
(sects.~\ref{sec:toy}--\ref{sec:qcd:CD}), forcing the emphasis onto
the decisive mechanisms, and pushing for iterative refinement wherever
an argument or construction fell short. The same role governed the
numerical programme: selecting the benchmark processes that genuinely
stress-test the method, insisting on targeted investigations of
specific observables and edge cases, diagnosing discrepancies, and
deciding which solutions met our physics standards.

\begin{figure}[tbp]
  \centering
  \includegraphics[width=\textwidth]{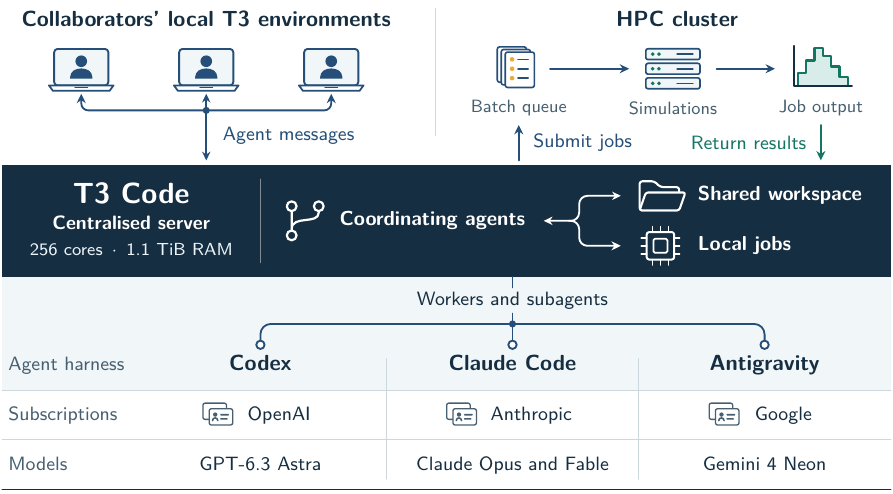}
  \caption{Organisation of the work with \tthreecode. We paired the authors'
    local environments with a central server, where coordinating agents
    assigned tasks to their workers and subagents across several models
    and subscriptions. We ran short tests and small simulations locally
    on the server. For larger campaigns, agents submitted jobs directly
    to the high-performance computing (HPC) cluster and retrieved the
    results for validation. The central server has two 128-core AMD EPYC
    9754 processors, about $1.1\,\mathrm{TiB}$ of RAM and two NVIDIA A30 GPUs.}
  \label{fig:t3-architecture}
\end{figure}

Despite the generalist nature of modern agents, extracting the maximum
value from their work still requires particular attention and effort
dedicated to the organisation of their workflow.  For this work, we
rely on \tthreecode~\cite{t3code}, whose multi-environment
architecture is illustrated schematically in
fig.~\ref{fig:t3-architecture}.  Collaborators pair their local
\tthreecode\ environments with a centralised \tthreecode\ server,
allowing for the coordination of agents across machines to exchange
instructions, drafts, figures, and validation findings directly. The
key advantages of this construction are:
\begin{enumerate}
\item \emph{Shared sessions across researchers}. Prompting used to be
        a solo activity, but collaborative agentic research within a
        group is more productive; it distributes the steering of the
        agents and it keeps everybody up to date with the latest
        results.
  \item \emph{Multi-account load balancing}. AI subscriptions and their
        subsidies are essential in making agentic fundamental research viable,
        and \tthreecode\ excels at coordinating multiple accounts.
  \item \emph{Multi-harness support}. Frontier companies constantly trade
        first place in model performance. In the last month alone, we saw
        Gemini 4 Neon, GPT-6.3 Astra and Claude Opus 5.6 come on top of each
        other successively. We therefore greatly benefit from \tthreecode's
        ability to work seamlessly with all three native harnesses.
  \item \emph{Remote processing}. The remote central server we use has a
        lot of resources available, 256 cores and 1.1 TiB of RAM. This ensures
        that all agentic sessions run constantly and uninterrupted. It also
        ensures fast agentic command executions, compilation and local
        testing.
  \item \emph{High-Performance-Computing steering}. The central server
        has direct access to the login node of our local cluster, so that
        agents can autonomously launch and monitor many concurrent jobs for
        steering production runs and heavy validation experiments. This is
        important as resources of the central server must remain available to
        serve agentic commands, compilation and local tests.
  \item \emph{Cross-thread and cross-machine
          communication}. \tthreecode\ offers the possibility for agentic
        threads to communicate with each other, regardless of their
        environment or host. This unique capability allows for efficient
        orchestration of the research and implementation.
\end{enumerate}
Rapid ideation and code production do not remove the need for expert
supervision, and agentic workflows are most trustworthy when their
outputs are subjected to criteria independent of the agents that
produced them. We rely on iterative rounds of specification,
inspection, and correction, anchored by exact identities and
independent physical cross-checks rather than by line-by-line manual
authorship of the generated source code.

In the present work, our supervision takes three complementary forms:
\begin{itemize}
\item \emph{Exact analytic foundations and internal invariants.}
        Before porting \Drmatch\ to QCD, the matching conditions,
        shower starting scales, positivity properties, and
        generation-cut behaviour were established analytically in the
        one- and two-singularity toy models of
        sects.~\ref{sec:toy}--\ref{sec:toy2}.  In the MadGraph7
        implementation (sect.~\ref{sec:impl}), the code verifies the
        local normalisation identity of eq.~(\ref{mg:norm}) on every
        Monte Carlo draw against the folded NLO estimate of
        eq.~(\ref{mg:nlo}), ensuring that event splitting and Poisson
        trial averaging preserve the underlying NLO weight by
        construction.
  \item \emph{Cross-section benchmarks.}  For unmerged processes
        without light jets at Born level, we checked the inclusive
        rate after showering against a separate fixed-order NLO
        calculation in MadGraph7. For those with light jets at Born
        level, we also tested the jet acceptance by comparing the
        cross sections from \Drmatch\ and the original MC@NLO
        implementation with identical jet cuts after showering.
  \item \emph{Differential and physical validation.}  For each process,
        a curated selection of $\ord(20)$ kinematical distributions
        sensitive to both resummation and hard NLO effects were
        compared against ordinary MC@NLO, \Dmatch, and fixed-order NLO
        where applicable. Residual differences do not necessarily
        invalidate the method, but they must be traced back to their
        physical origin (sect.~\ref{sec:res}).  This is one
        particular area where human expertise and judgement were
        important in deciding what is acceptable, worth investigating
        deeper or needs fixing. We stress however that agents were
        invaluable in very quickly tracing back the origin of
        particular features within the complicated simulation
        environment that is \Drmatch.
\end{itemize}
These tests do not constitute a formal proof of the codebase, but
together they subject the AI-written implementation to strict,
independent physics constraints. To enable further scrutiny by the
community, our detailed validation results are made publicly
available as noted in sect.~\ref{sec:public}.

\begin{figure}[tbp]
  \centering
  \includegraphics[width=\textwidth]{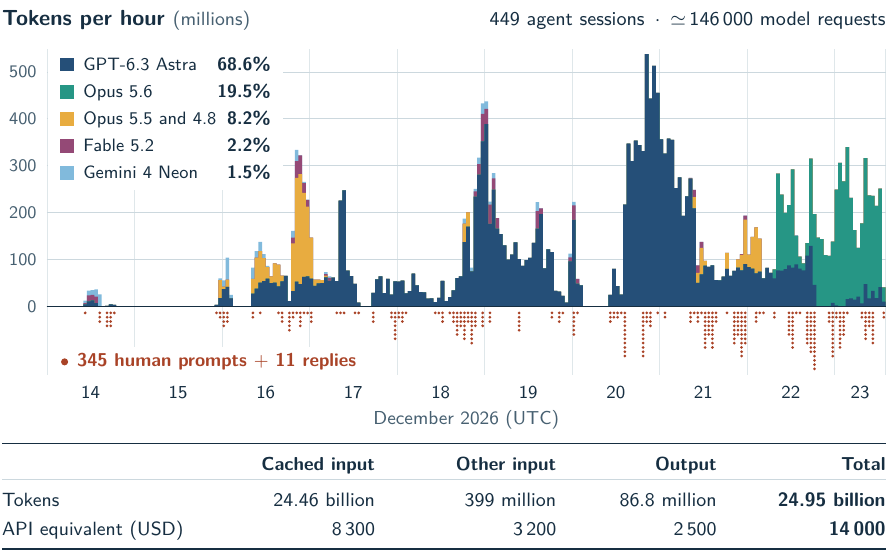}
  \caption{AI use from the initial exploration of negative event weights
    to the preparation of this paper, up to Dec. 23, 2026.
    Each dot below the axis represents a human prompt or a reply to
    an agent's question. The input cache served $98.4\%$ of input tokens.
    The dollar amounts estimate the cost of the recorded usage at standard
    API prices on that date.}
  \label{fig:ai-usage}
\end{figure}

Figure~\ref{fig:ai-usage} summarises the metered agent activity
reconstructed from local session records from inception of the project
to the time of writing this work. This covers the initial exploratory 
phase on negative-weight reduction, which lasted
13 sessions, and the remaining ones attending to
implementation, validation, simulation management and editorial
assistance.  Human interaction over this window consisted of 345
direct prompts and 11 replies to agent questions, driving
approximately 146,000 recorded model requests.
The cutoff date of Dec. 23 marks the point at which
most of the work was completed.

In total, the recorded sessions consumed about 25 billion input tokens
($98.4\%$ cached) and 86.8 million output tokens, including recorded
internal reasoning. A variety of models were involved, but predominantly
GPT-6.3 Astra ($68.6\%$) since Claude Opus~5.6 was only made available
in the last days of this work. Evaluated at standard published API
prices on 23 December 2026\footnote{Standard API pricing tables
  consulted on 23 December 2026.} (including cache writes where
reported), this recorded model mix and cache usage correspond to an
equivalent value of approximately USD~14000, with cache reads
accounting for $59\%$ of that figure.  This highlights once more the
crucial role that AI subscription subsidies (that can reach up to a
factor of a hundred) play in making this type of research viable.  We therefore
regret the decision of the Swiss National Science Foundation,
which supports VH, to refuse to cover those computing costs from
allocated grant funding.

\section{The MC@NLO toy model\label{sec:toy}}
Here, we revisit the toy model first introduced in ref.~\cite{Frixione:2002ik}.
In view of its further generalisation later on, we write it with only a
few very minor formal differences w.r.t.~the original one. In particular, in
ref.~\cite{Frixione:2002ik} the Born and virtual cross sections, differential
in the radiation variable $x$ (upon which such matrix elements do {\em not} 
depend), had been associated with the singular region $x=0$, by multiplying
them by $\delta(x)$. Here, we choose instead to spread them flatly in
the whole radiation space. Explicitly, we write the Born, virtual, and
real matrix elements as follows:
\beqn
\frac{d\sigmaB}{dx}&=&B\,,
\label{toyB1}
\\
\frac{d\sigmaV}{dx}&=&a\left(\frac{CB}{2\ep}+V\right)\,,
\label{toyB2}
\\
\frac{d\sigmaE}{dx}&=&
a\left(\frac{CB}{x}+R_{\rm fin}(x)\right),
\label{toyB3}
\eeqn
with $a$ the coupling constant, $C$ a Casimir, and $R_{\rm fin}(x)$ a
regular and finite function in the whole \mbox{$x\in [0,1]$} range;
we use $d=4-2\ep$, as in ref.~\cite{Frixione:2002ik}. 
Introducing the collinear counterterm as well
\beq
\frac{d\sigmaC}{dx}=a\,\frac{CB}{x}\,,
\label{toycollct}
\eeq
it is straightforward to show that any IR-safe observable $O(x)$,
equal to $O_B$ at the Born level, eventually chosen to be $O_B=O(0)$,
is such that
\beqn
\frac{d\sigma_{{\rm NLO}}}{dO}(\bar{O})&=&
\int_0^1 dx\Bigg[\delta(O(x)-\bar{O})\frac{d\sigmaE}{dx}
-\delta(O(0)-\bar{O})\frac{d\sigmaC}{dx}
\nonumber\\*&&\phantom{aaaaa}
+\delta(O_B-\bar{O})\left(B+aV\right)\Bigg]\,.
\label{dsdO}
\eeqn
We next introduce the toy Monte Carlo (MC) which will be matched to
the NLO cross section above, which also features minor differences
w.r.t.~that of ref.~\cite{Frixione:2002ik}. We denote by $z_0>0$
the shower cutoff, and the shower starting scale by $x_M(x)\geq z_0$,
with $x$ a photon energy, obtained by an emission from the
hard matrix element (hard photon). The photons obtained from the MC
are labelled according to their ordering in energy:
\beq
 x_M(x)>z_1>\cdots>z_n>z_0,\qquad z_{n+1}\equiv z_0 .
 \label{eq:ordering}
\eeq
The so-called $\clH$- and $\clS$-event configurations specify the
hard-photon energy and the shower starting scale, thus:
\beqn
\KH(x)&\equiv&\KH(x;x_M(x))=\{x,x_M(x)\},\qquad
\KS=\{\varnothing;1\},
\label{eq:states}
\\
x_M(x)&=&x\quad(x>0),
\label{eq:scale}
\eeqn
where $\varnothing$ denotes an absent hard photon. 
The Sudakov, i.e.~the non-emission probability of the theory is
\beq
\Delta(z_1,z_2)=\exp\left[-aC\int_{z_1}^{z_2}
d\omega\,\frac{Q(\omega)}{\omega}\right],
\label{eq:sudakovs-a}
\eeq
with $Q(z)$ a regular function
\beq
0\le Q(z)\le 1\,,\;\;\;\;\;\;
Q(0)=1\,.
\eeq
Strictly speaking, the integral in eq.~(\ref{eq:sudakovs-a}) should be
computed in the range
\beq
\max(z_0,z_1)\le\omega\le z_2\,.
\eeq
We extend $\Delta(z_1,z_2)$ to zero for $z_1<z_0$ and to one for $z_1>z_2$.
Thus the matching factor vanishes below the cutoff, while the
probability of no emission down to it is $\Delta(z_0,z_2)$.
For the sake of brevity henceforth we shall ignore the restrictions
on the integration range due to the cutoff; one should bear in mind
that what may appear as a potential divergence is actually regulated
by the cutoff. Likewise, we shall systematically ignore contributions
due to the cutoff region \mbox{$[0,z_0]$} -- physically, this is
equivalent to neglecting power-suppressed long-distance effects.
Successive no-emission probabilities obey
\beq
 \Delta(z_3,z_2)\Delta(z_2,z_1)=\Delta(z_3,z_1),\qquad z_3\leq z_2\leq z_1 ,
 \label{eq:composition}
\eeq
whence the probability for zero emissions, and the ordered density for exactly
$n$ emissions, read as follows~\cite{Frixione:2002ik}:
\beqn
 P_0(\K(x))&=&\Delta(z_0,x_M(x)),
 \label{eq:pzero}\\
 P_n(z_1,\ldots,z_n;\K(x))
 &=&a^n\Delta(z_0,x_M(x))\,\Theta(x_M(x)-z_1)
 \prod_{i=1}^n\frac{CQ(z_i)}{z_i}\Theta(z_i-z_{i+1}).
 \label{eq:pn}
\eeqn
It is straightforward to prove, by direct integration and explicit
summation of the resulting series, that the MC defined in this
way is unitary.

These probabilities are then employed to define the shower generator.
This can be written as a functional of arbitrary sources, which returns
the expectation value for any combination of such sources over the
set of shower histories. Explicitly:
\beq
 \FMC(\K(x);u)=\sum_{n=0}^{\infty}\FMC^{(n)}(\K(x);u),
 \label{eq:sum}
\eeq
where the $0$- and $n$-emissions ($n\ge 1$) contributions are:
\beqn
 \FMC^{(0)}(\K(x);u)&=&u(x)\Delta(z_0,x_M(x)),
 \label{eq:fzero}
 \\
 \FMC^{(n)}(\K(x);u)&=&u(x)\int_0^1d z_1\cdots\int_0^1d z_n\,
 P_n(z_1,\ldots,z_n;\K(x))\prod_{i=1}^n u(z_i).
 \label{eq:fnint}
\eeqn
By setting all sources equal to unity the generating functional is
identically equal to one -- that is again the proof of unitarity.
Conversely, by $n$ functional derivatives at $x_i$ we obtain the probability
densities $P_n$ computed at $x_i$ after setting the sources equal to
zero, except that of the hard photon, to be set equal to one.
In general, the generating functional
is the integral transform of \mbox{$\prod_{i=1}^n u(z_i)$} with kernels
$P_n$. We point out that, for practical reasons, a source $u(x)$ has
also been included to account for the (external) presence of a
hard photon. A direct computation leads to:
\beqn
 \FMC(\K(x);u)&=&u(x)\Delta(z_0,x_M(x))
 \sum_{n=0}^{\infty}\frac{a^n}{n!}
 \left[\int_{z_0}^{x_M(x)}d z_1\,\frac{CQ(z_1)}{z_1}u(z_1)\right]^n 
 \label{eq:series}
 \\
 &=&u(x)\exp\left[aC\int_{z_0}^{x_M(x)}
 d z_1\,\frac{Q(z_1)}{z_1}\big[u(z_1)-1\big]\right].
 \label{eq:exponential}
\eeqn
In particular, $\FMC(\K(x);1)=1$. With the scale assignment of
eq.~(\ref{eq:scale}), the two showers are
\beqn
 \FMC(\KH(z);u)&=&u(z)\exp\left[aC\int_{z_0}^{z}d z_1\,
              \frac{Q(z_1)}{z_1}\big[u(z_1)-1\big]\right],
	      \label{eq:fh}
	      \\
 \FMC(\KS;u)&=&\exp\left[aC\int_{z_0}^{1}d z_1\,
              \frac{Q(z_1)}{z_1}\big[u(z_1)-1\big]\right].
	      \label{eq:fs}
\eeqn
The generating functional helps one define the Monte Carlo
counterterms, needed for MC@NLO matching:
\beqn
 B\,\big[\mathcal F(\KS;u)-1\big]
 &=&\int_{z_0}^1 dx\,
 \frac{d\sigmaMC}{dx}[u(x)-1]+\ord(a^2)\,.
\label{eq:first-order}
\\
 \frac{d\sigmaMC}{dx}&=&aCB\,\frac{Q(x)}{x}.
\label{eq:mc-terms}
\eeqn
With these results, we can write the MC@NLO~\cite{Frixione:2002ik}
generating functional:
\beqn
 \FN[u]&=&\int_0^1 dx\,\FMC(\KH(x);u)\density{\sigmaH}{x}
 +\FMC(\KS;u)\,\Splain,
 \label{GFNLO}
 \\
 \Splain&=&\int_0^1 dx\,\density{\sigmaS}{x},
 \label{eq:Sidef}
 \eeqn
 having introduced the $\clH$- and $\clS$-event short-distance
 cross sections:
 \beqn
 \density{\sigmaH}{x}&=&\density{\sigmaE}{x}-\density{\sigmaMC}{x}
 =a\left[R_{\rm fin}(x)+CB\frac{1-Q(x)}{x}\right],
 \label{eq:H}
 \\
 \density{\sigmaS}{x}&=&
 \density{\sigmaMC}{x}+B+aV-\density{\sigmaC}{x}
 =B+aV+aCB\,\frac{Q(x)-1}{x}.
 \label{eq:S}
\eeqn
We point out that usually the quantity in eq.~(\ref{eq:Sidef}) is
introduced only in the context of folding. Here, it does not necessarily
imply that folding is employed; rather, it is a shorthand notation
for the integral which appears on the r.h.s.~of that equation,
which may be done on the fly numerically. Regardless of this, we
remind the reader that this manner of writing the $\clS$-event cross
section, and the possibility of a subsequent folding, stems from the
fact that while such a cross section has support in the $(n+1)$-body
phase space, its associated kinematics is $n$-body.
The \Dmatch~\cite{Frederix:2020trv} generating functional
follows from eq.~(\ref{GFNLO}):
\beqn
 \FD[u]&=&\int_0^1 dx\,\FMC(\KH(x);u)\density{\sigmaDH}{x}
 +\FMC(\KS;u)\,\Stot,
 \label{GFDNLO}
 \\
 \Stot&=&\int_0^1 dx\,\density{\sigmaDS}{x},
 \label{eq:SiDdef}
 \eeqn
where
 \beqn
 \density{\sigmaDH}{x}&=&
 \left[\density{\sigmaE}{x}-\density{\sigmaMC}{x}\right]\Delta(x,1)
 \\*
 &=&a\left[R_{\rm fin}(x)+CB\frac{1-Q(x)}{x}\right]\Delta(x,1),
 \label{eq:DH}
 \\
 \density{\sigmaDS}{x}&=&
 \density{\sigmaMC}{x}\Delta(x,1)+B+aV-\density{\sigmaC}{x}+
 \density{\sigmaE}{x}\left[1-\Delta(x,1)\right]
 \\*
 &=&B+aV+aCB\,\frac{Q(x)-1}{x}\,\Delta(x,1)+
a\,R_{\rm fin}(x)\left[1-\Delta(x,1)\right].
\label{eq:DS}
\eeqn

\section{The \Drmatch\ prescription\label{sec:MCDR}}
The cancellation of NLO double-counting in both MC@NLO and \Dmatch\
stems from eq.~(\ref{eq:first-order}); in essence, when $\clS$ events
are showered, the $\ord(a)$ emission emerging\footnote{Or not emerging;
an analogous inclusive cancellation mechanism occurs within the
$\clS$-event cross section, due to the lack of radiation governed by
the Sudakov form factor.} from the Born matrix elements cancels the MC
counterterm contribution to the $\clH$-event cross section, i.e.~the
terms proportional to $-d\sigmaMC/dx$ in
eqs.~(\ref{eq:H}) and~(\ref{eq:DH}).
The fundamental difference between the MC@NLO and \Dmatch\ $\clH$-event
cross sections is that the two terms in the former are separately
divergent in the soft and collinear limits, whereas they are separately
{\em convergent} in the latter case, thanks to the damping provided by the
Sudakov form factor.

This suggests that if a shower can be told to function as usual, bar
for its $\ord(a)$ emission(s), in \Dmatch\ one could employ such a
shower in the $\clS$-event cross section, and remove {\em analytically}
the terms which prevent NLO double-counting from occurring, strictly
(i.e.~to all orders) without modifying the \Dmatch\ cross section.
This removal is expected to be beneficial for reducing the fraction
of negative weights, for the obvious reason that it turns the
$\clH$-event cross section into a positive-definite quantity
at the NLO.

We call \Drmatch\ the prescription associated with the strategy we have
just described. We stress again that it simply consists in a suitable
reshuffling of contributions to the \Dmatch\ cross section, which thus
constitutes its basis. This is because it ultimately turns out that
one can work with un-modified MC parton showers\footnote{Still,
modern MCs can be forced to discard emissions selectively.}.
We shall describe in the following the procedure which leads one
from \Dmatch\ to \Drmatch. We do so in the context of the toy model
introduced in sect.~\ref{sec:toy}, lest technicalities obscure the
fundamental mechanisms involved. While this toy-model approach is
sufficient to understand the underlying ideas, it cannot describe
some complications inherent to the QCD case. We shall therefore
repeat the exercise later, by extending the toy model in such a
way as to preserve its simplicity and at the same time capture
the essence of the difficulties one faces in QCD.
This will be sufficient for the translation of the toy-model
results to fully-fledged QCD to be straightforward.

\subsection{Constrained parton shower\label{sec:CGF}}
In this section, we manipulate the shower generating functionals
in order for them to be compliant with the strategy outlined above.
We denote the generating functional of \Drmatch{} by $\FDr$.
The Sudakov form factor and the individual \Dmatch\ weights in
eqs.~(\ref{eq:DH}) and~(\ref{eq:DS}) are unchanged.

Starting from an $\clS$-event kinematical configuration, one final-state
photon is obtained by means of exactly one shower emission. We therefore
decompose eq.~(\ref{eq:sum}) in the following way:
\beqn
 \FMC(\KS;u)&=&\FMC^{(1)}(\KS;u)+\FMC^{(\ne 1)}(\KS;u),
 \label{eq:splitS}
 \\
 \FMC^{(1)}(\KS;u)&=&a\Delta(z_0,1)
 \int_{z_0}^{1}d z\,\frac{CQ(z)}{z}u(z),
 \label{eq:oneS}
 \\*
&=&
 \int_{z_0}^{1}d z\,a\frac{CQ(z)}{z}\Delta(z,1)\,
             \FMC^{(0)}(\KH(z);u).
 \label{eq:one-to-zero}
\\
 \FMC^{(\ne 1)}(\KS;u)&=&\FMC^{(0)}(\KS;u)+\Delta(z_0,1)
 \sum_{n=2}^{\infty}\frac{a^n}{n!}
 \left[\int_{z_0}^1d z_1\,\frac{CQ(z_1)}{z_1}u(z_1)\right]^n
 \label{eq:otherS}
 \\
 &=&\Delta(z_0,1)\left\{\exp\left[aC\int_{z_0}^1d z_1\,
 \frac{Q(z_1)}{z_1}u(z_1)\right]
  -a\int_{z_0}^1d z_1\,\frac{CQ(z_1)}{z_1}u(z_1)\right\},
 \label{eq:otherSclosed}
 \\
 \FMC^{(0)}(\KS;u)&=&\Delta(z_0,1).
 \label{FMCH0}
\eeqn
where we have denoted by $z$ the energy of the hard photon, and
in order to arrive at eq.~(\ref{eq:one-to-zero}) we have exploited
eq.~(\ref{eq:fzero}). Equation~(\ref{eq:splitS}) achieves the desired
splitting of $\clS$-event-initiated showers into a single-photon
emission term, plus all the rest (namely, either zero or at least two
photons). In an analogous manner, in the case of showers initiated by
$\clH$-event configurations, a single final-state photon requires
zero shower emissions. We therefore write
\beqn
\FMC(\KH(z);u)&=&\FMC^{(0)}(\KH(z);u)+\FMC^{(\geq1)}(\KH(z);u),
\label{eq:splitH}
\\
 \FMC^{(\geq1)}(\KH(z);u)&=&\FMC^{(0)}(\KH(z);u)
 \left\{\exp\left[aC\int_{z_0}^{z}d
 z_1\,\frac{Q(z_1)}{z_1}u(z_1)\right]-1\right\}.
 \label{splitHh}
\\
 \FMC^{(0)}(\KH(z);u)&=&u(z)\Delta(z_0,z).
 \label{eq:zeros}
\eeqn
An alternative, and equivalent, way to look at this is the following.
Suppose the shower emits a photon of energy $z$ from an $\clS$-event
kinematical configuration, thus creating an $\clH$-event configuration.
The continuation of the former shower, and a shower which begins from
the latter configuration, produce identical results. The exact relationship
between the two can be established by looking at a given photon
multiplicity $n$. One obtains:
\beq
 \FMC^{(n+1)}(\KS;u)=\int_{z_0}^1d z\,
          a\frac{CQ(z)}{z}\Delta(z,1)\,\FMC^{(n)}(\KH(z);u),
 \label{eq:recursion}
\eeq
which can be proven directly by using eq.~(\ref{eq:fnint}).
By summing both sides of eq.~(\ref{eq:recursion}) over $n\ge 0$
we arrive at:
\beq
 \FMC(\KS;u)-\FMC^{(0)}(\KS;u)=
   \int_{z_0}^1d z\,a\frac{CQ(z)}{z}\Delta(z,1)\,\FMC(\KH(z);u),
 \label{eq:fullrec}
\eeq
whereas by restricting the sum to $n\ge 1$ we obtain:
\beq
 \FMC^{(\ne 1)}(\KS;u)-\FMC^{(0)}(\KS;u)=
  \int_{z_0}^1d z\,a\frac{CQ(z)}{z}\Delta(z,1)\,
              \FMC^{(\geq1)}(\KH(z);u).
 \label{eq:rest}
\eeq

\subsection{Toy \Drmatch\label{sec:toyDR}}
A final-state photon with energy $z$ can therefore be obtained by
means of either eq.~(\ref{eq:one-to-zero}) or eq.~(\ref{eq:zeros}).
The shower generator $\FMC^{(0)}(\KH(z);u)$ can thus be factored out
of both contributions. By neglecting power-suppressed effects its
coefficient, obtained by replacing eqs.~(\ref{eq:splitS})
and~(\ref{eq:splitH}) into eq.~(\ref{GFDNLO})
(with $x\to z$ there), reads as follows:
\beqn
\frac{d\sigmaDHS}{dz}&:=&
\frac{d\sigmaDH}{dz}+aC\frac{Q(z)}{z}\Delta(z,1)\Stot
\nonumber
\\*
&=&
\frac{d\sigmaE}{dz}\Delta(z,1)+
aC\frac{Q(z)}{z}\Delta(z,1)\left(\Stot-B\right).
\label{dSDHS}
\eeqn
It is manifest that the two terms on the r.h.s.~of this equation
are of $\ord(a)$ and $\ord(a^2)$, respectively, and the former is
positive-definite. As far as the latter is concerned, its explicit
expression is:
\beqn
&&aC\frac{Q(z)}{z}\Delta(z,1)\left(\Stot-B\right)=
a^2C\frac{Q(z)}{z}\Delta(z,1)
\nonumber
\\*&&\phantom{aaa}\times
\int_0^1 d\omega
\left[V+R_{\rm fin}(\omega)\big(1-\Delta(\omega,1)\big)-
            CB\frac{1-Q(\omega)}{\omega}\Delta(\omega,1)\right],
\eeqn
whose IR-finiteness is explicit. After some trivial algebra,
eq.~(\ref{GFDNLO}) becomes:
\beqn
\FDr[u]&=&
 \int_{z_0}^1d z\,
  \FMC^{(0)}(\KH(z);u)\,\frac{d\sigmaDHS}{dz}
  \nonumber
 \\*
 &+&\int_{z_0}^1d z\,\FMC^{(\geq1)}(\KH(z);u)\,
 \density{\sigmaDH}{z}
  \nonumber
 \\*
 &+&\FMC^{(\ne 1)}(\KS;u)\,\Stot,
 \label{eq:onephoton}
\eeqn
where we have again systematically neglected power-suppressed effects.
It must be stressed that, in this toy model, we have the identity
\beq
\FDr[u]=\FD[u]
\label{DReqD}
\eeq
valid to all orders. In other words, strictly speaking the generating
functionals for \Dmatch\ and \Drmatch\ coincide. However, their
short-distance cross sections are very different from one another,
and this has profound implications for the respective fractions
of negative weights.

Equation~(\ref{eq:onephoton}) can be cast in a different form, which
is best suited to straightforward running. One can employ either
eq.~(\ref{eq:splitH}) and eq.~(\ref{eq:rest}) in eq.~(\ref{eq:onephoton}),
or eq.~(\ref{eq:fullrec}) directly in eq.~(\ref{GFDNLO}) to obtain:
\beqn
 \FDr[u]&=&
 \int_{z_0}^1 dz\,\FMC(\KH(z);u)\,\density{\sigmaDHS}{z}
\nonumber \\
 &+&\FMC^{(0)}(\KS;u)\,\Stot,
 \label{eq:allphoton}
\eeqn
where now only standard (i.e.~unrestricted) showers appear.

The equivalent expressions for the generating functional for \Drmatch\
of eqs.~(\ref{eq:onephoton}) and~(\ref{eq:allphoton}) give one different
physical insights into the behaviour of this matching prescription.
However, from the viewpoint of implementation, it appears that
the latter is the one that should lead to the larger reduction of
the fraction of the negative weights. This is because while neither
of the two short-distance cross sections is guaranteed to be positive,
they most likely are, since both {\em may} give negative contributions
only as subleading terms in the coupling constant (of $\ord(a^2)$ and
$\ord(a)$, respectively), with the leading terms positive by construction,
being equal to the unsubtracted (but damped by the Sudakov) real matrix
elements and the Born matrix elements, respectively. Furthermore,
kinematically we expect eq.~(\ref{eq:allphoton}) to be dominated by
the first term, since the shower component of the second one is just
the Sudakov form factor. We point out that these two terms at the
hard-process level have $\clH$- and $\clS$-event kinematics. It is
therefore remarkable that, contrary to all of its previous implementations,
this version of MC@NLO is expected to be vastly dominated by
$\clH$ events.

We conclude this section by observing that the \Drmatch\ generating
functionals given above are not the most general possible, owing to
the choice of the shower scale $x_M(x)=x$ made in eq.~(\ref{eq:scale}).
Such a choice is particularly convenient, because it orders {\em all}
photon emissions, i.e.~including the hard-matrix element one, in the
same ordering variable as the shower. While physically sensible,
this setting may be too restrictive in the case of QCD, where typically
one tries and respect as much as possible a shower-dictated ordering,
but hardly in an exact manner. Because of this, we now reconsider the
derivation of the generating functional for a generic $x_M(x)$.

The kinematic configurations are still given by eq.~(\ref{eq:states}),
with $x_M(x)$ in general not equal to that of eq.~(\ref{eq:scale}).
Equation~(\ref{eq:fh}) is modified only minimally:
\beq
 \FMC(\KH(z,x_M(z));u)=u(z)\exp\!\left[
  aC\int_{z_0}^{\max\{z_0,x_M(z)\}}d z_1\,
  \frac{Q(z_1)}{z_1}\big[u(z_1)-1\big]\right].
 \label{eq:genericreal}
\eeq
As far as $\clS$ events are concerned, the starting scale there is
equal to one, and there is no hard emission; therefore, the shower
ordering is the only one which matters, and the analogue of
eq.~(\ref{eq:fullrec}) is:
\beq
 \FMC(\KS;u)-\FMC^{(0)}(\KS;u)=
   \int_{z_0}^1d z\,a\frac{CQ(z)}{z}\Delta(z,1)\,\FMC(\KH(z;z);u),
 \label{eq:genericfirst}
\eeq
Inserting eq.~\eqref{eq:genericfirst} in eq.~(\ref{GFDNLO})
we obtain the integrand
\beq
 \FMC(\KH(z;x_M(z));u)\,\density{\sigmaDH}{z}
 +aC\frac{Q(z)}{z}\Delta(z,1)\,\FMC(\KH(z;z);u)\,\Stot.
 \label{eq:twoorigins}
\eeq
We then add and subtract the second term of eq.~(\ref{eq:twoorigins}) with
$\KH(z;z)$ replaced by $\KH(z;x_M(z))$. The coefficient of
$\FMC(\KH(z;x_M(z));u)$ is then precisely eq.~(\ref{dSDHS}).
Putting everything back together, and neglecting power-suppressed
terms, we obtain the generalisation of eq.~(\ref{eq:allphoton}):
\beqn
 \FDr[u]&=&
 \int_{z_0}^1 dz\,\FMC(\KH(z;x_M(z));u)\,\density{\sigmaDHS}{z}
\nonumber \\*
 &+&\FMC^{(0)}(\KS;u)\,\Stot
\nonumber \\*
 &+&\Stot\int_{z_0}^1d z\,aC\,\frac{Q(z)}{z}\Delta(z,1)
\nonumber \\*
 &&\times\Big[\FMC(\KH(z;z);u)-\FMC(\KH(z;x_M(z));u)\Big].
 \label{eq:generic}
\eeqn
The extra term w.r.t.~the form of eq.~(\ref{eq:allphoton}) (which
duly vanishes with the choice of eq.~(\ref{eq:scale})) is responsible
for compensating the breaking of the shower ordering by the
hard-photon emission, and is such that eq.~(\ref{DReqD}) is still
fulfilled for any $x_M(x)$. While this is not necessarily true in
the toy model, where extreme scale choices are admitted, in the QCD
analogue of this formula one should try to minimise the impact
of this additional term.

\subsection{Positivity\label{sec:pos1}}
Define:
\beqn
\dels&=&\frac{\sigs}{B}-1
\nonumber\\*
&=&\frac{a}{B}
\int_0^1 d\omega
\left[V+R_{\rm fin}(\omega)\big(1-\Delta(\omega,1)\big)-
            CB\frac{1-Q(\omega)}{\omega}\Delta(\omega,1)\right].
\label{delsdef}
\eeqn
Since $0\le Q(z)\le1$, $Q(z)=1+\ord(z)$, and $\Rf$ is bounded,
the integral in eq.~(\ref{delsdef}) stays bounded as $a\to0$. Thus
$\dels=\ord(a)$ without expanding the Sudakov factor.
Using eq.~(\ref{dSDHS}), eq.~(\ref{eq:allphoton}) becomes:
\beqn
 \FDr[u]&=&
 \int_{z_0}^1 dz\,\FMC(\KH(z);u)\,\Delta(z,1)\left[
\frac{d\sigmaE}{dz}+aCB\frac{Q(z)}{z}\dels\right]
\nonumber \\
 &+&\FMC^{(0)}(\KS;u)\,B\Big[1+\dels\Big].
\label{eq:allphoton2}
\eeqn
The positivity conditions of this generating functional are
therefore the following ones:
\beqn
\frac{\sigs}{B}\equiv 1+\dels&\ge&0,
\label{one:sign1}
\\
\frac{d\sigmaE}{dz}+aCB\frac{Q(z)}{z}\dels&\ge&0.
\label{one:sign2}
\eeqn
Since $\dels=\ord(a)$, for either of eqs.~(\ref{one:sign1})
and~(\ref{one:sign2}) to be violated one needs (barring accidental
zeros)
\beq
\abs{\dels}\sim\frac{1}{a}\,a\,,
\eeq
and eq.~(\ref{delsdef}) does not exhibit any clear mechanism for
this to happen. It is therefore quite likely that $\FDr[u]$ stays
positive. Moreover, we point out that in the IR limit
\beq
\frac{d\sigmaE}{dz}\;\stackrel{z\to 0}{\longrightarrow}\;a\,\frac{CB}{z}\,,
\;\;\;\;\;\;\;\;
Q(z)\;\stackrel{z\to 0}{\longrightarrow}\;1\,,
\eeq
and therefore eq.~(\ref{one:sign2}) coincides with eq.~(\ref{one:sign1}).

One must bear in mind that eq.~(\ref{eq:allphoton}) is valid for
$x_M(z)=z$. For any other choice, eq.~(\ref{eq:generic}) must
be employed. This differs from eq.~(\ref{eq:allphoton}) by the
rightmost term on the r.h.s., which we rewrite thus:
\beqn
 \delta\FDr[u]&=&
 \Stot\int_{z_0}^1d z\,aC\,\frac{Q(z)}{z}\Delta(z,1)
\nonumber \\*
 &&\times\Big[\FMC(\KH(z;z);u)-\FMC(\KH(z;x_M(z));u)\Big].
 \label{eq:delFrG}
\eeqn
Since for any $\K(x)$ we have the unitarity constraint
\beq
\FMC(\K(x);1)=1\,
\eeq
which stems directly from eqs.~(\ref{eq:fzero}) and~(\ref{eq:fnint}),
$\delta\FDr[u]$ must feature contributions of either sign (since
unitarity corresponds to summing over all such contributions), except
when $x_M(z)=z$, where it vanishes. It therefore appears convenient
to study a formal expansion of the scale around such a value. One
starts by setting
\beq
x_M(z)=z+\delta x(z)\,,\;\;\;\;\;\;\;
z_\lambda=z+\lambda\delta x(z)\,.
\eeq
From eq.~(\ref{eq:genericreal}), we then obtain, for any $q>z_0$:
\beq
 \frac{\partial}{\partial q}\hardshower{q}
 = aC\,\frac{Q(q)}{q}\,[u(q)-1]\,\hardshower{q},
\label{one:evolution}
\eeq
whence, by integrating from $z$ to $z+\delta x(z)$, one has
the {\em exact} result:
\beqn
 \delta\FDr[u]&=&\Stot\,(aC)^2\int_{z_0}^1 dz\delta x(z)\,
 \frac{Q(z)}{z}\Delta(z,1)
\nonumber\\*
 &&\quad\times\int_0^1d\lambda\,
 \frac{Q(z_\lambda)}{z_\lambda}\,[1-u(z_\lambda)]\,\hardshower{z_\lambda}
\label{one:interval}
\\*&=&
\Stot\,(aC)^2\int_{z_0}^1 dz\Bigg[\delta x(z)\,
 \left(\frac{Q(z)}{z}\right)^2\Delta(z,1)
\nonumber\\*
 &&\quad\times
 [1-u(z)]\,\hardshower{z}+\ord\left(\frac{\delta x(z)^2}{z^2}\right)\Bigg].
\label{one:interval2}
\eeqn
Note that only in passing from eq.~(\ref{one:interval}) to
eq.~(\ref{one:interval2}) have we assumed $|\delta x(z)|\ll z$
and a smooth source with $u(0)=1$, so that $[1-u(z)]/z$ stays
finite in the soft limit.
This shows that the additional term in eq.~(\ref{eq:generic}) w.r.t.~the
generating functional in eq.~(\ref{eq:allphoton}) is suppressed by a
relative $\ord(a^2)$. We therefore expect it to not affect in a major
way the expected positivity of \Drmatch. Still, eq.~(\ref{one:interval2})
also shows that the coupling-constant hierarchy can be spoiled by
potentially large coefficients stemming from scale choices which
drastically modify the shower-variable ordering. This is an aspect
to which one should pay attention in QCD.

\subsection{Generation cuts\label{sec:cuts}}
Certain processes, and most notably those which feature jets at
the Born level, are ill-defined unless one imposes cuts that
screen the cross section from unregulated singularities. For
example, in two-jet production, the transverse momenta of the
two partons which appear at the LO must be bounded from below,
in order to prevent the corresponding tree-level matrix elements
from having $t$-channel divergences. Generically, the cuts that
render a computation feasible are called generation cuts, in order
to distinguish them from the cuts applied in an analysis (which
are dictated by the physics one wants to study, but are not
necessary for performing computations).

In the context of MC@NLO, generation cuts pose a peculiar problem.
$\clH$ and $\clS$ events have $(n+1)$- and $n$-body kinematics,
respectively. However, the kinematics assigned to an event do not
suffice to determine which generation cuts to apply. Consider, for
example, the MC counterterms, which enter the two short-distance
cross sections with opposite signs (see eqs.~(\ref{eq:H})
and~(\ref{eq:S})). At $\ord(a)$ the first emission off the Born
cancels the $\clH$-event MC counterterm, while the expansion of
the non-emission probability multiplying the Born cancels the
$\clS$-event MC counterterm. Thus, the same $n$-body generation
cuts must be applied to the Born and to both MC counterterms.

Let $C_n$ and $C_{n+1}$ be the values, either zero or one, of the internal
cut function $C$ on the projected Born and real configurations, respectively:
\beq
 C_{n+1}=C(\KH)\,,\qquad
 C_n=C(\KS)\,.
\eeq
At a given phase-space point denote by $R$ and $M$ the real-emission
density and the full MC counterterm in a common measure, with
the sector and colour-flow indices understood.
For unmerged samples the contributions of $R$ and $M$ to the
$\clH$- and $\clS$-event weights in the MadGraph7 implementations
of MC@NLO and \Dmatch\ read symbolically as follows:
\beq
  H=\Delta\left(C_{n+1}R-C_n M\right),\qquad
  S=(1-\Delta)C_{n+1}R+\Delta C_n M\,.
  \label{eq:internal-cuts}
\eeq
Here $\Delta=1$ gives the MC@NLO formula of eqs.~(\ref{eq:H})
and~(\ref{eq:S}), while in \Dmatch\ $\Delta$ is the Sudakov factor
of eqs.~(\ref{eq:DH}) and~(\ref{eq:DS})\footnote{There are additional
technical complications due to the use of a smooth ${\cal G}$ function
which is non-null close to the soft limit. Further details can be
obtained from ref.~\cite{Alwall:2014hca}.}.
In either case, if the projected Born fails the cuts, the code
skips the MC subtraction and leaves $\Delta=1$.
The Born and virtual contributions and the fixed-order
counterterms are proportional to $C_n$.

Thus, both cut functions enter the $\clH$ weight, but they act on
different terms. If the Born passes and the real configuration
fails, the contribution $-\Delta M$ survives and gives a negative
$\clH$ weight whenever $\Delta M>0$. The cut $C_{n+1}$ is not reimposed
on the event when unweighting. Conversely, if only the real
configuration passes, the full $R$ contributes to $\clH$. 

In \Drmatch\ one can impose further generation cuts {\em after}
combining the contributions of hard and shower origin. We call these
  {\em deferred cuts}\phantomsection\label{pg:dcuts} and denote the corresponding cut
function by $\Cdef$. We set $\Cdef(\K)=1$ if the complete event
with kinematics $\K$ passes the cuts and zero otherwise. In the
absence of deferred cuts $\Cdef\equiv1$.
For $\clH$ and $\clS$ events, respectively, we define
\beq
 \Cdef_{n+1}=\Cdef(\KH)\,,\qquad
 \Cdef_n=\Cdef(\KS)\,.
\eeq
In the one-singularity model, let $\Stot_C$ denote the integral
in eq.~(\ref{eq:SiDdef}) evaluated with the internal cuts described
above. With $B$ the Born weight before cuts and $R$ and $M$ as in
eq.~(\ref{eq:internal-cuts}), eqs.~(\ref{FMCH0}) and~(\ref{dSDHS}) give
\beq
 \begin{alignedat}{2}
 H_{\rm def}^{(\rho)}
   &=\Cdef_{n+1}\,\Delta\Big[
      \underbrace{C_{n+1}R-C_nM}_{\text{hard origin}}
      +\underbrace{\frac{M}{B}\,\Stot_C}_{\text{shower origin}}
      \Big]
   &\quad&\xrightarrow[C_{n+1}\to1]{C_n\to1}
     \Cdef_{n+1}\,\Delta\big[R+\dels M\big]\,,\\[3pt]
 S_{\rm def}^{(\rho)}
   &=\Cdef_n\,\Delta_0\,\Stot_C
   &&\xrightarrow[C_{n+1}\to1]{C_n\to1}
     \Cdef_n\,\Delta_0\,B\big[1+\dels\big]\,,
 \end{alignedat}
 \label{eq:deferred-cuts}
\eeq
where $\Delta=\Delta(z,1)$ and $\Delta_0=\Delta(z_0,1)$ for $C_n=1$.
For $C_n=0$ one has $\Delta=1$ and $\Stot_C=0$.
The rightmost sides of these equations show what happens when the
original generation cuts are passed by both the $n$ and $(n+1)$-body
configurations (including in the integral defining
$\Stot_C$), in order to make it clear that even
in this case $\Cdef$ is unchanged. Note that the same factor $\Cdef_{n+1}$
multiplies the contributions of hard and shower origin.
In particular, for $\Cdef_{n+1}=1$ and $\Cdef_n=0$ the contribution
of shower origin is retained in full. As we shall see in
sect.~\ref{sec:impl}, the internal cut $C_n$ on the underlying Born
configuration can still affect the probability of the first emission.

For an unmerged process with $m\ge1$ light jets at the Born level,
we typically employ a jet-reconstruction algorithm, and apply a
transverse-momentum lower bound on a pre-determined number of
reconstructed jets. This mechanism can define both the internal
and the deferred cuts. The default jet algorithm in MadGraph7 is
inclusive $\kt$~\cite{Catani:1993hr} with $R=0.7$. For its use
within generation cuts, see sects.~\ref{sec:impl} and~\ref{sec:res}.

As an alternative to simply imposing a $\pt$ cut, one may
consider the following generalisation of the asymmetric cuts of
ref.~\cite{Frixione:1997ks}. Let $X$ denote the remainder of the
Born final state, excluded from jet clustering, and order the jets
in decreasing $\pt$. For configurations with at least $m$ jets define
\beq
 q=\pt(j_m),\qquad
 r=\abs{\vec p_{\rm T}(X)+\sum_{i=1}^{m-1}\vec p_{\rm T}(j_i)}.
 \label{def:qr}
\eeq
Transverse momentum conservation implies $q=r$ at the Born level.
After infrared-safe jet reconstruction, require on both Born and
real-emission configurations
\beq
 q>p_0-\delta,\qquad \max(q,r)>p_0,
 \label{cut:real}
\eeq
with $0\leq\delta<p_0$. For dijet production $r=\pt(j_1)$
and $q=\pt(j_2)$, so that the two thresholds are $p_0$ and
$p_0-\delta$, respectively. For any $m$ the Born cut is $q>p_0$.
At real-emission level eq.~(\ref{cut:real}) adds to the symmetric
selection precisely the strip $p_0-\delta<\qR\leq p_0<\rR$,
with $\qR$ and $\rR$ the values of $q$ and $r$ computed with the
real-emission kinematics. In an unresolved limit $\qR$ and $\rR$
approach the same Born value. In the present paper, this asymmetric
cut has not been employed at generation.

We conclude by remarking that, irrespective of the details,
two sets of generation cuts adequate for the same measurement
must give compatible cross sections within the claimed accuracy.
The fractions of negative weights and the generation efficiencies
can nevertheless be quite different.

\section{A more realistic toy model\label{sec:toy2}}
As was originally shown in ref.~\cite{Frixione:2002ik} the toy model,
in all of its simplicity, provides one with a very good template
for constructing an actual MC@NLO in QCD, as well as semi-realistic
numerical simulations. However, there are a few aspects of a QCD MC@NLO
that the toy model is unable to describe. In particular, since we are
specifically interested in the reduction of negative weights, it has
been observed recently in refs.~\cite{Beccatini:2026jdh,Frederix:2026qsf}
that MC@NLO implementations based on the FKS subtraction
formalism~\cite{Frixione:1995ms,Frixione:1997np} receive a
potentially large contribution to the fraction of $\clS$-event negative
weights owing to the partitioning of the phase space in the so-called
FKS sectors. The motivation for such a partition lies in the fact that
any element of this partition has at most one collinear and one soft
singularity, whose subtractions become straightforward. However, this
feature is crucial in fixed-order calculations, where the structure
of the cross section is that of a mathematical distribution. In MC@NLO
the short-distance cross sections are regular functions; furthermore,
the $n$- and $(n+1)$-body contributions are separately integrable and
uncorrelated. Therefore, apart from importance sampling, the FKS partition
is not really necessary in MC@NLO, especially for $\clS$ events where
any importance sampling is not dictated by the radiation variables,
which are those that determine the partition. The bottom line is that
it appears to be beneficial to be able to sum the contributions due
to different FKS sectors {\em before} event unweighting; this point
is discussed in some detail in ref.~\cite{Beccatini:2026jdh}. Fortunately,
in MadGraph7~\cite{Argyropoulos:2026dte} an option has been
implemented~\cite{Frederix:2026qsf} to allow the user to do exactly
that.

A problem of similar nature has also to do with the FKS partition,
in the sense that it is underpinned by the ${\cal S}$-functions, i.e.~the
smooth functions which achieve the FKS partition -- each FKS sector
is determined by an ${\cal S}$-function. The parton shower MC knows
nothing about the FKS partition, and thus the ${\cal S}$-functions do
not enter the MC counterterms. However, they do enter the real matrix
elements, and in the difference of the latter minus the former may
kill the real-matrix element positive contribution, leaving one with
the negative subtraction terms. In ref.~\cite{Alwall:2014hca} an
amendment to the MC@NLO prescription has been proposed (see
eqs.~(2.124) and~(2.125) of that paper) which incorporates the
${\cal S}$-functions into the MC counterterms as well. The sum of the
MC counterterms at fixed real kinematics is unchanged.
This strategy has also been implemented~\cite{Frederix:2026qsf}
in MadGraph7, and is referred to as $\mathbf{kl}$-{\bf sum}.

Both the sum over FKS sectors (henceforth, {\bf FKS-sum}) and the $kl$-sum
are non-trivial only in the presence of multiple singularities; this
is the reason why the toy model of sect.~\ref{sec:toy} is not adequate
to discuss them and, because of that, we are led to introduce a second
toy model, which is almost as simple as the original one (it lives in one
dimension as well), but features two singularities rather than one.
We shall then associate an ${\cal S}$-function to each of these singularities,
and therefore we shall be able to define a toy \Drmatch\ with which
to test both FKS-sum and $kl$-sum.

\begin{table}[ht]
\centering
\renewcommand{\arraystretch}{1.35}
\begin{tabular}{c@{\;}c|cc}
 & & \multicolumn{2}{c}{
 $\overbrace{\makebox[2em]{No~}\makebox[2em]{~Yes}}
 ^{kl\text{-sum}}$} \\
\cline{2-4}
 \multirow{2}{*}{\rotatebox[origin=c]{90}{
 $\overbrace{\hspace{2.4em}}^{\text{FKS-sum}}$}}
 & \makebox[2em]{No} & \makebox[2em]{\aaa} & \makebox[2em]{\bbb} \\
 & Yes & \ccc & \ddd \\
\end{tabular}
\caption{Naming scheme for the four combinations that identify
variants of any MC@NLO-type prescription which we have
explored in this paper.\label{tab:names}}
\end{table}
Specifically, thus far the MC@NLO and \Dmatch\ are those of the original
papers, refs.~\cite{Frixione:2002ik,Frederix:2020trv} respectively. We now
want to implement their variants where either or both FKS-sum and
$kl$-sum are turned on. This gives us four possible combinations,
for which we employ the naming scheme shown in table~\ref{tab:names}.

\subsection{The two-singularity model\label{sec:toy2s}}
We work in the same radiation space as before, \mbox{$x\in [0,1]$},
and generalise eqs.~(\ref{toyB1})--(\ref{toyB3}) as follows:
\beqn
\frac{d\sigmaB}{dx}&=&B\,,
\label{eq:input-a}
\\
\frac{d\sigmaV}{dx}&=&a\left(\frac{(C_1+C_2)B}{2\ep}+V\right)\,,
\label{eq:input-b}
\\
\frac{d\sigmaE_i}{dx}&\equiv&
\Sc_i(x)\frac{d\sigmaE}{dx}=
a\Sc_i(x)\left(\frac{C_1B}{x}+\frac{C_2B}{1-x}+R_{\rm fin}(x)\right).
\label{eq:input-c}
\eeqn
The model has therefore two singularities, at $x=0$ and $x=1$,
with the hard region being \mbox{$x\sim 1/2$}. The leading behaviour
of real-matrix elements close to the singularities is dictated by
two generally different Casimirs $C_i$. The $\Sc_i$ are the
${\cal S}$-functions:
\begin{equation}
 \Sc_1(x)+\Sc_2(x)=1,\;\;\;\;
 \Sc_1(0)=\Sc_2(1)=1,\;\;\;\;
 \Sc_1(1)=\Sc_2(0)=0,\;\;\;\;
 0\le\Sc_i\le 1,
\label{eq:subtraction-a}
\end{equation}
which are assumed to be smooth.
With the generalisation of the collinear counterterm of
eq.~(\ref{toycollct}):
\beq
\frac{d\sigmaC}{dx}=a\,\frac{C_1B}{x}+a\,\frac{C_2B}{1-x}\,,
\label{toy2collct}
\eeq
eq.~(\ref{dsdO}) still formally holds for any IR-safe observable.

For a photon emitted at scale $z$, the emitting leg fixes its energy $x$:
\beqn
 &&\text{Leg 1}:\quad\quad x=z,
 \quad\quad\;\;\; z\to0\quad \Longrightarrow\quad x\to0,
 \\
 &&\text{Leg 2}:\quad\quad x=1-z,
 \quad z\to0\quad \Longrightarrow\quad x\to1.
\label{eq:coordinate}
\eeqn
Thus, here we can distinguish the shower ordering variable from
the photon energy. Since there are two different Casimirs associated
with the two legs, there will be two Sudakov form factors, the analogues
of that of eq.~(\ref{eq:sudakovs-a}):
\beqn
\Delta_1(z_1,z_2)&=&\exp\left[-aC_1\int_{z_1}^{z_2}
d\omega\,\frac{Q_1(\omega)}{\omega}\right],
\label{eq:sudakovs-a2}
\\
\Delta_2(z_1,z_2)&=&\exp\left[-aC_2\int_{z_1}^{z_2}
d\omega\,\frac{Q_2(\omega)}{\omega}\right],
\label{eq:sudakovs-b2}
\eeqn
with the functions $Q_i$ possibly implementing different shower
profiles and dead zones (this models e.g.~the radiation off
different flavour types). For the sake of symmetry, the shower
radiation space in this case is understood to be
\mbox{$z_0\le z\le 1-z_0$}. All shower integrals, including those
in the Sudakov factors, are restricted to the intersection of
the indicated range with this interval. An empty intersection
gives a vanishing integral. As before, $0\le Q_i\le1$ and
$Q_i(z)=1+\ord(z)$ as $z\to0$. We shall systematically ignore
power-suppressed contributions. The analogues of the
configurations of eq.~(\ref{eq:states}) have the following generic
structure:
\beq
 \K\equiv\KH(x;z_1^{\max},z_2^{\max})=
 \{x,z_1^{\max},z_2^{\max}\},
\qquad
 \KS=\{\varnothing,1,1\},
 \label{eq:initial-a}
\eeq
which allows one to set independently the shower initial conditions
for the two legs. In particular:
\beqn
 \KH_1(z)&=&\{z,x_{M1}(z),x_{M2}(1-z)\},
 \label{eq:initial-b}
 \\
 \KH_2(z)&=&\{1-z,x_{M2}(1-z),x_{M1}(z)\}.
 \label{eq:initial-c}
 \eeqn
The last two entries always refer to legs~1 and~2, respectively.
The function $x_{M1}$ sets the starting scale on the leg associated
with the hard emission, and $x_{M2}$ that on the other leg.
With two legs, the shower radiation patterns, and their interplay
with the hard radiation, are more complicated. We have the analogue
of eq.~(\ref{eq:fs}) for each of the two legs:
\beqn
 \mathcal F_1(z_1^{\max};u)&=&
 \exp\!\left[aC_1\int_0^{z_1^{\max}}\!dz\,
 \frac{Q_1(z)}{z}\big[u(z)-1\big]\right],
 \label{eq:generators-a}\\
 \mathcal F_2(z_2^{\max};u)&=&
 \exp\!\left[aC_2\int_0^{z_2^{\max}}\!dz\,
 \frac{Q_2(z)}{z}\big[u(1-z)-1\big]\right].
 \label{eq:generators-b}
\eeqn
We consider two possibilities: interleaved showers, where emissions from
the two legs compete against each other, with the hardest winning; and
showers that evolve independently from one another. In both cases, neither
leg changes the other's kernel or kinematics (bear in mind that at the
LL momentum conservation is not enforced) and they both can be shown
to give:
\beqn
 \mathcal F(\K;u)&=&u(x)\,\mathcal F_1(z_1^{\max};u)\,
 \mathcal F_2(z_2^{\max};u).
 \label{fullK}
 \\
 \mathcal F^{(0)}(\K;u)&=&
 u(x)\,\Delta_1(z_0,z_1^{\max})\,\Delta_2(z_0,z_2^{\max}).
 \label{eq:generators-d}
\eeqn
Therefore, showers stemming from $\clS$- and $\clH$-event
configurations can be written as follows:
\beqn
 \mathcal F(\KS;u)&=&
 \mathcal F_1(1;u)\mathcal F_2(1;u),
 \label{eq:born-a}
 \\
 \mathcal F(\KH_1(z);u)&=&
 u(z)\,\mathcal F_1(x_{M1}(z);u)\mathcal F_2(x_{M2}(1-z);u),
 \label{eq:real-a}
 \\
 \mathcal F(\KH_2(z);u)&=&
 u(1-z)\,\mathcal F_1(x_{M2}(1-z);u)\mathcal F_2(x_{M1}(z);u).
 \label{eq:real-b}
\eeqn
With this, we can compute the analogue of eq.~(\ref{eq:first-order}),
and find the MC counterterms which generalise that of
eq.~(\ref{eq:mc-terms}):
\beqn
 B\,\big[\mathcal F(\KS;u)-1\big]
 &=&\int_{z_0}^{1-z_0} dx\,
 \frac{d\sigmaMC_1}{dx}[u(x)-1]
 \nonumber\\*
 &+&\int_{z_0}^{1-z_0} dx\,
 \frac{d\sigmaMC_2}{dx}[u(x)-1]+\ord(a^2)\,,
\label{eq:first-order2}
\\
 \frac{d\sigmaMC_1}{dx}&=&aC_1B\,\frac{Q_1(x)}{x},\;\;\;\;\;\;\;
 \frac{d\sigmaMC_2}{dx}=aC_2B\,\frac{Q_2(1-x)}{1-x}.
\label{eq:mc-terms2}
\eeqn
The limits in eq.~(\ref{eq:first-order2}) apply to the expansion
of the shower. In the short-distance cross sections we use the
analytical expressions of eq.~(\ref{eq:mc-terms2}) over the entire
real phase space, so that the local cancellations at both endpoints
are preserved.

\subsection{Toy MC@NLO and \Dmatch{}\label{sec:toy2MCs}}
With this, we can obtain the MC@NLO generating functional, as has
been done in eq.~(\ref{GFNLO}):
\beqn
 \FN[u]&=&\int_0^1 dx\,\FMC(\KH_1(x);u)\density{\sigmaH_1}{x}
+\int_0^1 dx\,\FMC(\KH_2(1-x);u)\density{\sigmaH_2}{x}
\nonumber\\*\phantom{\int_0^1 dx}
 &+&
 \FMC(\KS;u)\,\Splain_1
 +\FMC(\KS;u)\,\Splain_2,
 \label{GFNLO2}
 \\
 \Splain_1&=&\int_0^1 dx\,\density{\sigmaS_1}{x},\;\;\;\;\;\;\;
 \Splain_2=\int_0^1 dx\,\density{\sigmaS_2}{x},
 \label{eq:Sidef2}
 \eeqn
 where
 \beqn
\density{\sigmaH_1}{x}&=&\Sc_1(x)\density{\sigmaE}{x}-\density{\sigmaMC_1}{x},
 \label{eq:H12}
 \\
\density{\sigmaH_2}{x}&=&\Sc_2(x)\density{\sigmaE}{x}-\density{\sigmaMC_2}{x},
\label{eq:H22}
 \\
 \density{\sigmaS_1}{x}&=&
 \density{\sigmaMC_1}{x}+\Sc_1(x)\left[B+aV-\density{\sigmaC}{x}\right],
 \label{eq:S12}
 \\
 \density{\sigmaS_2}{x}&=&
 \density{\sigmaMC_2}{x}+\Sc_2(x)\left[B+aV-\density{\sigmaC}{x}\right].
 \label{eq:S22}
\eeqn
By construction, this is a standard MC@NLO; therefore, according to
the naming scheme of table~\ref{tab:names}, it is a type-\aaa\ one.
We can proceed analogously for a type-\aaa\ \Dmatch, and obtain
its generating functional:
\beqn
 \FD[u]&=&\int_0^1 dx\,\FMC(\KH_1(x);u)\density{\sigmaDH_1}{x}
+\int_0^1 dx\,\FMC(\KH_2(1-x);u)\density{\sigmaDH_2}{x}
\nonumber\\*\phantom{\int_0^1 dx}
 &+&
 \FMC(\KS;u)\,\Stot_1
 +\FMC(\KS;u)\,\Stot_2,
 \label{GFDNLO2}
 \\
 \Stot_1&=&\int_0^1 dx\,\density{\sigmaDS_1}{x},\;\;\;\;\;\;\;
 \Stot_2=\int_0^1 dx\,\density{\sigmaDS_2}{x},
 \label{eq:SiDdef2}
 \eeqn
 where
 \beqn
\density{\sigmaDH_1}{x}&=&\Delta_1(x,1)\Delta_2(1-x,1)
\left[\Sc_1(x)\density{\sigmaE}{x}-\density{\sigmaMC_1}{x}\right],
 \label{eq:DH12}
 \\
\density{\sigmaDH_2}{x}&=&\Delta_1(x,1)\Delta_2(1-x,1)
\left[\Sc_2(x)\density{\sigmaE}{x}-\density{\sigmaMC_2}{x}\right],
\label{eq:DH22}
 \\
 \density{\sigmaDS_1}{x}&=&
 \Delta_1(x,1)\Delta_2(1-x,1)\density{\sigmaMC_1}{x}
 +\Sc_1(x)\left[B+aV-\density{\sigmaC}{x}\right]
 \nonumber\\*&&
 +\left(1-\Delta_1(x,1)\Delta_2(1-x,1)\right)\Sc_1(x)\frac{d\sigmaE}{dx},
 \label{eq:DS12}
 \\
 \density{\sigmaDS_2}{x}&=&
 \Delta_1(x,1)\Delta_2(1-x,1)\density{\sigmaMC_2}{x}
 +\Sc_2(x)\left[B+aV-\density{\sigmaC}{x}\right]
 \nonumber\\*&&
 +\left(1-\Delta_1(x,1)\Delta_2(1-x,1)\right)\Sc_2(x)\frac{d\sigmaE}{dx},
 \label{eq:DS22}
\eeqn
In eqs.~(\ref{GFNLO2}) and~(\ref{GFDNLO2}), {\em not} performing
FKS-sum implies treating (i.e.~integrating, unweighting, and so forth)
the short-distance cross sections with indices $i=1,2$ separately from
one another. Conversely, {\em not} performing $kl$-sum is equivalent
  to {\em not} attaching an ${\cal S}$-function to the MC counterterms.
We shall now proceed to modify the short-distance cross sections
to define generating functionals for types \bbb, \ccc, and \ddd\
as well. In practice, given that our primary interest here is \Drmatch,
we shall do so only for \Dmatch, knowing that the analogous modifications
to MC@NLO would follow trivially, if need be\footnote{Such manipulations
  are expected to reduce the number of negative weights in MC@NLO as well,
  although not as dramatically as for \Drmatch.}.

\subsection{Toy \Dmatch\ of types \bbb, \ccc, and \ddd\label{sec:toy2MCsBCD}}
Henceforth, for brevity we may denote by $\Delta(x)$
the product $\Delta_1(x,1)\Delta_2(1-x,1)$ common to the four
short-distance cross sections.

\vskip 0.2truecm
\noindent $\bullet~${\em From \aaa{} to \bbb{} with the $kl$-sum}
\par\noindent
At a given $x$ the two terms in eq.~(\ref{eq:mc-terms2}) describe
a photon of the same energy. The corresponding shower scales are
$x$ and $1-x$, respectively. We can therefore sum the two MC
counterterms at fixed $x$, and partition the result by means of
the same $\Sc$-functions as in eq.~(\ref{eq:input-c}). Denoting by
a hat the quantities obtained with the $kl$-sum, we make the
replacement
\beq
 \density{\sigmaMC_i}{x}\;\longrightarrow\;
 \density{\widehat\sigma_i^{(\mc)}}{x}
 =\Sc_i(x)\left[\density{\sigmaMC_1}{x}
                +\density{\sigmaMC_2}{x}\right],
 \qquad i=1,2.
 \label{two:kl}
\eeq
Thus, eqs.~(\ref{eq:DH12}) and~(\ref{eq:DH22}) become
\beqn
 \density{\widehat\sigma_1^{(\Delta,\clH)}}{x}&=&
 \Sc_1(x)\Delta(x)\left[\density{\sigmaE}{x}
 -\density{\sigmaMC_1}{x}-\density{\sigmaMC_2}{x}\right],
 \label{two:BH1}
 \\
 \density{\widehat\sigma_2^{(\Delta,\clH)}}{x}&=&
 \Sc_2(x)\Delta(x)\left[\density{\sigmaE}{x}
 -\density{\sigmaMC_1}{x}-\density{\sigmaMC_2}{x}\right].
 \label{two:BH2}
\eeqn
Making the same replacement in eqs.~(\ref{eq:DS12})
and~(\ref{eq:DS22}) we obtain, for $i=1,2$,
\beqn
 \density{\widehat\sigma_i^{(\Delta,\clS)}}{x}
 &=&\Sc_i(x)\Bigg[B+aV-\density{\sigmaC}{x}
 +\Delta(x)\left(\density{\sigmaMC_1}{x}+\density{\sigmaMC_2}{x}\right)
 \nonumber\\*&&\phantom{\Sc_i(x)\Bigg[}
 +\big(1-\Delta(x)\big)\density{\sigmaE}{x}\Bigg].
 \label{two:BS}
\eeqn
In particular, by virtue of eq.~(\ref{eq:subtraction-a}), both
sets of cross sections obey
\beq
 \density{\widehat\sigma_i^{(\Delta,\alpha)}}{x}
 =\Sc_i(x)\left[\density{\sigma_1^{(\Delta,\alpha)}}{x}
               +\density{\sigma_2^{(\Delta,\alpha)}}{x}\right],
 \qquad \alpha=\clH,\clS .
 \label{two:partition}
\eeq
For $\alpha=\clS$ the factor $\Sc_i(x)$ must be kept under the
integral in the analogue of eq.~(\ref{eq:SiDdef2}),
\beq
 \widehat\Sigma_i^{(\Delta,\clS)}
 =\int_0^1 dx\,\density{\widehat\sigma_i^{(\Delta,\clS)}}{x}
 =\int_0^1 dx\,\Sc_i(x)
 \left[\density{\sigmaDS_1}{x}+\density{\sigmaDS_2}{x}\right].
 \label{two:BSint}
\eeq
For $\alpha=\clH$ both terms on the r.h.s.~of
eq.~(\ref{two:partition}) are showered with the initial conditions
of sector $i$. Indeed, the $kl$-sum leaves
eqs.~(\ref{eq:initial-b}) and~(\ref{eq:initial-c}) unchanged.
The equality of the sums of the hard weights before showering
need not extend to the showered result if the two sectors have
different starting scales.
In case~\bbb{} ($kl$-sum, no FKS-sum) eq.~(\ref{GFDNLO2}) thus becomes
\beqn
 \widehat\F_{\nd}[u]&=&
 \int_0^1 dx\,\FMC(\KH_1(x);u)\,
              \density{\widehat\sigma_1^{(\Delta,\clH)}}{x}
 \nonumber\\*
 &+&\int_0^1 dx\,\FMC(\KH_2(1-x);u)\,
              \density{\widehat\sigma_2^{(\Delta,\clH)}}{x}
 \nonumber\\*\phantom{\int_0^1 dx}
 &+&\FMC(\KS;u)\,\widehat\Sigma_1^{(\Delta,\clS)}
   +\FMC(\KS;u)\,\widehat\Sigma_2^{(\Delta,\clS)} .
 \label{two:DB}
\eeqn

\vskip 0.2truecm
\noindent $\bullet~${\em From \aaa{} to \ccc{} and from
\bbb{} to \ddd{} with the FKS-sum}
\par\noindent
The last two terms of eq.~(\ref{GFDNLO2}) have the same shower
generating functional, independent of the integration variable
in eq.~(\ref{eq:SiDdef2}). We can therefore sum the integrands in
the latter equation before generating an $\clS$ event. By summing
the r.h.s.'s of eqs.~(\ref{eq:DS12}) and~(\ref{eq:DS22}) at the
same $x$, and by using eq.~(\ref{eq:subtraction-a}), we find
\beqn
 \density{\sigmaDS}{x}
 &=&\density{\sigmaDS_1}{x}+\density{\sigmaDS_2}{x}
 \nonumber\\*
 &=&B+aV-\density{\sigmaC}{x}
 +\Delta(x)\left[\density{\sigmaMC_1}{x}+\density{\sigmaMC_2}{x}\right]
 \nonumber\\*&&
 +\big(1-\Delta(x)\big)\density{\sigmaE}{x},
 \label{two:CS}
 \\
 \Stot&=&\int_0^1 dx\,\density{\sigmaDS}{x}
       =\Stot_1+\Stot_2 .
 \label{two:CSint}
\eeqn
The two $\clH$-event contributions, on the other hand, multiply
the two showers of eqs.~(\ref{eq:real-a}) and~(\ref{eq:real-b}),
evaluated at $z=x$ and $z=1-x$, respectively. Even at the same
photon energy their starting scales may differ. Keeping
eqs.~(\ref{eq:DH12}) and~(\ref{eq:DH22}) as they stand,
we obtain from eq.~(\ref{GFDNLO2}) the result for case~\ccc{}
(FKS-sum, no $kl$-sum),
\beqn
 \FD[u]&=&
 \int_0^1 dx\,\FMC(\KH_1(x);u)\,\density{\sigmaDH_1}{x}
 +\int_0^1 dx\,\FMC(\KH_2(1-x);u)\,\density{\sigmaDH_2}{x}
 \nonumber\\*\phantom{\int_0^1 dx}
 &+&\FMC(\KS;u)\,\Stot .
 \label{two:DC}
\eeqn
Conversely, if we start instead from eq.~(\ref{two:DB}), the sum over
$i$ in eq.~(\ref{two:BS}) gives precisely eq.~(\ref{two:CS}). Then:
\beqn
 \density{\widehat\sigma_1^{(\Delta,\clS)}}{x}
 +\density{\widehat\sigma_2^{(\Delta,\clS)}}{x}
 &=&\density{\sigmaDS}{x},
 \label{two:DS}
 \\*\phantom{\density{\sigmaDS}{x}}
 \widehat\Sigma_1^{(\Delta,\clS)}+\widehat\Sigma_2^{(\Delta,\clS)}
 &=&\Stot .
 \label{two:DSint}
\eeqn
It follows that in case~\ddd{} ($kl$-sum and FKS-sum)
\beqn
 \widehat\F_{\nd}[u]&=&
 \int_0^1 dx\,\FMC(\KH_1(x);u)\,
              \density{\widehat\sigma_1^{(\Delta,\clH)}}{x}
 \nonumber\\*
 &+&\int_0^1 dx\,\FMC(\KH_2(1-x);u)\,
              \density{\widehat\sigma_2^{(\Delta,\clH)}}{x}
 \nonumber\\*\phantom{\int_0^1}
 &+&\FMC(\KS;u)\,\Stot .
 \label{two:DD}
\eeqn
Equivalently, one can go from \ccc{} to \ddd{} by replacing
eqs.~(\ref{eq:DH12}) and~(\ref{eq:DH22}) with
eqs.~(\ref{two:BH1}) and~(\ref{two:BH2}) in eq.~(\ref{two:DC}).
The $\clS$-event term is unchanged by this operation.

\subsection{The first emission in a shower initiated by an \texorpdfstring{$\clS$}{S} event}
\label{sec:two:first}
In order to obtain the analogue of eq.~(\ref{eq:generic}) starting
from the generating functionals derived above we need to single out
one photon in the shower of eq.~(\ref{eq:born-a}), leaving the
multiplicity of the other photons unrestricted. In
eq.~(\ref{eq:genericfirst}) the first emission off the only
radiating leg has the largest scale in the shower. With two legs
the first emission off one of them need not have this property. This
distinction is relevant here since, in cases~\aaa{} and~\bbb, we can make
a different choice of leg in each of the two terms proportional
to $\FMC(\KS;u)$, whereas in cases~\ccc{} and~\ddd{} we have a single such
term.

We start by considering one leg at a time. Let $x_i(z)$ denote the
photon energy corresponding to the scale $z$ on leg $i$, so that
$x_1(z)=z$ and, according to eq.~(\ref{eq:coordinate}),
$x_2(z)=1-z$. From eqs.~(\ref{eq:sudakovs-a2})
and~(\ref{eq:sudakovs-b2}) the probability density for the first
emission off leg $i$, irrespective of the activity of the other
leg, is
\beq
 p_i(z)\equiv\frac{d\Delta_i(z,1)}{dz}
       =aC_i\,\frac{Q_i(z)}{z}\,\Delta_i(z,1),
 \qquad z_0<z<1-z_0 .
 \label{two:p}
\eeq
We understand $p_i$ to vanish outside this interval, and keep the
integration limits of eqs.~(\ref{eq:generators-a})
and~(\ref{eq:generators-b}). Differentiating w.r.t.~$z$ the product of the
no-emission probability above $z$ and the shower generating
functional below $z$, we obtain
\beqn
 \frac{d}{dz}\Big[\Delta_i(z,1)\F_i(z;u)\Big]
 &=&p_i(z)\F_i(z;u)
   +p_i(z)\big[u(x_i(z))-1\big]\F_i(z;u)
 \nonumber\\*
 &=&p_i(z)\,u(x_i(z))\F_i(z;u).
 \label{two:derivative}
\eeqn
Integrating eq.~(\ref{two:derivative}) up to a scale $q$ and using
$\F_i(z_0;u)=1$ gives
\beq
 \Delta_i(q,1)\F_i(q;u)=\Delta_i(z_0,1)
  +\int_0^q dv\,p_i(v)\,u(x_i(v))\F_i(v;u).
 \label{two:below}
\eeq
The two terms on the r.h.s.~correspond to a leg which has not emitted
and to a first emission below $q$, respectively. We shall use
eq.~(\ref{two:below}) with $q=1$ and with $q$ equal to the scale
of the first emission off the other leg.

\vskip 0.2truecm
\noindent $\bullet~${\em Cases \aaa{} and \bbb. First emission off
a specified leg}
\par\noindent
Consider the term proportional to $\Stot_1$ in
eq.~(\ref{GFDNLO2}). We wish to combine a photon emitted by
leg~1 with the $\clH$ event of eq.~(\ref{eq:DH12}). We thus
require that leg~1 radiate, and impose no condition on leg~2.

\noindent{\bf Standard showers.}
For two independent showers, setting $q=1$ in
eq.~(\ref{two:below}) gives
\beqn
 \F_1(1;u)&=&\Delta_1(z_0,1)
       +\int_0^1 dz\,p_1(z)\,u(z)\F_1(z;u),
 \label{two:first1}
 \\
 \F_2(1;u)&=&\Delta_2(z_0,1)
       +\int_0^1 dz\,p_2(z)\,u(1-z)\F_2(z;u).
 \label{two:first2}
\eeqn
In eq.~(\ref{eq:born-a}) we replace only the first factor by
eq.~(\ref{two:first1}). The integrand then contains
$u(z)\F_1(z;u)\F_2(1;u)$, which by eq.~(\ref{fullK}) is the
shower of a configuration with one photon of energy $z$ and
upper scales $z$ and 1. For the term proportional to $\Stot_2$
we replace only the second factor by eq.~(\ref{two:first2}).

\noindent{\bf Interleaved showers.}
Let the first emission off leg~1 occur at $z$. Leg~2 may have
won any number of competitions before this emission. For $n$
such emissions the scales on leg~2 are ordered between $z$ and 1.
The Sudakov factors for the successive intervals multiply to
$\Delta_2(z,1)$ by eq.~(\ref{eq:composition}), while the ordered
integral is $1/n!$ times the unrestricted one. Including the
evolution of leg~2 below $z$, we obtain
\beqn
 &&\Delta_2(z,1)\sum_{n=0}^{\infty}\frac{1}{n!}
 \left[aC_2\int_z^1dv\,\frac{Q_2(v)}{v}\,u(1-v)\right]^n\F_2(z;u)
 \nonumber\\*
 &&\quad=\exp\!\left[aC_2\int_z^1dv\,\frac{Q_2(v)}{v}
                 \big[u(1-v)-1\big]\right]\F_2(z;u)
 =\F_2(1;u),
 \label{two:restore2}
\eeqn
where the last equality follows from eq.~(\ref{eq:generators-b}).
Likewise, if we single out the first emission off leg~2,
eq.~(\ref{eq:generators-a}) gives
\beq
 \exp\!\left[aC_1\int_z^1dv\,\frac{Q_1(v)}{v}
                  \big[u(v)-1\big]\right]\F_1(z;u)=\F_1(1;u).
 \label{two:restore1}
\eeq
Equations~(\ref{two:restore2}) and~(\ref{two:restore1}) restore
the upper scale of the other leg to 1. Multiplying $p_1(z)$
by a further $\Delta_2(z,1)$ would veto precisely the emissions
we have just summed over.

For either shower algorithm we therefore have two ways of writing
eq.~(\ref{eq:born-a}),
\beqn
 \FMC(\KS;u)&=&\Delta_1(z_0,1)\F_2(1;u)
 +\int_0^1 dz\,p_1(z)\,\FMC(\KH(z;z,1);u),
 \label{two:leg1}
 \\
 \FMC(\KS;u)&=&\Delta_2(z_0,1)\F_1(1;u)
 +\int_0^1 dz\,p_2(z)\,\FMC(\KH(1-z;1,z);u).
 \label{two:leg2}
\eeqn
We use eq.~(\ref{two:leg1}) in sector~1 and
eq.~(\ref{two:leg2}) in sector~2. The first term on each r.h.s.\
still contains events with photons. To isolate the empty event
we insert eq.~(\ref{two:first2}) in the former and
eq.~(\ref{two:first1}) in the latter. By
eqs.~(\ref{fullK}) and~(\ref{eq:generators-d}), with $\KS$
as in eq.~(\ref{eq:initial-a}), this gives
\beqn
 \Delta_1(z_0,1)\F_2(1;u)&=&\FMC^{(0)}(\KS;u)
 \nonumber\\*
 &+&\Delta_1(z_0,1)\int_0^1 dz\,p_2(z)\,
                 \FMC(\KH(1-z;0,z);u),
 \label{two:only2}
 \\
 \Delta_2(z_0,1)\F_1(1;u)&=&\FMC^{(0)}(\KS;u)
 \nonumber\\*
 &+&\Delta_2(z_0,1)\int_0^1 dz\,p_1(z)\,
                 \FMC(\KH(z;z,0);u).
 \label{two:only1}
\eeqn
The zero upper scale enforces the absence of radiation from the
specified leg. In eq.~(\ref{two:only2}) the photon is
emitted by leg~2, but the weight is that of sector~1. The converse
holds in eq.~(\ref{two:only1}). The same reasoning applies to
eq.~(\ref{two:DB}), with the sector weights of eq.~(\ref{two:BSint}).

\vskip 0.2truecm
\noindent $\bullet~${\em Cases \ccc{} and \ddd. The largest emission scale}
\par\noindent
In eqs.~(\ref{two:DC}) and~(\ref{two:DD}) the whole of $\Stot$
multiplies a single shower. Adding the two integrals of
eqs.~(\ref{two:leg1}) and~(\ref{two:leg2}) with this weight would
count twice every event in which both legs radiate. We partition
the non-empty events according to which leg emits at the largest
scale $z$. In view of eq.~(\ref{eq:coordinate}), the photon
selected in this way need not be the most energetic one.

\noindent{\bf Interleaved showers.}
The first competition selects precisely this emission. If leg~1
wins at $z$, neither leg has radiated above $z$, and the probability
density is $p_1(z)\Delta_2(z,1)$. Interchanging the two legs gives
the second possibility. We thus have
\beqn
 p_1^{\max}(z)&=&p_1(z)\Delta_2(z,1)
  =aC_1\,\frac{Q_1(z)}{z}\,\Delta_1(z,1)\Delta_2(z,1),
 \label{two:max1}
 \\
 p_2^{\max}(z)&=&p_2(z)\Delta_1(z,1)
  =aC_2\,\frac{Q_2(z)}{z}\,\Delta_1(z,1)\Delta_2(z,1).
 \label{two:max2}
\eeqn
Both legs now evolve from $z$. The sum of the two densities is
the derivative of $\Delta_1(z,1)\Delta_2(z,1)$, whence
\beq
 \int_0^1 dz\,\big[p_1^{\max}(z)+p_2^{\max}(z)\big]
 =1-\FMC^{(0)}(\KS;1).
 \label{two:maxnorm}
\eeq

\noindent{\bf Standard showers.}
We now insert {\em both} eqs.~(\ref{two:first1}) and~(\ref{two:first2})
in eq.~(\ref{eq:born-a}). Denote the two first-emission scales
by $z_1$ and $z_2$. We split the double integral into the regions
$z_1>z_2$ and $z_2>z_1$. To the former we add the term in which
only leg~1 radiates. At fixed $z_1=z$, the factor multiplying
$p_1(z)u(z)\F_1(z;u)$ is then, by eq.~(\ref{two:below}),
\beq
 \Delta_2(z_0,1)+\int_0^z dv\,p_2(v)\,u(1-v)\F_2(v;u)
 =\Delta_2(z,1)\F_2(z;u).
 \label{two:veto2}
\eeq
Similarly, adding to the region $z_2>z_1$ the term in which only
leg~2 radiates gives, at fixed $z_2=z$,
\beq
 \Delta_1(z_0,1)+\int_0^z dv\,p_1(v)\,u(v)\F_1(v;u)
 =\Delta_1(z,1)\F_1(z;u).
 \label{two:veto1}
\eeq
The only term left over is the product of the two no-emission
probabilities. Thus
\beqn
 \FMC(\KS;u)&=&\FMC^{(0)}(\KS;u)
 \nonumber\\*
 &+&\int_0^1 dz\,p_1(z)\,u(z)\F_1(z;u)
                           \big[\Delta_2(z,1)\F_2(z;u)\big]
 \nonumber\\*
 &+&\int_0^1 dz\,p_2(z)\,u(1-z)\F_2(z;u)
                           \big[\Delta_1(z,1)\F_1(z;u)\big].
 \label{two:standard}
\eeqn
In the first integral of eq.~(\ref{two:standard}), $p_1(z)$
and $\Delta_2(z,1)$ give eq.~(\ref{two:max1}), while
$u(z)\F_1(z;u)\F_2(z;u)$ gives $\FMC(\KH(z;z,z);u)$ by
eq.~(\ref{fullK}). The second integral gives eq.~(\ref{two:max2})
times \mbox{$\FMC(\KH(1-z;z,z);u)$}. For either algorithm the
analogue of eq.~(\ref{eq:genericfirst}) is therefore
\beqn
 \FMC(\KS;u)-\FMC^{(0)}(\KS;u)
 &=&\int_0^1 dz\,p_1^{\max}(z)\,\FMC(\KH(z;z,z);u)
 \nonumber\\*
 &+&\int_0^1 dz\,p_2^{\max}(z)\,\FMC(\KH(1-z;z,z);u).
 \label{two:largest}
\eeqn
At $u=1$ this reduces to eq.~(\ref{two:maxnorm}).
The contributions in which only one leg radiates, displayed
separately in eqs.~(\ref{two:only2}) and~(\ref{two:only1}), are
already included in eq.~(\ref{two:largest}) through the first terms
on the l.h.s.~of eqs.~(\ref{two:veto2}) and~(\ref{two:veto1}).

\subsection{Toy \Drmatch\label{sec:toy2DR}}
We can now apply the procedure of sect.~\ref{sec:toyDR} directly
to the \Dmatch\ generating functionals of eqs.~(\ref{GFDNLO2}),
(\ref{two:DB}),~(\ref{two:DC}) and~(\ref{two:DD}), for cases~\aaa,
\bbb, \ccc{} and \ddd, respectively. 

In the first $\clH$-event integral of eq.~(\ref{GFDNLO2}) we set
$x=z$. In the second one we set $x=1-z$, so that
\beq
 \int_0^1 dx\,\FMC(\KH_2(1-x);u)\,\density{\sigmaDH_2}{x}
 =\int_0^1 dz\,\FMC(\KH_2(z);u)\,
              \left.\density{\sigmaDH_2}{x}\right|_{x=1-z}.
 \label{two:change}
\eeq
In eq.~(\ref{two:change}) the interchange of integration limits
cancels the minus sign in $dx=-dz$. The same holds for the hatted
cross sections.

Denote by $\fromshower{i}{z}$ the contribution from an
$\clS$-event shower in which the photon singled out as in
sect.~\ref{sec:two:first} is emitted by leg~$i$ at scale $z$.
Its energy is $x_i(z)$. The integration variable in the
$\clS$-event weight is independent of $z$. In particular,
the $\Sc_i$ in eq.~(\ref{two:BSint}) remains under the integral,
and no factor $\Sc_i(x_i(z))$ multiplies the shower probability.
In analogy with eq.~(\ref{dSDHS}) we define
\beq
 \density{\sigmaDHS_i}{z}=
 \left.\density{\sigmaDH_i}{x}\right|_{x=x_i(z)}
 +\fromshower{i}{z}.
 \label{two:combined}
\eeq
Denote the two upper scales for the subsequent evolution by $s_1$ and
$s_2$. The two contributions to be combined at fixed $z$ are the
analogues of those in eq.~(\ref{eq:twoorigins}),
\beq
 \FMC(\KH_i(z);u)\left.\density{\sigmaDH_i}{x}\right|_{x=x_i(z)}
 +\FMC(\KH(x_i(z);s_1,s_2);u)\,\fromshower{i}{z}.
 \label{two:origins}
\eeq
The two configurations contain the same photon. Their upper
scales, however, need not coincide. We add and subtract
$\FMC(\KH_i(z);u)\,\fromshower{i}{z}$ in eq.~(\ref{two:origins}).
We can thus rewrite eq.~(\ref{two:origins}) as
\beqn
 &&\FMC(\KH_i(z);u)\,\density{\sigmaDHS_i}{z}
 \nonumber\\*
 &&\quad+\Big[\FMC(\KH(x_i(z);s_1,s_2);u)
              -\FMC(\KH_i(z);u)\Big]\,\fromshower{i}{z}.
 \label{two:reshuffle}
\eeqn
Both occurrences of $\KH_i(z)$ in eq.~(\ref{two:reshuffle})
must have the same initial conditions, given by
eq.~(\ref{eq:initial-b}) for $i=1$ and eq.~(\ref{eq:initial-c})
for $i=2$. In cases \bbb{} and~\ddd{} we formally put hats on the
three cross sections in eq.~(\ref{two:combined}); showers are
unaffected by this procedure.

\vskip 0.2truecm
\noindent $\bullet~${\em Case \aaa: No $kl$-sum and no FKS-sum}
\par\noindent
We insert eqs.~(\ref{two:leg1}) and~(\ref{two:leg2}) in the third
and fourth terms of eq.~(\ref{GFDNLO2}), respectively. The two
integrals yield
\beq
 \fromshower{1}{z}=p_1(z)\Stot_1,\qquad
 \fromshower{2}{z}=p_2(z)\Stot_2 .
 \label{two:transferA}
\eeq
The corresponding pairs $(s_1,s_2)$ in eq.~(\ref{two:reshuffle})
are $(z,1)$ and $(1,z)$; the coefficients $p_i$ are given in
eq.~(\ref{two:p}). With the cross sections of
eqs.~(\ref{eq:DH12}) and~(\ref{eq:DH22}), and the integrated
weights of eq.~(\ref{eq:SiDdef2}), eq.~(\ref{two:combined}) gives
\beqn
 \density{\sigmaDHS_1}{z}&=&
 \left.\density{\sigmaDH_1}{x}\right|_{x=z}
 +aC_1\,\frac{Q_1(z)}{z}\Delta_1(z,1)\,\Stot_1,
 \label{two:A1}
 \\
 \density{\sigmaDHS_2}{z}&=&
 \left.\density{\sigmaDH_2}{x}\right|_{x=1-z}
 +aC_2\,\frac{Q_2(z)}{z}\Delta_2(z,1)\,\Stot_2 .
 \label{two:A2}
\eeqn
Here and in what follows the terms of shower origin have the
support specified in eq.~(\ref{two:p}). The $\clH$-event terms
are integrated over the whole real phase space.

We now add the terms in which the specified leg does not radiate,
using eqs.~(\ref{two:only2}) and~(\ref{two:only1}). Combining
these with eq.~(\ref{two:reshuffle}) for each of the two legs,
we obtain, for both standard and interleaved showers,
\beqn
 \FDr[u]&=&
 \int_0^1 dz\,\FMC(\KH(z;x_{M1}(z),x_{M2}(1-z));u)
             \,\density{\sigmaDHS_1}{z}
 \nonumber\\*
 &+&\int_0^1 dz\,\FMC(\KH(1-z;x_{M2}(1-z),x_{M1}(z));u)
             \,\density{\sigmaDHS_2}{z}
 \nonumber\\*
 &+&\FMC^{(0)}(\KS;u)\,\Stot_1
   +\FMC^{(0)}(\KS;u)\,\Stot_2
 \nonumber\\*
 &+&\Stot_1\,\Delta_1(z_0,1)\int_0^1 dz\,p_2(z)\,
                           \FMC(\KH(1-z;0,z);u)
 \nonumber\\*
 &+&\Stot_2\,\Delta_2(z_0,1)\int_0^1 dz\,p_1(z)\,
                           \FMC(\KH(z;z,0);u)
 \nonumber\\*
 &+&\Stot_1\int_0^1 dz\,p_1(z)
 \nonumber\\*
 &&\quad\times\,\Big[\FMC(\KH(z;z,1);u)
             -\FMC(\KH(z;x_{M1}(z),x_{M2}(1-z));u)\Big]
 \nonumber\\*
 &+&\Stot_2\int_0^1 dz\,p_2(z)
 \nonumber\\*
 &&\quad\times\,\Big[\FMC(\KH(1-z;1,z);u)
             -\FMC(\KH(1-z;x_{M2}(1-z),x_{M1}(z));u)\Big]
 \nonumber\\*
 &=&\FD[u].
 \label{two:fullA}
\eeqn

\vskip 0.2truecm
\noindent $\bullet~${\em Case \bbb. The $kl$-sum without the FKS-sum}
\par\noindent
Going from eq.~(\ref{GFDNLO2}) to eq.~(\ref{two:DB}) changes the
coefficient of each Born shower. In particular,
eq.~(\ref{two:transferA}) becomes
\beq
 \density{\widehat\sigma_1^{(\clS\to\clH)}}{z}
  =p_1(z)\widehat\Sigma_1^{(\Delta,\clS)},\qquad
 \density{\widehat\sigma_2^{(\clS\to\clH)}}{z}
  =p_2(z)\widehat\Sigma_2^{(\Delta,\clS)} .
 \label{two:transferB}
\eeq
The $kl$-sum of eq.~(\ref{two:kl}) acts on the MC counterterms,
leaving the emission probabilities in eq.~(\ref{two:transferB})
unchanged. Using eqs.~(\ref{two:BH1}),~(\ref{two:BH2})
and~(\ref{two:BSint}), we find in place of
eqs.~(\ref{two:A1}) and~(\ref{two:A2})
\beqn
 \density{\widehat\sigma_1^{(\Delta,\comb)}}{z}&=&
 \left.\density{\widehat\sigma_1^{(\Delta,\clH)}}{x}\right|_{x=z}
 +aC_1\,\frac{Q_1(z)}{z}\Delta_1(z,1)\,\widehat\Sigma_1^{(\Delta,\clS)},
 \label{two:B1}
 \\
 \density{\widehat\sigma_2^{(\Delta,\comb)}}{z}&=&
 \left.\density{\widehat\sigma_2^{(\Delta,\clH)}}{x}\right|_{x=1-z}
 +aC_2\,\frac{Q_2(z)}{z}\Delta_2(z,1)\,\widehat\Sigma_2^{(\Delta,\clS)} .
 \label{two:B2}
\eeqn
The same change of weights must be made in the terms in which
the specified leg does not radiate. For example, the integral in
eq.~(\ref{two:only2}) is now multiplied by
$\widehat\Sigma_1^{(\Delta,\clS)}$. For either shower algorithm,
eq.~(\ref{two:fullA}) therefore becomes
\beqn
 \widehat\F_{\text{\Drmatch}}[u]&=&
 \int_0^1 dz\,\FMC(\KH(z;x_{M1}(z),x_{M2}(1-z));u)
             \,\density{\widehat\sigma_1^{(\Delta,\comb)}}{z}
 \nonumber\\*
 &+&\int_0^1 dz\,\FMC(\KH(1-z;x_{M2}(1-z),x_{M1}(z));u)
             \,\density{\widehat\sigma_2^{(\Delta,\comb)}}{z}
 \nonumber\\*
 &+&\FMC^{(0)}(\KS;u)\,\widehat\Sigma_1^{(\Delta,\clS)}
   +\FMC^{(0)}(\KS;u)\,\widehat\Sigma_2^{(\Delta,\clS)}
 \nonumber\\*
 &+&\widehat\Sigma_1^{(\Delta,\clS)}\,\Delta_1(z_0,1)\int_0^1 dz\,p_2(z)\,
                           \FMC(\KH(1-z;0,z);u)
 \nonumber\\*
 &+&\widehat\Sigma_2^{(\Delta,\clS)}\,\Delta_2(z_0,1)\int_0^1 dz\,p_1(z)\,
                           \FMC(\KH(z;z,0);u)
 \nonumber\\*
 &+&\widehat\Sigma_1^{(\Delta,\clS)}\int_0^1 dz\,p_1(z)
 \nonumber\\*
 &&\quad\times\,\Big[\FMC(\KH(z;z,1);u)
             -\FMC(\KH(z;x_{M1}(z),x_{M2}(1-z));u)\Big]
 \nonumber\\*
 &+&\widehat\Sigma_2^{(\Delta,\clS)}\int_0^1 dz\,p_2(z)
 \nonumber\\*
 &&\quad\times\,\Big[\FMC(\KH(1-z;1,z);u)
             -\FMC(\KH(1-z;x_{M2}(1-z),x_{M1}(z));u)\Big]
 \nonumber\\*
 &=&\widehat\F_{\nd}[u].
 \label{two:fullB}
\eeqn

\vskip 0.2truecm
\noindent $\bullet~${\em Case \ccc. The FKS-sum without the $kl$-sum}
\par\noindent
In going from eq.~(\ref{GFDNLO2}) to eq.~(\ref{two:DC}) we have
summed the two $\clS$-event weights {\em before} singling out a
photon. We therefore insert eq.~(\ref{two:largest}) in the last
term of eq.~(\ref{two:DC}). Instead of eq.~(\ref{two:transferA})
we obtain
\beq
 \fromshower{1}{z}=p_1^{\max}(z)\Stot,\qquad
 \fromshower{2}{z}=p_2^{\max}(z)\Stot .
 \label{two:transferC}
\eeq
In both contributions to eq.~(\ref{two:transferC}) we have
$(s_1,s_2)=(z,z)$. Using
eqs.~(\ref{two:max1}) and~(\ref{two:max2}) in
eq.~(\ref{two:combined}), we obtain
\beqn
 \density{\sigmaDHS_1}{z}&=&
 \left.\density{\sigmaDH_1}{x}\right|_{x=z}
 +aC_1\,\frac{Q_1(z)}{z}\Delta_1(z,1)\Delta_2(z,1)\,\Stot,
 \label{two:C1}
 \\
 \density{\sigmaDHS_2}{z}&=&
 \left.\density{\sigmaDH_2}{x}\right|_{x=1-z}
 +aC_2\,\frac{Q_2(z)}{z}\Delta_1(z,1)\Delta_2(z,1)\,\Stot .
 \label{two:C2}
\eeqn
The product of Sudakov factors in the second term of each of
these equations vetoes emissions above the same scale on the two
legs. In the first term the matching factor is still $\Delta(z)$
in eq.~(\ref{two:C1}) and $\Delta(1-z)$ in eq.~(\ref{two:C2}),
as follows from eqs.~(\ref{eq:DH12}) and~(\ref{eq:DH22}).

With $\Stot$ given by eq.~(\ref{two:CSint}), the only contribution
left outside the two integrals of eq.~(\ref{two:largest}) is the
empty event. Hence for both standard and interleaved showers
\beqn
 \FDr[u]&=&
 \int_0^1 dz\,\FMC(\KH(z;x_{M1}(z),x_{M2}(1-z));u)
             \,\density{\sigmaDHS_1}{z}
 \nonumber\\*
 &+&\int_0^1 dz\,\FMC(\KH(1-z;x_{M2}(1-z),x_{M1}(z));u)
             \,\density{\sigmaDHS_2}{z}
 \nonumber\\*
 &+&\FMC^{(0)}(\KS;u)\,\Stot
 \nonumber\\*
 &+&\Stot\int_0^1 dz\,p_1^{\max}(z)
 \nonumber\\*
 &&\quad\times\,\Big[\FMC(\KH(z;z,z);u)
             -\FMC(\KH(z;x_{M1}(z),x_{M2}(1-z));u)\Big]
 \nonumber\\*
 &+&\Stot\int_0^1 dz\,p_2^{\max}(z)
 \nonumber\\*
 &&\quad\times\,\Big[\FMC(\KH(1-z;z,z);u)
             -\FMC(\KH(1-z;x_{M2}(1-z),x_{M1}(z));u)\Big]
 \nonumber\\*
 &=&\FD[u].
 \label{two:fullC}
\eeqn

\vskip 0.2truecm
\noindent $\bullet~${\em Case \ddd. Both the $kl$-sum and the FKS-sum}
\par\noindent
The last terms in eqs.~(\ref{two:DC}) and~(\ref{two:DD}) coincide
by virtue of eqs.~(\ref{two:DS}) and~(\ref{two:DSint}). Thus, in
going from \ccc{} to \ddd, the two contributions of shower origin remain
separately unchanged,
\beq
 \density{\widehat\sigma_i^{(\clS\to\clH)}}{z}
 =\fromshower{i}{z}=p_i^{\max}(z)\Stot,\qquad i=1,2.
 \label{two:transferD}
\eeq
The $kl$-sum thus affects only the first term in each of
eqs.~(\ref{two:C1}) and~(\ref{two:C2}). Inserting
eqs.~(\ref{two:BH1}),~(\ref{two:BH2}) and~(\ref{two:transferD})
in the hatted version of eq.~(\ref{two:combined}), we find
\beqn
 \density{\widehat\sigma_1^{(\Delta,\comb)}}{z}&=&
 \left.\density{\widehat\sigma_1^{(\Delta,\clH)}}{x}\right|_{x=z}
 +aC_1\,\frac{Q_1(z)}{z}\Delta_1(z,1)\Delta_2(z,1)\,\Stot,
 \label{two:D1}
 \\
 \density{\widehat\sigma_2^{(\Delta,\comb)}}{z}&=&
 \left.\density{\widehat\sigma_2^{(\Delta,\clH)}}{x}\right|_{x=1-z}
 +aC_2\,\frac{Q_2(z)}{z}\Delta_1(z,1)\Delta_2(z,1)\,\Stot .
 \label{two:D2}
\eeqn
We can also obtain eqs.~(\ref{two:D1}) and~(\ref{two:D2}) from
case~\bbb. We must sum the two $\clS$ weights in eq.~(\ref{two:DB})
before applying eq.~(\ref{two:largest}). Simply adding the shower
terms in eqs.~(\ref{two:B1}) and~(\ref{two:B2}) would retain the
single-leg Sudakov factors.
For either shower algorithm, eq.~(\ref{two:fullC}) becomes
\beqn
 \widehat\F_{\text{\Drmatch}}[u]&=&
 \int_0^1 dz\,\FMC(\KH(z;x_{M1}(z),x_{M2}(1-z));u)
             \,\density{\widehat\sigma_1^{(\Delta,\comb)}}{z}
 \nonumber\\*
 &+&\int_0^1 dz\,\FMC(\KH(1-z;x_{M2}(1-z),x_{M1}(z));u)
             \,\density{\widehat\sigma_2^{(\Delta,\comb)}}{z}
 \nonumber\\*
 &+&\FMC^{(0)}(\KS;u)\,\Stot
 \nonumber\\*
 &+&\Stot\int_0^1 dz\,p_1^{\max}(z)
 \nonumber\\*
 &&\quad\times\,\Big[\FMC(\KH(z;z,z);u)
             -\FMC(\KH(z;x_{M1}(z),x_{M2}(1-z));u)\Big]
 \nonumber\\*
 &+&\Stot\int_0^1 dz\,p_2^{\max}(z)
 \nonumber\\*
 &&\quad\times\,\Big[\FMC(\KH(1-z;z,z);u)
             -\FMC(\KH(1-z;x_{M2}(1-z),x_{M1}(z));u)\Big]
 \nonumber\\*
 &=&\widehat\F_{\nd}[u].
 \label{two:fullD}
\eeqn
In order to verify the equalities between the middle (i.e.~\Drmatch)
and the rightmost (i.e.~\Dmatch) sides in eqs.~(\ref{two:fullA}),
(\ref{two:fullB}),~(\ref{two:fullC}) and~(\ref{two:fullD}),
expand the combined cross sections by means of
eq.~(\ref{two:combined}). The terms of shower origin multiplying
$\FMC(\KH_i(z);u)$ cancel against the subtractions in the last
two integrals. The remaining $\clS$-event terms reconstruct
eqs.~(\ref{two:leg1}) and~(\ref{two:leg2}) separately in \aaa{} and~\bbb,
and eq.~(\ref{two:largest}) with a single non-emitting event in \ccc{}
and~\ddd. Thus eq.~(\ref{DReqD}) holds in each case for arbitrary $u$,
$x_{M1}$ and $x_{M2}$.

\subsection{Choice of the shower starting scales}
\label{sec:two:scales}
Within the one-singularity toy model, the choice $x_M(z)=z$ makes the
two showers in eq.~(\ref{eq:delFrG}) identical. We can achieve an
analogous result separately for each of the two legs in the present
model. In eqs.~(\ref{two:fullA}) and~(\ref{two:fullB}) it suffices to set
$x_{M1}(z)=z$ and $x_{M2}(z)=1$. The two pairs of upper scales
are then $(z,1)$ and $(1,z)$. In eqs.~(\ref{two:fullC})
and~(\ref{two:fullD}) we set $x_{M1}(z)=z$ and $x_{M2}(z)=1-z$,
so that $x_{M2}(1-z)=z$ and both pairs are $(z,z)$. In either
case the last two integrals vanish identically.

Suppose now that we wish to add the two $\clH$-event contributions
at the same photon energy $x$ before unweighting. This is a
different requirement, since the two showers must now agree at
$z_1=x$ and $z_2=1-x$, respectively. For example, with the choice
just made in cases~\ccc{} and~\ddd{} we would have to add a shower
starting from $(x,x)$ to one starting from $(1-x,1-x)$.
Instead, setting $x_{M1}(z)=x_{M2}(z)=x_M(z)$ in
eqs.~(\ref{eq:initial-b}) and~(\ref{eq:initial-c}) gives
\beq
 \KH_1(x)=\KH_2(1-x)=\KH(x;x_M(x),x_M(1-x)).
 \label{two:minmax}
\eeq
The starting scales on the two legs can still differ. We can
perform this sum over $\clH$ events irrespective of whether we
perform the FKS-sum over $\clS$ events. Denoting by $d\sigmaMC/dx$ the sum of the two MC
counterterms in eq.~(\ref{eq:mc-terms2}), we obtain from
eqs.~(\ref{eq:DH12}) and~(\ref{eq:DH22})
\beq
 \density{\sigmaDH}{x}=\Delta(x)
 \left[\density{\sigmaE}{x}-\density{\sigmaMC}{x}\right].
 \label{two:hardtotal}
\eeq
By eq.~(\ref{two:partition}) the $kl$-sum leaves this result unchanged.

Consider cases~\ccc{} and~\ddd. We want to determine which fraction
of each of the two contributions in eq.~(\ref{two:largest}) can
be combined with eq.~(\ref{two:hardtotal}). If the emission of
largest scale $z_i$ is due to leg~$i$, both legs subsequently evolve
from $z_i$. We can obtain the shower of eq.~(\ref{two:minmax}) by
vetoing emissions on leg~1 between $z_i$ and $x_M(x)$, and on
leg~2 between $z_i$ and $x_M(1-x)$. For this prescription to
apply to either history, irrespective of the shower profiles,
each upper scale must be at most $\min(x,1-x)$. The probability of
passing the veto is
$\Delta_1(x_M(x),z_i)\Delta_2(x_M(1-x),z_i)$.
For $\Stot\ge0$ we can thus increase the smaller of the two upper
scales to the larger one without decreasing the contribution of
either history.

We take $x_M(x)=x_M(1-x)$ and write $x_M$ for their common value.
Let $P(q,r)=\Delta_1(q,r)\Delta_2(q,r)$ for $q\le r$.
In eqs.~(\ref{two:transferC}) and~(\ref{two:transferD}) we change
variables from $z$ to $x$, with $|dz_i/dx|=1$, and retain the
fraction $P(x_M,z_i)$ of each contribution. For $z_0<x<1-z_0$
and $z_0\le x_M\le z_i$, eqs.~(\ref{two:max1}),
(\ref{two:max2}) and~(\ref{eq:composition}) give
\beq
 P(x_M,z_i)\,p_i^{\max}(z_i)
 =aC_i\frac{Q_i(z_i)}{z_i}\,P(x_M,1)
 =\frac{P(x_M,1)}{B}\,\density{\sigmaMC_i}{x}.
 \label{two:transferx}
\eeq
Even in case~\ddd{} the MC counterterms on the r.h.s.\ are the
unhatted ones of eq.~(\ref{eq:mc-terms2}). Thus the coefficient
of $\twoshower{x_M}$ is the same in \ccc{} and~\ddd,
\beq
 W(x)=\density{\sigmaDH}{x}
      +\frac{\Stot}{B}\,P(x_M,1)\,\density{\sigmaMC}{x}.
 \label{two:commonweight}
\eeq
For $\Stot\ge0$ the second term is non-decreasing in $x_M$.
The largest scale accessible by a veto from both histories
therefore maximises the compensation of a negative $\clH$-event
weight. This gives
\beq
 x_M(x)=\min(x,1-x).
 \label{two:bestscale}
\eeq
We can now write the contribution of the showers that fail the
veto by returning to the variable $z$ of eq.~(\ref{two:largest}).
For either leg $x_M(x_i(z))=\min(z,1-z)$. Thus, for $z\le1/2$
the whole contribution has been included in eq.~(\ref{two:commonweight}).
For $z>1/2$ we have included only the showers in which neither
leg radiates between $z$ and $1-z$. Subtracting these from the
unrestricted showers, we obtain, up to power corrections in $z_0$,
\beqn
 \FDr[u]&=&\FMC^{(0)}(\KS;u)\,\Stot
      +\int_{z_0}^{1-z_0}dx\,W(x)\,\twoshower{x_M}
 \nonumber\\*
 &+&\Stot\sum_{i=1}^2\int_{1/2}^{1-z_0}dz\,p_i^{\max}(z)
 \nonumber\\*
 &&\quad\times\Big[\FMC(\KH(x_i(z);z,z);u)
 \nonumber\\*
 &&\qquad\quad{}-P(1-z,z)\,\FMC(\KH(x_i(z);1-z,1-z);u)\Big].
 \label{two:positiveGF}
\eeqn
Expanding $W$ in this equation, the transferred terms cancel the
subtractions for $z>1/2$ and supply the full integrands for
$z\le1/2$. We thus recover eq.~(\ref{two:largest}) multiplied by
$\Stot$, together with the empty event and the two hard contributions.
This argument holds for both standard and interleaved showers.

In eq.~(\ref{two:positiveGF}), $W(x)$ includes the whole hard
contribution and only that fraction of the first-emission
contribution for which the subsequent shower passes the veto.
The last term accounts for the showers that fail it.
In the MadGraph7 implementation of \Drmatch\ (sect.~\ref{sec:impl})
we combine the full contribution from the first resolved emission
with part of the hard one ($\mathbb W$ events). We sample the
real-emission remainder separately ($\mathbb F$ events) in order
to avoid large reweighting factors where the MC counterterm is small
compared with the real contribution.
In other words, the separation between $\clW$ and $\clF$
events is motivated by considerations of Monte Carlo sampling
efficiency and phase-space coverage (such as the population
of the dead zones of the shower). Both considerations apply
irrespective of whether MadGraph7 or {\tt Pythia8} generates
the first emission.

\subsection{Positivity\label{sec:two:positivity}}
The square bracket in eq.~(\ref{two:positiveGF}) generates showers
with at least one further emission in $(1-z,z)$. Its value at
$u=1$ is $1-P(1-z,z)$. We can therefore generate a single sample
for each leg, with density
\beq
 \Stot\,p_i^{\max}(z)\,\big[1-P(1-z,z)\big]\ge0
 \qquad\hbox{if}\quad\Stot\ge0 .
 \label{two:extraweight}
\eeq
If $P(1-z,z)=1$ there is no such sample. Otherwise the conditional
shower is the square bracket divided by $1-P(1-z,z)$.
In practice, one draws a uniform random
number between $P(1-z,z)$ and 1 and equates it to $P(v,z)$.
This fixes the largest scale $v$ of the subsequent emissions.
One chooses the emitting leg with probabilities proportional to
$C_1 Q_1(v)$ and $C_2 Q_2(v)$, generates the corresponding photon
as in sect.~\ref{sec:two:first}, and showers both legs from $v$
without further restrictions.

Since $z>1/2$, $p_i^{\max}(z)\le 2aC_i$ for $0\le Q_i\le1$.
Furthermore $1-P(1-z,z)\le a(C_1+C_2)\log[z/(1-z)]$.
The logarithm is integrable at $z=1$, so the integral of
eq.~(\ref{two:extraweight}) is of $\ord(a^2)$ uniformly as $z_0\to0$.

As in eq.~(\ref{delsdef}), we define
\beq
 \dels=\frac{\Stot}{B}-1
 =\frac1B\left\{aV+\int_0^1dx
 \left[a\Rf(x)-\density{\sigmaDH}{x}\right]\right\},
 \label{two:deltaS}
\eeq
where the second equality follows from eqs.~(\ref{two:CS}),
(\ref{two:CSint}) and~(\ref{two:hardtotal}).
For bounded $\Rf$ and $Q_i(z)=1+\ord(z)$ at the origin,
$(d\sigmaE/dx-d\sigmaMC/dx)/a$ is bounded at both endpoints.
Hence $\dels=\ord(a)$ without expanding any Sudakov factor.

At finite $z_0$ the empty event has weight $P(z_0,1)\Stot$ and
the exclusive one-photon density is $P(z_0,x_M)W(x)$.
The last term of eq.~(\ref{two:positiveGF}) contributes to neither.
Since both Sudakov products are positive, the necessary and
sufficient conditions for non-negative weights in
eq.~(\ref{two:positiveGF}) are, for $B>0$,
\beqn
 1+\dels&\ge&0,
 \label{two:signS}
 \\
 \frac{W(x)}{P(x_M,1)}
 &=&\density{\sigmaE}{x}+\dels\,\density{\sigmaMC}{x}
 \nonumber\\*
 &+&\left[\frac{\Delta(x)}{P(x_M,1)}-1\right]
 \left[\density{\sigmaE}{x}-\density{\sigmaMC}{x}\right]\ge0 .
 \label{two:signH}
\eeqn
The second condition applies throughout the resolved interval.
If the hard contributions outside this interval are retained,
they must be tested separately.

Compared with eq.~(\ref{one:sign2}) there is one extra term,
of $\ord(a^2)$ at fixed $x$. To study the behaviour of this term
near the endpoints we use
$P(x_M,1)/\Delta(x)=\Delta_1(x_M,x)\Delta_2(x_M,1-x)$.
At least one factor is unity by eq.~(\ref{two:bestscale}), and
$\Delta_i(x_M,z_i)\ge x_M^{aC_i}$. For $a\max_i C_i<1$ we have
\beq
 0\le x_M\left[\frac{\Delta(x)}{P(x_M,1)}-1\right]
 \le\max_i\left\{x_M^{1-aC_i}-x_M\right\}
 \le a(1-x_M)\max_i C_i ,
 \label{two:uniformscale}
\eeq
where the last inequality follows from the concavity of
$x_M^{1-aC_i}$. Thus, upon multiplication by $x_M/a$, the last
two terms on the r.h.s.\ of eq.~(\ref{two:signH}) are uniformly
of $\ord(a)$. At fixed $a$, taking $z_0\to0$ with $z_0<x_M$,
\beq
 \frac{x_M W(x)}{aP(x_M,1)}\longrightarrow
 \begin{cases}
 C_1\Stot & (x\to0),\\
 C_2\Stot & (x\to1).
 \end{cases}
 \label{two:signIR}
\eeq
Here $\Stot$ on the r.h.s.\ is understood in the same cutoff limit.
At either singularity the two sign conditions therefore coincide.
For $C_1,C_2>0$, if $(x_M/a)\,d\sigmaE/dx$ is continuous and
strictly positive in the interior, its endpoint limits $BC_1$
and $BC_2$ imply a strictly positive lower bound. Positivity
then follows for sufficiently small $a$. At a zero of the real
matrix element one must check eq.~(\ref{two:signH}) directly.

\section{From the two-singularity model to QCD\label{sec:qcd:CD}}
As is discussed in ref.~\cite{Beccatini:2026jdh}, the treatment
of $\clS$ events with folding or equivalent machine-learning
procedures renders it clear that, from the viewpoint of reducing
the number of negative weights, it pays off to be able to combine
as many contributions as possible under the same integral sign,
before unweighting. Therefore, we limit ourselves to considering
only the \ccc\ and \ddd\ options in the following (the predictions
of sect.~\ref{sec:res} for actual physical processes will employ \ccc);
both the \aaa\ and \bbb\ generating functionals remain available as
alternative options, also in the perspective of treating $\clS$ and $\clH$
events by means of different procedures.

When translating the toy-model findings to QCD,
in eqs.~(\ref{two:DC}) and~(\ref{two:DD})
the sum over the two sectors becomes a sum over FKS pairs $(i,j)$.
For $\clH$ events the measure $dx$ becomes $\phspnpo$, the full
$(n+1)$-body phase space. Conversely,
for $\clS$ events the integral over $x$ becomes an integral over
the radiation (FKS) variables at fixed $n$-body kinematics. The cross
sections $\sigmaE$, $\sigmaMC$ and so forth have their usual QCD
meanings~\cite{Frederix:2011ss,Frederix:2020trv,Alwall:2014hca}.
Sums over partonic subprocesses, symmetry factors and convolutions
with the PDFs are understood.

\subsection{The two sums and the first shower emission}
\label{sec:qcd:sums}

Let $\Upsilon\in\{\mathrm{\ccc},\mathrm{\ddd}\}$ label the options
we consider henceforth. In both cases we perform the FKS-sum, and in
\ddd{} we also perform the $kl$-sum. In order to specify what we keep
fixed in each sum, we write the QCD analogues of
eq.~(\ref{eq:initial-a}) as
\beq
 \KS=\big(\Phsp^{(n)},\mathcal I_{\clS};\boldsymbol{s}_{\clS}\big)\,,
 \qquad
 \KH_{ij}=\big(\Phspnpo,\mathcal I_{ij};\boldsymbol{s}_{ij}\big)\,.
\eeq
Here $\Phsp^{(n)}$ and $\Phspnpo$ denote the Born and real-emission
kinematics, respectively, including the incoming momentum fractions.
The corresponding integration measures are $\phsp_n$ and $\phspnpo$.
We denote the shower starting scales collectively by $\boldsymbol{s}$
and include in $\mathcal I$ the flavours, the colour flow and any
further information required to initialise the shower. At fixed
$\Phspnpo$ and flavours, the colour flow and the starting scales
can still depend on the FKS pair $(i,j)$.

It is useful to distinguish the origin of a contribution to the
cross section from the type of event passed to the shower. In the
MadGraph7 implementation of \Drmatch\ (sect.~\ref{sec:impl}), the
$(n+1)$-body events passed to {\tt Pythia8} are all $\clH$ events.
They fall into two mutually exclusive classes,
\beq
 \clH=\mathbb W\cup\mathbb F\,.
 \label{HeqWF}
\eeq
For a $\mathbb W$ event we combine, before unweighting, part of
the hard contribution with the first resolved emission off an
$\clS$ event at the same $\Phspnpo$. An $\mathbb F$ event carries
the real-emission remainder. For example, in a shower dead zone
all resolved real radiation gives rise to $\mathbb F$ events.
Elsewhere the weights of both classes can be non-zero at the
same $\Phspnpo$. The only $\clS$ events passed to {\tt Pythia8}
are those for which MadGraph7 generates no resolved emission.

\vskip 0.2truecm
\noindent $\bullet~${\em The FKS-sum.}
The analogues of eqs.~(\ref{two:CSint}) and~(\ref{two:DSint}) give,
in both \ccc{} and \ddd,
\beq
 \density{\Stot}{\phi_n}
 =\int d^3\meas\,\sum_{(i,j)}
       \frac{d\sigmaDS_{ij}}{\phsp_n\,d^3\meas}.
 \label{qcd:S}
\eeq
Here one sums over all pairs that project onto the given Born
process. In \ddd{} each counterevent retains its own
projection. The sector Jacobians are included in the integrand
upon mapping the radiation variables onto a common unit cube.
The sum is performed before unweighting, at fixed $\KS$.

\vskip 0.2truecm
\noindent $\bullet~${\em The $kl$-sum.}
At fixed real kinematics $\Phspnpo$ (associated with the
measure $\phspnpo$) and flavour structure we have
\beqn
 H_{ij}^{\rm \ccc}\equiv\density{\sigmaDH_{ij}}{\phi_{n+1}}
 &=&\Delta_{ij}\left[\Sc_{ij}\density{\sigmaE}{\phi_{n+1}}
                -\density{\sigmaMC_{ij}}{\phi_{n+1}}\right],
 \label{qcd:HC}\\
 H_{ij}^{\rm \ddd}\equiv
 \density{\widehat\sigma_{ij}^{(\Delta,\clH)}}{\phi_{n+1}}
 &=&\Sc_{ij}\sum_{(k,l)}H_{kl}^{\rm \ccc}.
 \label{qcd:HD}
\eeqn
Equation~(\ref{qcd:HD}) is the analogue of eq.~(\ref{two:partition})
for $\clH$ events.
Each term in the sum must be computed with its own underlying Born
configuration, phase-space limits and $\Delta_{kl}$, and expressed
in the same measure $\phspnpo$. In particular, one cannot in general
pull $\Delta_{kl}$ out of the sum. Since $\sum_{(i,j)}\Sc_{ij}=1$,
$\sum_{(i,j)}H_{ij}^{\rm \ddd}=\sum_{(i,j)}H_{ij}^{\rm \ccc}$. This equality
need not survive showering, since the outer pair $(i,j)$ of FKS indices
can affect the colour flow and the starting scales in $\KH_{ij}$.

\vskip 0.2truecm
\noindent $\bullet~${\em From $\clS$ to $\clH$ events.}
Let $h$ label a possible first branching of an $\clS$ event.
For a given $h$, inverting the shower map at $\Phspnpo$ gives
the branching variables $\vec\zeta_h$ and the underlying Born kinematics
$\Phsp_h^{(n)}$. We denote the corresponding Born configuration
by $\KS_h$. Different histories leading to the same $\Phspnpo$
can thus probe different Born points in eq.~(\ref{qcd:S}).
We denote by $T_h$ the contribution to the $(n+1)$-body
differential cross section originating from the first emission
of an $\clS$-event shower through the branching history $h$,
inclusive in all subsequent emissions. Equations~(\ref{two:transferC})
and~(\ref{two:transferD}) then become
\beq
 T_h\equiv\fromshower{h}{\phi_{n+1}}
 =\left.\density{\Stot}{\phi_n}\right|_{\KS_h}
 \frac{d{\cal P}^{(1)}_h(\KS_h)}{d\vec\zeta_h}\,
 \left|\frac{\partial(\phi_{n,h},\vec\zeta_h)}{\partial\phi_{n+1}}\right|.
 \label{qcd:transfer}
\eeq
The probability $d{\cal P}^{(1)}_h$ is inclusive in subsequent
emissions. For an interleaved shower all competing channels must
have evolved without branching down to the scale of $h$. The
corresponding Sudakov factor differs in general from $\Delta_{ij}$,
whose stopping scales can differ from one colour connection to
another. Evolving down to the shower cutoff, one must have
$\FMC^{(0)}(\KS;1)+\sum_h\int d{\cal P}^{(1)}_h(\KS)=1$
at each Born point.

We need only the first branching and the evolution conditional
on it. In QCD the full shower need not factorise as in
eq.~(\ref{eq:born-a}). Radiation off one leg can change the colour
partner and the available phase space of another.

\subsection{Combining $\clS$- and $\clH$-event contributions
\label{sec:qcd:combine}}
In this section we keep the shower fixed and investigate whether
we can combine, before unweighting, the whole hard contribution
$H_{ij}^\Upsilon$ of eqs.~(\ref{qcd:HC}) and~(\ref{qcd:HD}),
including the MC subtraction, with only a fraction of the
contribution due to the first emission off an $\clS$ event at
the same $(n+1)$-body kinematics. The key issue is that the
subsequent shower evolution may depend on how such kinematics
have been obtained.

As was anticipated at the end of sect.~\ref{sec:two:scales}, in
MadGraph7 we combine the entire first-emission contribution with only
part of the hard one, for reasons of sampling efficiency and
phase-space coverage. Thus, for all the \Drmatch\ results of
sect.~\ref{sec:res} we shall use the $\clW$ and $\clF$ events
introduced in eq.~(\ref{HeqWF}) and discussed in detail in
sect.~\ref{sec:impl}, without applying the partial
transfer discussed here.

We present the fixed-shower construction here to show how one
can reduce the fraction of negative weights while leaving all
predictions of \Dmatch\ unchanged. The resulting identity between
generating functionals also allows us to identify the approximations
made in the MadGraph7 implementation.

A shower history need not correspond to a unique FKS pair. For
definiteness, assign each history to one pair, denoted by
$h\to(i,j)$, counting each inverse solution once. This assignment
is the same in \ccc{} and \ddd. The $kl$-sum does not repartition the
branching probabilities in eq.~(\ref{qcd:transfer}).
Denote by $\KH_h$ the state left by the branching $h$, including
all the information required to resume the shower. We write
\beq
 \F_{ij}[u]=\FMC(\KH_{ij};u)\,,\qquad
 \F_h[u]=\FMC(\KH_h;u)\,.
 \label{qcd:showerStates}
\eeq
The two configurations have the same $\Phspnpo$, but can differ
in their colour connections and starting scales. This is the QCD
analogue of the two showers in eq.~(\ref{two:origins}).

For either choice of $\Upsilon$, eqs.~(\ref{two:C1}),~(\ref{two:C2})
and~(\ref{two:D1}),~(\ref{two:D2}) give the combined density
\beq
 \widetilde H_{ij}^\Upsilon=H_{ij}^\Upsilon+\sum_{h\to(i,j)}v_{ij,h}\,T_h .
 \label{qcd:W}
\eeq
We have allowed for the possibility of transferring only a fraction
$v_{ij,h}$ of $T_h$, as in eq.~(\ref{two:commonweight}). Thus,
$v_{ij,h}$ can play the role of the probability $P(x_M,z_i)$
of eq.~(\ref{two:transferx}), namely that the shower following
the branching $h$ passes a veto such that the subsequent evolution
is described by $\F_{ij}[u]$. We shall return to this probabilistic
interpretation below. Adding
and subtracting the transferred term as in eq.~(\ref{two:reshuffle}),
we obtain the QCD counterpart of eqs.~(\ref{two:fullC})
and~(\ref{two:fullD}),
\beqn
 \FDr^\Upsilon[u]&=&\int\phsp_n\,\density{\Stot}{\phi_n}\,
                         \FMC^{(0)}(\KS;u)
 \nonumber\\*
 &+&\sum_{(i,j)}\int\phspnpo\,\Bigg\{\widetilde H_{ij}^\Upsilon\,\F_{ij}[u]
 \nonumber\\*
 &&\qquad+\sum_{h\to(i,j)} T_h
     \Big[\F_h[u]-v_{ij,h}\F_{ij}[u]\Big]\Bigg\}
 =\FD^\Upsilon[u].
 \label{qcd:rho}
\eeqn
We stress that the separation of the two contributions
in curly brackets in eq.~(\ref{qcd:rho}) does not coincide
with that between $\clW$ and $\clF$ events introduced in
sect.~\ref{sec:qcd:sums}. In the former case the remainder
is of shower origin, whereas in the latter it is of hard
origin.
At the purely algebraic level, setting $v_{ij,h}=1$
for all histories reproduces the reshuffling of
eq.~(\ref{two:reshuffle}), whereby the entire
contribution of shower origin enters the combined
short-distance cross section. However, if $v_{ij,h}$ is
interpreted as the probability of passing a veto, such
a choice is possible only if $\F_h[u]=\F_{ij}[u]$
for arbitrary $u$, as discussed below.
In order to prove the rightmost equality
in eq.~(\ref{qcd:rho}) for any $u$, insert eq.~(\ref{qcd:W}) in the
middle side of eq.~(\ref{qcd:rho}). The terms proportional
to $v_{ij,h}$ cancel. Changing variables back to
$\phi_{n,h},\vec\zeta_h$ in the terms $T_h\F_h[u]$ then reconstructs,
together with the no-emission term, the full Born shower as in
eq.~(\ref{two:largest}). The equality holds separately for \ccc{} and \ddd.

\vskip 0.2truecm
\noindent $\bullet~${\em Shower histories and competing branchings.}
It is important to distinguish the sum over shower histories
in eq.~(\ref{qcd:W}) from that implicit in the Sudakov factor
entering the first-branching probability of
eq.~(\ref{qcd:transfer}).

In the former case, we fix the $(n+1)$-body kinematics
and flavours, and determine all possible ways in which
such a configuration can have been obtained through the
first emission of an $\clS$-event shower. Each of these
possibilities corresponds to a history $h$, whose underlying
Born configuration $\KS_h$ and branching variables
$\vec\zeta_h$ are determined by inverting the shower map.
For a given $(i,j)$, we retain in eq.~(\ref{qcd:W}) those
histories assigned to that FKS pair.

Conversely, in order to compute the probability that a
given branching $h$ be the first to occur, we must fix
its underlying Born configuration $\KS_h$, and require
that no branching have occurred at a larger value of the
evolution variable. Thus, the Sudakov exponent involves
a sum over all branching channels available to $\KS_h$,
integrated over the corresponding radiation phase spaces
above the scale of $h$. In particular, these branchings
need not lead to the $(n+1)$-body kinematics or even to
the flavour configuration associated with $h$.

These considerations apply to both final- and initial-state
radiation. As an example of the latter, consider the
real-emission process $q\bar q\to Vg$. The gluon can have
been emitted by either of the incoming partons, the two
histories corresponding in general to different Born
momentum fractions. Consider the history associated with
the branching $q\to qg$. In computing its Sudakov factor
one must also account, among other things, for the
possibility that the incoming quark originate from a
$g\to q\bar q$ branching. The latter would give rise to
the real-emission process $g\bar q\to V\bar q$, and
therefore cannot contribute to the sum in
eq.~(\ref{qcd:W}) for $q\bar q\to Vg$.

In the case of initial-state radiation, the PDF ratios
characteristic of backward evolution enter both the
differential branching kernel and the Sudakov exponent.
Returning to the example of $q\to qg$, denote by $x_B$
the momentum fraction of the quark entering the Born
subprocess and by $x_B/z$ that of its parent. In the
collinear limit, to lowest order and at a common scale,
the quark PDF in the Born term of eq.~(\ref{qcd:S})
combines with the PDF ratio in eq.~(\ref{qcd:transfer})
to give
\beq
 f_q(x_B)\,\frac{dz}{z}\,\frac{f_q(x_B/z)}{f_q(x_B)}
 =\frac{dz}{z}\,f_q(x_B/z)\,.
\eeq
Thus, upon including the PDF of the other incoming parton,
one recovers the parton luminosity appropriate to the
real-emission configuration, as is necessary for the
cancellation of the MC counterterm in
eq.~(\ref{qcd:HC}) at the first non-trivial perturbative
order.

With these branching probabilities and the original
subsequent evolution, the cancellation of the terms
proportional to $v_{ij,h}$ in eq.~(\ref{qcd:rho}) restores
the full $\clS$-event shower for arbitrary $u$.
Hence \Drmatch\ retains the NLO accuracy of \Dmatch\ and
its logarithmic accuracy for every observable for which
the latter has been established.

\vskip 0.2truecm
\noindent $\bullet~${\em Shower scales and positivity.}
Equation~(\ref{qcd:rho}) holds for any $0\le v_{ij,h}\le1$.
To give the square bracket in that equation a probabilistic
interpretation, we choose a veto on the evolution following $h$
such that the conditional generating functional of the showers
passing it is $\F_{ij}[u]$ for arbitrary $u$. We then set
$v_{ij,h}$ equal to the probability of passing the veto.
For example, if $\KH_h$ and $\KH_{ij}$ differ only in the
upper scale of the same ordered shower, $s_h$ and $s_{ij}<s_h$
respectively, $v_{ij,h}$ is the probability of no branching on
any competing line between $s_h$ and $s_{ij}$. This is precisely
$P(x_M,z_i)$ in eq.~(\ref{two:transferx}). We take $v_{ij,h}=1$
for identical showers. If, e.g.~owing to different colour
connections, we cannot identify a common evolution, we take
$v_{ij,h}=0$. The showers failing the veto carry the sign of
$T_h$ and are distinct from the real-emission remainder assigned
to $\clF$ events in sect.~\ref{sec:impl}.

Where do the MC counterterms cancel if we transfer only part
of $T_h$? Denote by $T_h^{[1]}$ the term of relative $\ord(\as)$
in eq.~(\ref{qcd:transfer}) and by $v_{ij,h}^{[0]}$ the zeroth-order
term of $v_{ij,h}$. At this order no further emission occurs, so
$\F_h$ and $\F_{ij}$ give the same value of an infrared-safe
observable at $\Phspnpo$. The contribution of $h$ in
eq.~(\ref{qcd:rho}) is therefore
\beq
 \underbrace{v_{ij,h}^{[0]}T_h^{[1]}}_{\text{in }\widetilde H_{ij}^\Upsilon}
 +\underbrace{(1-v_{ij,h}^{[0]})T_h^{[1]}}_{\text{remainder}}
 =T_h^{[1]}\,.
\eeq
Summing over $h$ at fixed $\Phspnpo$ and flavours, we must
recover $\sum_{(i,j)}d\sigmaMC_{ij}/d\phi_{n+1}$, with consistent
PDFs and Jacobians and any required azimuthal average understood.
This sum cancels the MC subtraction in $\sum_{(i,j)}H_{ij}^\Upsilon$,
since $\Delta_{ij}=1+\ord(\as)$ in eqs.~(\ref{qcd:HC})
and~(\ref{qcd:HD}). For a pure scale veto at fixed scales,
$v_{ij,h}^{[0]}=1$ and the cancellation takes place entirely in
$\sum_{(i,j)}\widetilde H_{ij}^\Upsilon$. For $v_{ij,h}=0$ the whole
contribution of $h$ comes from the remainder.
At fixed Born configuration, expanding the no-emission probability
in the first term of eq.~(\ref{qcd:rho}) gives minus the integral
of the branching rates over {\em all} competing channels.
Multiplied by the Born weight, this cancels the integrated MC
counterterm entering eq.~(\ref{qcd:S}) with a plus sign, each
history retaining its own Born projection. These two cancellations
ensure NLO accuracy up to shower-cutoff power corrections, as in
ordinary MC@NLO~\cite{Frixione:2002ik,Alwall:2014hca}. They need
not occur separately for each FKS pair and imply no positivity
condition on the individual $\widetilde H_{ij}^\Upsilon$ or on
eq.~(\ref{qcd:S}).

As far as positivity is concerned consider, for simplicity,
a single history $h\to(i,j)$ in
eq.~(\ref{qcd:W}), with $H_{ij}^\Upsilon<0$ and $T_h>0$.
Combining the fraction $v_{ij,h}$ of $T_h$ with $H_{ij}^\Upsilon$
and keeping the showers that fail the veto as a separate sample,
we reduce the sum of the absolute weights per unit of
real-emission phase space by
\beq
 |H_{ij}^\Upsilon|+T_h
 -\left|H_{ij}^\Upsilon+v_{ij,h}T_h\right|-(1-v_{ij,h})T_h
 =2\min\!\left(-H_{ij}^\Upsilon,v_{ij,h}T_h\right)\,.
 \label{eq-rho-comparison:gain}
\eeq
Thus, any $v_{ij,h}>0$ entails a gain, even if $\widetilde H_{ij}^\Upsilon$
remains negative. The gain saturates as soon as $\widetilde H_{ij}^\Upsilon$
becomes non-negative, i.e.~when $v_{ij,h}T_h\ge -H_{ij}^\Upsilon$.
This suggests that, in QCD, one may achieve a substantial reduction
in the fraction of negative weights at fixed shower even if only
part of the first-emission contribution can be combined with the
hard one.

\vskip 0.2truecm
\noindent $\bullet~${\em Which shower for the combined contribution?}
Let us again consider a single history $h\to(i,j)$, and set
$v_{ij,h}=1$ in eq.~(\ref{qcd:rho}). The quantity in curly brackets
in that equation can be written in either of two equivalent forms
\beq
 \begin{aligned}
 H_{ij}^\Upsilon\,\F_{ij}[u]+T_h\,\F_h[u]
 &=\widetilde H_{ij}^\Upsilon\,\F_{ij}[u]
   +T_h\big[\F_h[u]-\F_{ij}[u]\big]\\
 &=\widetilde H_{ij}^\Upsilon\,\F_h[u]
   +H_{ij}^\Upsilon\big[\F_{ij}[u]-\F_h[u]\big]\,,
 \end{aligned}
 \label{qcd:whichShower}
\eeq
where $\widetilde H_{ij}^\Upsilon=H_{ij}^\Upsilon+T_h$.
Suppose now that we neglect the term proportional to the difference
of shower functionals in either line of eq.~(\ref{qcd:whichShower}).
In both cases we unweight the same $\widetilde H_{ij}^\Upsilon$. What differs
is the state from which we start the shower, namely $\KH_{ij}$
in the first case and $\KH_h$ in the second.

Both omitted terms vanish at $u=1$. Furthermore, since $\KH_{ij}$
and $\KH_h$ have the same $\Phspnpo$, the difference of shower
functionals starts at $\ord(\as)$ for an infrared-safe observable.
Since both $H_{ij}^\Upsilon$ and $T_h$ are themselves of relative
$\ord(\as)$, either approximation affects the fixed-order expansion
only beyond NLO.

From the viewpoint of logarithmic accuracy, however, the second choice
might be preferable. Indeed, while $T_h$ features the soft and
collinear enhancements characteristic of the first shower emission,
these are cancelled in $H_{ij}^{\Upsilon}$ by the MC
counterterms. Thus, with the second choice it is the less singular of
the two contributions that multiplies the difference of shower
functionals. The consequences of this observation for the logarithmic
accuracy of the matching prescription deserve further investigation.

In practice, the second choice requires that the information
necessary to resume the shower after the branching $h$ be made
available to the shower MC. One could envisage supplementing the
Les Houches event record with this information, irrespective of
which program generates the first emission.

\subsection{Implementation in MadGraph7\label{sec:impl}}
In MadGraph7~\cite{Argyropoulos:2026dte}
we generate the first resolved emission off an $\clS$ event with
a probability computed from the MC counterterms. In a $\clW$
event we combine the full contribution of this emission with
part of the real contribution and the corresponding MC subtraction.
We generate the real-emission remainder separately as $\clF$
events. There is thus no separate sample of showers failing
the veto of sect.~\ref{sec:qcd:combine}.
For both terms in the $\clW$ weight we pass the same
configuration $\KH_{ij}$ to
\mbox{{\tt Pythia8}~\cite{Sjostrand:2014zea,Bierlich:2022pfr}}.
The diagram on p.~\pageref{fig:mg:flow} shows how, starting from
a given Born configuration, one obtains the three classes of
events $\clS$, $\clW$ and $\clF$.

In this section we consider only unmerged samples: FxFx
should be inherited straightforwardly from the \Dmatch\ one.
We shall present a sample of FxFx results in sect.~\ref{sec:res}.
This section is organised by topics, which follow logically from
one another -- we give here the briefest synopsis of the arguments
each of them covers, indicating in italics the short phrases that
identify them in what follows.

How do we distribute the NLO weight of a given Born configuration
among the three classes of events? We first collect the contributions with
the same underlying Born configuration ({\em Summing over FKS sectors}).
In {\em The first emission} we describe how the different branchings
compete and how we obtain the probability of no resolved emission.

{\em The short-distance cross sections} show how, in $\clW$ events,
the first emission can compensate the excess of the MC counterterm
over the real contribution before unweighting. In
{\em The real-emission remainder in QCD} we explain why we need
$\clF$ events both in shower dead zones and in regions that the
shower populates only rarely.

We suppress initial-state radiation (ISR) at low scales.
In {\em Ordered subtraction in ISR} we explain how we restore
part of the real contribution to $\clF$ events and compensate
this restoration without affecting harder first emissions.
{\em The ISR restoration profile}
controls how much we restore near the cutoff.

In {\em The generating functional} we specify how {\tt Pythia8}
showers each class of events. We then examine how varying the upper bound on the real contribution
combined with the first emission affects predictions in the toy
model and in QCD ({\em The role of $r$}).

Upon integration over the radiation variables, the three contributions
add up to the NLO weight we started from ({\em Normalisation}).
In {\em Relation to \Dmatch} we explain why the two prescriptions
can nevertheless give different distributions. We then discuss
under which conditions we retain {\em NLO accuracy} and when
negative weights can still arise ({\em Positivity}).
In {\em What would change with the $kl$-sum?} we consider the case
in which the same real-emission configuration admits several
underlying Born configurations.

In {\em Event generation} we describe how MadGraph7 uses folding
and two independent lists of trial emissions to compute the
weights and check their sum at each Monte Carlo draw. Finally,
in {\em Generation cuts} we distinguish the cuts that enter this
calculation from those that can be deferred until just before
unweighting.

\begin{figure}[!tp]
  \centering
  \includegraphics[width=0.8\textwidth]{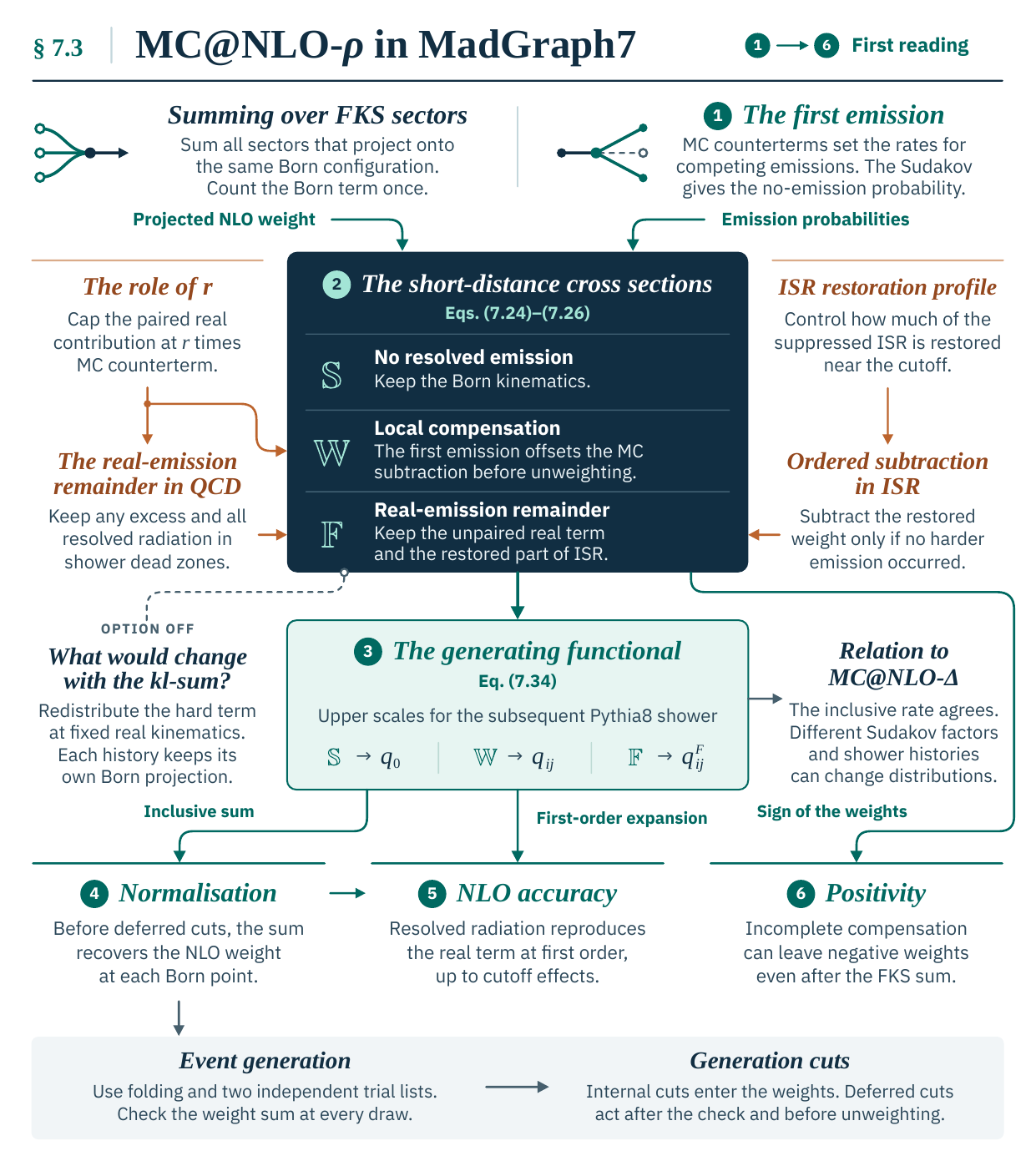}
  \caption{Operations needed for the implementation of \Drmatch\ into
  MadGraph7. See the text for details.}
  \label{fig:phys-scheme}
\end{figure}

The reader primarily interested in understanding the physics of the
prescription may limit a first reading of this section to
{\em The first emission}, {\em The short-distance cross sections},
{\em The generating functional}, {\em Normalisation},
{\em NLO accuracy}, and {\em Positivity}. Even within the first
of these, the details of the construction of the branching rate
can be skipped at first, concentrating on the motivations underlying
the separation of the real contribution into two parts.
The central equations of this section are~(\ref{mg:W})--(\ref{mg:S})
and~(\ref{mg:gf}). A schematic description of these operations is
given in fig.~\ref{fig:phys-scheme}.

\vskip 0.2truecm
\noindent $\bullet~${\em Summing over FKS sectors.}
The prescriptions considered here all employ the FKS-sum of
eq.~(\ref{qcd:S}) and omit the $kl$-sum of eq.~(\ref{qcd:HD}) --
we shall comment on that later on.
We therefore set $\Upsilon=\mathrm{\ccc}$ in the formulae below.
This applies to $\rho^r$, $\rho^{\text{folding}}$ and $\rho$,
as well as to MC@NLO and \Dmatch, with or without folding.
The correspondence with \ccc{} refers solely to the two sums.
In MadGraph7 we set {\tt FKSExplicitSum} to true and
{\tt MCExplicitKLSum} to false. At fixed $\KS$ we
include the Born contribution once and sum the $\clS$-event
contributions of the FKS sectors in the integration channel
before taking the absolute value for unweighting. The MC
counterterm in each real-emission sector retains its own Born
projection. The sum over competing emissions off a given Born
state in eq.~(\ref{mg:unit}) is distinct from the $kl$-sum at
fixed $\Phspnpo$.
In the public version of MadGraph5\_aMC@NLO the default for
\Dmatch\ is \aaa{}. Thus the \Dmatch\ results of sect.~\ref{sec:res}
already benefit from the reduction in the fraction of negative
weights due to the FKS-sum in MadGraph7 -- see ref.~\cite{Frederix:2026qsf}.

In an ordered FKS pair $(i,j)$, $i$ is the final-state FKS parton
and $j$ its initial- or final-state sister. We denote by
$\ell=\ell(i,j)$ the Born leg obtained by clustering $i$ and $j$;
we also denote the three radiation variables integrated over in
eq.~(\ref{qcd:S}) by $\meas=(\chi_{r,1},\chi_{r,2},\chi_{r,3})$ --
these are coordinates on a unit cube common to all FKS sectors.
At fixed Born kinematics the map from $\meas$
to the radiation variables $(\xi_i,y_{ij},\varphi_i)$ depends in
general on $(i,j)$. In the partonic c.m.\ frame these variables
are, respectively, the rescaled energy of parton $i$, the cosine
of the angle between $i$ and $j$, and an azimuthal angle
(see eq.~(2.7) of ref.~\cite{Frederix:2020trv}).

For $\clH$ events we use the same integration variables
$(\phi_n,\meas)$. For given flavours and $(i,j)$ the FKS map
determines $\Phspnpo$ from $\Phsp^{(n)}$ and $\meas$. With
$J_{ij}=\abs{\partial\phi_{n+1}/\partial(\phi_n,\meas)}$,
the densities in the measure $\phsp_n\,d^3\meas$ read
\beq
 \begin{aligned}
 \mgReal_{ij}
   &=J_{ij}\Sc_{ij}\density{\sigmaE}{\phi_{n+1}}\,,\\
 \mgMC_{ij}
   &=J_{ij}\density{\sigmaMC_{ij}}{\phi_{n+1}}\,.
 \end{aligned}
 \label{mg:RM}
\eeq
For given $(i,j)$ and
flavours we first add, with their signs, all terms contributing
to the MC subtraction, including the soft and collinear
replacements and their overlap. If the sum is negative we set
$\mgMC_{ij}$ to zero throughout the construction of the first
emission and the splitting of the real contribution described
below.

At fixed $\KS$, including the Born flavours and colour flow, and
with $\mgBorn=d\sigmaB/d\phi_n$, the NLO cross section projected
onto the Born reads
\beq
 \density{\sigma_{\rm NLO}}{\phi_n}
 =\mgBorn+\mgVC+\int d^3\meas\,\sum_{(i,j)}
        \left(\mgReal_{ij}+\mgCt_{ij}\right).
 \label{mg:nlo}
\eeq
In eq.~(\ref{mg:nlo}),
$\mgVC\equiv\varsigma^{(\mathrm V)}+\varsigma_{\rm int}^{(c)}$
is the sum of the finite part of the renormalised one-loop
contribution and the integrated soft and collinear subtraction
terms. The signed local FKS counterevents and the
finite initial-state mass-factorisation remnants enter $\mgCt_{ij}$
under the radiation integral.
The MC counterterms cancel between $\clS$ and $\clH$ events
in forming eq.~(\ref{mg:nlo}), before the restriction on their
sign discussed above. The FKS-sum includes a sum over real flavours.

\vskip 0.2truecm
\noindent $\bullet~${\em The first emission.}
We reconstruct the evolution variable $q_{ij}$ of the
{\tt Pythia8} simple shower from the FKS momenta at $\Phspnpo$.
In general $q_{ij}$ differs from the $\pt$ of the emitted parton.
The choice of ordering variable does not fix the branching
probability. In particular, we use the phase space and the
large-scale damping of the MC counterterms.
We set $q_0=\max(1~{\rm GeV},q_{\rm hf})$,
where $q_{\rm hf}$ is $\sqrt{2}$ times the larger of the masses of the
two incoming Born partons. For all mass thresholds in this
subsection we use $1.5$~GeV for charm, $4.8$~GeV for bottom
and zero otherwise.

For each coloured Born leg $\ell$ we choose a trial emission density
$g_\ell(\meas)$. At fixed $\KS$, $g_\ell(\meas)\,d^3\meas$ is the
expected number of trial emissions off leg $\ell$ in $d^3\meas$
in each of the two lists described below. For instance, for radiation
off a massless final-state parton we use, up to the technical
cutoffs of the FKS map,
\beq
 g_\ell(\meas)\,d^3\meas =
 \frac{0.4\,C_\ell}{\pi}\,
 \frac{d\hat\xi_i}{\hat\xi_i}\,
 \frac{d\hat y_{ij}}{\hat y_{ij}}\,
 \frac{d\varphi_i}{2\pi}\,
 \Theta\!\left(\sqrt{\hat s_B}\,\hat\xi_i\sqrt{\hat y_{ij}}
                  >1~{\rm GeV}\right),
 \label{mg:trial}
\eeq
where $\hat\xi_i=\xi_i/\xi_i^{\max}$, $\hat y_{ij}=(1-y_{ij})/2$
and $\sqrt{\hat s_B}$ is the partonic c.m.\ energy at the Born level.
Here $C_\ell=C_F$ for a quark or antiquark and $C_\ell=C_A$ for
a gluon. The coefficient $0.4$ plays the role of a large fixed
coupling. The soft and collinear enhancements are manifest.

Before specifying the branching rate, let us explain why we do
not implement eq.~(\ref{qcd:rho}) with $v_{ij,h}=1$ directly.
We would have to evaluate the first-emission density of
eq.~(\ref{qcd:transfer}) for the shower under consideration and
resume its evolution from the state left by the branching $h$.
At the same $\Phspnpo$ this state can differ from $\KH_{ij}$
both in the shower starting scales and in the colour connections.
As far as the subsequent shower of a $\clW$ event is concerned,
starting it from $\KH_{ij}$ amounts to dropping the term
$T_h(\F_h[u]-\F_{ij}[u])$ in the first line of
eq.~(\ref{qcd:whichShower}). We thus give up, in general, the equality
with \Dmatch\ for arbitrary $u$.
For infrared-safe observables, however, the effects of this
replacement are beyond NLO accuracy.

Why, then, do we not combine the {\em whole} hard contribution
with the first emission? Consider a fixed pair $(i,j)$ and take,
for simplicity, a branching rate $\mgMC_{ij}/\mgBorn$, with
$\mgBorn>0$ and $q_{ij}>q_0$. Suppose we wished to generate the
full hard term by reweighting the first emission. Since in
MadGraph7 the two terms carry the same Sudakov factor, the weight
to be added to the $\clS$-event density would be
\beq
 \frac{\mgReal_{ij}-\mgMC_{ij}}{\mgMC_{ij}/\mgBorn}
 =\mgBorn\left(\frac{\mgReal_{ij}}{\mgMC_{ij}}-1\right),
 \qquad \mgMC_{ij}>0\,.
 \label{mg:reweight}
\eeq
Precisely where we seek to compensate a negative hard contribution,
i.e.~for $0\le\mgReal_{ij}<\mgMC_{ij}$, this weight lies between
$-\mgBorn$ and zero. Conversely, where the MC counterterm is
damped, the weight can become arbitrarily large, thus impairing
the efficiency of unweighting. Where $\mgMC_{ij}=0$ and $\mgReal_{ij}>0$,
as in a shower dead zone, the first emission cannot sample the
real contribution at all.

We therefore limit the part of $\mgReal_{ij}$ that we combine
with the first emission in $\mathbb W$ events to a multiple of
$\mgMC_{ij}$, leaving the negative part of the difference
unchanged. We assign the excess to $\mathbb F$ events and sample
it at the integration points of eq.~(\ref{mg:nlo}), independently
of the trial emissions. This separation is useful even for
identical subsequent showers,
in which case only the sum of the two densities enters the
generating functional.

Let $r\ge1$. For $\mgBorn>0$,
$\mgReal_{ij}>0$, $q_{ij}>q_0$ and $g_\ell(\meas)>0$ we set
\beq
 \begin{aligned}
 \mgPaired_{ij}
   &=\min\left(\mgReal_{ij},r\,\mgMC_{ij}\right),\\
 \mgOmega_{ij}
   &=(1-\omega_{ij})\,\mgPaired_{ij}\,,\\
 a_{ij}&=\kappa_\ell\,\omega_{ij}\,,\\
 \Gamma_{ij}&=a_{ij}\lambda_{ij}\,\frac{\mgMC_{ij}}{\mgBorn}\,.
 \end{aligned}
 \label{mg:rate}
\eeq
Here $\mgPaired_{ij}$ is the part of the real contribution
available for combination with the first shower emission, with
$r$ setting its upper bound relative to the MC counterterm.
The ISR regulator $\omega_{ij}$, defined in eq.~(\ref{mg:omega}),
suppresses the ISR branching rate at small $q_{ij}$ and is equal
to one for final-state radiation. We denote by $\mgOmega_{ij}$
the part of $\mgPaired_{ij}$ removed by the ISR regulator.
The factor $\kappa_\ell$, common to all pairs
and flavours radiating off leg $\ell$, limits their total
branching rate. Thus $a_{ij}$ combines this restriction with the
ISR regulator. The factor $\lambda_{ij}$ accounts for the
evolution of the coupling and, where applicable, the PDFs from
the hard scales to $q_{ij}$. Finally, $\Gamma_{ij}$ is the
branching rate per unit $d^3\meas$.
All four quantities on the l.h.s.\ of eq.~(\ref{mg:rate}) vanish
outside the region specified above. Note that $r$ bounds
$\mgPaired_{ij}$, whereas the full positive $\mgMC_{ij}$ enters
$\Gamma_{ij}$, subject to the common bound on the leg.

Why introduce an ISR regulator if the cutoff $q_0$ already renders
the integrated branching rate finite? A gluon of sufficiently long
transverse wavelength cannot resolve the individual colour charges
in the incoming hadron. As in {\tt Pythia8}~\cite{Sjostrand:2014zea,Bierlich:2022pfr},
we model this colour screening by damping the ISR rate already
above $q_0$. Omitting this damping would reduce the probability of
reaching $q_0$ without a resolved emission and could thus deplete
the small-recoil region in Drell--Yan production, for example.
To reproduce the full real-emission density for $q_{ij}>q_0$
at finite $\ptz$, we must restore $\mgOmega_{ij}$ to the resolved
cross section at first order in $\as$. Setting the ISR restoration
profile $\psi_{ij}$ to one everywhere would suffice for this purpose.
However, since the
no-emission probability can be sizeable at $q_0$, the restored
contribution would then turn on abruptly at an unphysical threshold,
possibly giving rise to a spurious shoulder in the recoil spectrum.
For $q_0<\ptz$ we therefore use the ISR restoration profile of
eq.~(\ref{mg:profile}) to turn on this contribution smoothly
between $q_0$ and $\ptz$, without changing the branching rate.

In order to better understand the role of $r$, consider the
difference between the real
contribution and its MC counterterm. Under the conditions of
eq.~(\ref{mg:rate}), for $\mgMC_{ij}>0$ one has
\beq
 \frac{\mgPaired_{ij}}{\mgMC_{ij}}-1
 =\min\left(\frac{\mgReal_{ij}}{\mgMC_{ij}}-1,\,r-1\right).
 \label{mg:cap}
\eeq
Thus the negative part of the difference is unchanged, while its
positive part is bounded by $(r-1)\mgMC_{ij}$. This limits the
weight to be combined with the first emission where the MC
counterterm is small compared with the real contribution. The
excess $\mgReal_{ij}-\mgPaired_{ij}$ contributes to the weight
of $\mathbb F$ events. For $r>1$ the real contribution is unchanged
in a neighbourhood of $\mgReal_{ij}=\mgMC_{ij}>0$.

The precise value of $r$ is a matter of choice. In the simulations
of sect.~\ref{sec:res} we have set $r=3/2$, thus allowing a
positive difference of up to half the MC counterterm\footnote{The label
$r$ in $\rho^r$ of sect.~\ref{sec:res} is unrelated to this parameter.}.
For final-state radiation (FSR) and ISR we take
\beq
 \omega_{ij}=
 \begin{cases}
  1 & \text{for FSR},\\[4pt]
  \displaystyle\frac{q_{ij}^2}{q_{ij}^2+\ptz^2} & \text{for ISR},
 \end{cases}
 \qquad \ptz=2~{\rm GeV}.
 \label{mg:omega}
\eeq
We further set $a_{ij}$ and $\Gamma_{ij}$ equal to zero,
leaving $\mgPaired_{ij}$ and $\mgOmega_{ij}$ unchanged, if the Born
factorisation scale does not exceed $q_{\rm hf}$ or, for ISR,
if $q_{ij}$ is below the mass of the incoming parton on the
emitting side of the real process.

The evolution factor $\lambda_{ij}$ reads
\beq
 \lambda_{ij}=
 \begin{cases}
 \displaystyle\frac{\as^{\rm PS}(q_{ij})}{\as}
 &\text{for FSR},\\[9pt]
 \displaystyle\frac{\as^{\rm PS}\!\left(\sqrt{q_{ij}^2+\ptz^2}\right)}{\as}\,
 \frac{f_R(q_{ij})}{f_R(\mu_{F,R})}\,
 \frac{f_B(\mu_{F,B})}{f_B(q_{ij})}
 &\text{for ISR}.
 \end{cases}
 \label{mg:lambda}
\eeq
Here $\as$ in the denominator is the coupling of the real
matrix element at its renormalisation scale. We obtain $\as^{\rm PS}$
and the PDFs in eq.~(\ref{mg:lambda}) by querying a separate
instance of {\tt Pythia8}, without generating a branching.
Its default inputs are a one-loop coupling with
$\as^{\rm PS}(m_Z)=0.118$ and the internal PDF set~13.
The default PDF choice has two exceptions. For dijets and the FxFx samples
we take only the coupling from this instance. In these two cases
we use the hard-process PDFs in eq.~(\ref{mg:lambda}), evaluating
both $f_R(q_{ij})$ and $f_B(q_{ij})$ at $\max(q_{ij},2~{\rm GeV})$.
The subsequent shower is configured
independently. The number of active flavours in $\as^{\rm PS}$ is determined
at $q_{ij}$ also for ISR. The subscripts $R$ and $B$ refer to the
partons on the emitting side of the real and Born processes, at
their respective momentum fractions. Their hard factorisation
scales are $\mu_{F,R}$ and $\mu_{F,B}$. Unless all four PDFs
are positive we set the product of the two PDF ratios to one.

The luminosities in $\mgMC_{ij}$ and $\mgBorn$ are those of
the matrix elements. Thus, for positive PDFs, the factor in
$\Gamma_{ij}$ due to the PDFs on the emitting leg is
\beq
 \frac{f_R(q_{ij})}{f_B(q_{ij})}\,
 \left[
   \left.\frac{f_R(\mu_{F,R})}{f_B(\mu_{F,B})}\right|_{\rm ME}
   \frac{f_B(\mu_{F,B})}{f_R(\mu_{F,R})}
 \right]\,,
 \label{mg:PDF}
\eeq
where the ratio labelled ME is always computed with the PDFs of
the matrix elements. The factor in square brackets is unity
if the two sets give the same ratio at the hard scales.
Dropping this factor in $\Gamma_{ij}$ alone would in general spoil
the cancellation
against $\mgMC_{ij}$ at fixed PDFs, as can be seen from the term
proportional to $\lambda_{ij}-1$ in eq.~(\ref{mg:expansion}). The spectator
PDFs retain their matrix-element scales. At low scales one must also
specify how the PDFs are evaluated. For instance, a lower bound
on the scale of light-parton PDFs imposed in the backward
evolution of {\tt Pythia8} does not automatically apply to the
direct PDF queries in eq.~(\ref{mg:lambda}).

At fixed $\meas$ we choose the largest $\kappa_\ell\in[0,1]$
such that $\sum\Gamma_{ij}\le g_\ell(\meas)$, the sum running
over all pairs and flavours radiating off leg~$\ell$. In
particular, $\kappa_\ell=1$ if the sum vanishes. When the bound
is active, changing the trial density $g_\ell$ changes $\kappa_\ell$
and hence both the branching rate and the Sudakov factor of
eq.~(\ref{mg:unit}). At first order in $\as$, reducing $\kappa_\ell$
transfers weight from $\mathbb W$ to $\mathbb F$ events, leaving
their sum unchanged under the assumptions of eq.~(\ref{mg:expansion}).
The choice of $g_\ell$ can thus affect predictions beyond NLO.

We denote by $\mgSud(t)$ the probability that MadGraph7 generates
no emission harder than $t$. With the rates of eq.~(\ref{mg:rate}) we have
\beq
 \begin{aligned}
 \mgSud(t)
 &=\exp\left[-\int d^3\meas\,\sum_{(i,j)}
        \Gamma_{ij}\,\Theta(q_{ij}>t)\right],\\
 \mgSud(t)
 &=\mgSud(q_0)+\int d^3\meas\,\sum_{(i,j)}
      \mgSud(q_{ij})\,\Gamma_{ij}\,\Theta(q_{ij}\le t)\,.
 \end{aligned}
 \label{mg:unit}
\eeq
The second equality follows by integrating $d\mgSud$.
For $t\to\infty$ its r.h.s.\ is equal to one. Since
$\Gamma_{ij}=0$ for $q_{ij}\le q_0$, one has
$\mgSud(t)=\mgSud(q_0)$ for $t\le q_0$. This is the probability
of reaching $q_0$ without a resolved emission in MadGraph7.
An event which reaches $q_0$ can still radiate in {\tt Pythia8}.
The matching factors $\Delta_{ij}$ of eq.~(\ref{qcd:HC}) play
a different role. In \Dmatch\ the tabulated Sudakov factor for
a single colour line is continued from $1.01$~GeV to zero at
$0.5$~GeV. In \Drmatch\ these tables are used only to adapt
the integration grids.

\vskip 0.2truecm
\noindent $\bullet~${\em The short-distance cross sections.}
Of the three classes introduced in sect.~\ref{sec:qcd:sums}, only
$\clS$ events have Born kinematics. They have no emission above
$q_0$ in MadGraph7. Both $\mathbb W$ and $\mathbb F$ events count
as $\clH$ in the definition of $f_{\clH}$ in sect.~\ref{sec:res}.

We denote the densities of $\mathbb W$ and $\mathbb F$ events in
$\phsp_n\,d^3\meas$ by $\mgW_{ij}$ and $\mgF_{ij}$, respectively.
The analogue of $d\Stot/d\phi_n$ in eq.~(\ref{qcd:S}) depends on
the first-emission scale $t$ ($t=0$ for no emission). For a Born
configuration passing the cuts with $\mgBorn>0$ we obtain
\begin{align}
 \mgW_{ij}
 &=\mgSud(q_{ij})\left[
 a_{ij}\left(\mgPaired_{ij}-\mgMC_{ij}\right)
 +\Gamma_{ij}\,\densSrho{q_{ij}}\right],
 \label{mg:W}\\
 \mgF_{ij}
 &=\begin{aligned}[t]
 &\mgSud(q_{ij})\left[
 \mgReal_{ij}\Theta(q_{ij}>q_0)-\mgOmega_{ij}
 -a_{ij}\mgPaired_{ij}\right]
 \\
 &\quad+\mgSudSq{q_{ij}}\,\psi_{ij}\mgOmega_{ij}\,,
 \end{aligned}
 \label{mg:F}\\
 \densSrho{t}
 &=\begin{aligned}[t]
 &\density{\sigma_{\rm NLO}}{\phi_n}
 -\int d^3\meas\,\sum_{(i,j)}\mgSud(q_{ij})
 \Big[\mgReal_{ij}\Theta(q_{ij}>q_0)
 \\
 &\qquad-\mgOmega_{ij}-a_{ij}\mgMC_{ij}
 +\Theta(q_{ij}\ge t)\,\psi_{ij}\mgOmega_{ij}\Big]\,.
 \end{aligned}
 \label{mg:S}
\end{align}
The ISR restoration profile $\psi_{ij}$, defined in
eq.~(\ref{mg:profile}), controls how much of $\mgOmega_{ij}$
is restored to $\mathbb F$ events in eq.~(\ref{mg:F}) and
multiplies the corresponding ordered subtraction in eq.~(\ref{mg:S}).

In eq.~(\ref{mg:S}) we integrate over $\meas$ and sum over
$(i,j)$ at fixed $t$. The scale $q_{ij}$ under the integral
varies with $\meas$. For a $\clW$ event in eq.~(\ref{mg:W}) we
evaluate the resulting density at the scale $t=q_{ij}$ of the
generated emission. For a $\clS$ event we set $t=0$.
In the first term of eq.~(\ref{mg:W}) the real density enters
through $a_{ij}\mgPaired_{ij}$, and the MC subtraction through
$-a_{ij}\mgMC_{ij}$. The second term is the full first-emission
contribution generated by MadGraph7. In particular, the factor
$a_{ij}$ in $\Gamma_{ij}$ enters the branching probability
itself, whereas $v_{ij,h}$ in eq.~(\ref{qcd:W}) selects a
fraction of a contribution computed with a given branching
probability.

We can now return to the reweighting argument of
eq.~(\ref{mg:reweight}). Dividing eq.~(\ref{mg:W}) by the
first-emission probability density and using eq.~(\ref{mg:rate}),
we obtain the weight associated with the generated emission,
\beq
 \frac{\mgW_{ij}}{\mgSud(q_{ij})\,\Gamma_{ij}}
 =\densSrho{q_{ij}}
 +\frac{\mgBorn}{\lambda_{ij}}
 \left(\frac{\mgPaired_{ij}}{\mgMC_{ij}}-1\right),
 \qquad \Gamma_{ij}>0\,.
 \label{mg:emissionWeight}
\eeq
Replacing the $\clS$-event density and $\lambda_{ij}$ by their
lowest-order values, $\mgBorn$ and one, respectively, we obtain
$\mgBorn\mgPaired_{ij}/\mgMC_{ij}$. Thus the negative MC
subtraction cancels the Born term, leaving a weight between
zero and $r\mgBorn$. This bound applies only at lowest order
(see eq.~(\ref{mg:positive}) below).

For $q_{ij}>q_0$ the square bracket in eq.~(\ref{mg:F}) can be written as
\beq
 \mgReal_{ij}-\mgOmega_{ij}-a_{ij}\mgPaired_{ij}
 =\left(\mgReal_{ij}-\mgPaired_{ij}\right)
  +(\omega_{ij}-a_{ij})\mgPaired_{ij}\,.
 \label{mg:splitF}
\eeq
The first term on the r.h.s.\ is the part of the real contribution
excluded from the combination with the shower by the bound in
eq.~(\ref{mg:rate}). The second arises when a mass threshold or the
bound on the branching rate reduces $a_{ij}$ below $\omega_{ij}$.
The second line of eq.~(\ref{mg:F}) restores part of the real
contribution removed by the ISR regulator, as discussed below.

\vskip 0.2truecm
\noindent $\bullet~${\em The real-emission remainder in QCD.}
In a region inaccessible to all contributing shower histories
we have $\mgMC_{ij}=0$ and all the resolved radiation contributes
to $\mgF_{ij}$. The excess over $r\,\mgMC_{ij}$ can also be
sizeable where the MC counterterms are damped. Furthermore, even
for $\mgPaired_{ij}=\mgReal_{ij}$, the ISR regulator and the
restrictions on the branching rate can give rise to $\mathbb F$
events.

If the underlying Born fails the cuts or $\mgBorn\le0$\footnote{For
the processes considered here, $\mgBorn<0$ can only arise from a
negative PDF. We expect such configurations to have a negligible
effect on our results.}, there is no branching. One then has
$\mgW_{ij}=0$,
$\mgF_{ij}=\mgReal_{ij}$ at all scales and
\beq
 \densSrho{t}=\density{\sigma_{\rm NLO}}{\phi_n}
     -\int d^3\meas\,\sum_{(i,j)}\mgReal_{ij}\,,
 \label{mg:failed}
\eeq
which vanishes if the underlying Born fails the cuts. If it passes
the cuts with $\mgBorn\le0$, this prescription presupposes that
the real contribution is separately integrable over the radiation
variables.

\vskip 0.2truecm
\noindent $\bullet~${\em Ordered subtraction in ISR.}
Let us return to the case in which the Born passes the cuts
and $\mgBorn>0$. The only dependence on $t$ in eq.~(\ref{mg:S})
arises from the treatment of $\mgOmega_{ij}=(1-\omega_{ij})\mgPaired_{ij}$.
This is the part of $\mgPaired_{ij}$ removed by the ISR regulator.
We project it onto the Born and restore a fraction of it to the
$\mathbb F$ events, with the ISR restoration profile $\psi_{ij}$ of
eq.~(\ref{mg:profile}) below. Without this restoration, for
$q_{ij}>q_0$ the sum of eqs.~(\ref{mg:W}) and~(\ref{mg:F}) would
give $\mgReal_{ij}-\mgOmega_{ij}$ at first order in $\as$
(see eq.~(\ref{mg:expansion})). The restoration supplies the
missing $\mgOmega_{ij}$ at this order. We are free to choose
how to order the corresponding subtraction.

Consider a point $(i,j,\meas)$ in the integral of eq.~(\ref{mg:S}).
We choose to subtract the restored contribution only from events
with no emission or with a first emission no harder than $q_{ij}$.
In this way the restoration of radiation at a low scale leaves the
weight of a harder first emission unchanged. Including the
Sudakov factor common to the real remainder in eq.~(\ref{mg:F}),
the subtraction from the $\clS$-event weight at this point reads
\beq
 -\mgSud(q_{ij})\,\psi_{ij}\mgOmega_{ij}\,
   \Theta(q_{ij}\ge t)\,.
 \label{mg:ordered}
\eeq
Conversely, for any fixed scale $q$, eq.~(\ref{mg:unit}) gives
\beq
 \begin{aligned}
 {\rm Prob}(t\le q)
 &=\mgSud(q_0)+\int d^3\meas\,\sum_{(i,j)}
 \mgSud(q_{ij})\,\Gamma_{ij}\,
     \Theta(q_{ij}\le q)\\
 &=\mgSud(q)\,.
 \end{aligned}
 \label{mg:prob}
\eeq
The first term in eq.~(\ref{mg:prob}) accounts for $t=0$.
At the point under consideration we set $q=q_{ij}$. Averaging
eq.~(\ref{mg:ordered}) over $t$ thus supplies a second factor
$\mgSud(q_{ij})$. By unitarity, the contribution to
$\mgF_{ij}$ must then be
\beq
 +\mgSudSq{q_{ij}}\,\psi_{ij}\mgOmega_{ij}\,.
 \label{mg:restore}
\eeq
This gives the last term of eq.~(\ref{mg:F}).
The ordering is a choice. Had we subtracted the same amount
irrespective of $t$, we would have omitted the $\Theta$ function
in eq.~(\ref{mg:S}) and obtained a single Sudakov in the last
term of eq.~(\ref{mg:F}). Both prescriptions preserve the total
rate. Under the assumptions of eq.~(\ref{mg:expansion}) the
difference between the two resolved densities is of
$\ord(\as^2\mgBorn)$.

\vskip 0.2truecm
\noindent $\bullet~${\em The ISR restoration profile.}
At fixed $\KS$ the dependence of $\psi_{ij}$ on the FKS pair
$(i,j)$ is entirely through $q_{ij}$. We set $\psi_{ij}=1$ if
$q_0\ge\ptz$ or $q_{ij}\ge\ptz$. For $q_0<q_{ij}<\ptz$ we define
$x_{ij}=(q_{ij}-q_0)/(\ptz-q_0)$ and use
\beq
 \log\psi_{ij}=-\frac{\as}{\pi}\,C_{\rm in}
 \left[\log^2 x_{ij}-2\log\left(\max\left\{1,
 \frac{\sqrt{\hat s_B}}{\ptz-q_0}\right\}\right)
 (\log x_{ij}+1-x_{ij})\right].
 \label{mg:profile}
\eeq
Here $C_{\rm in}$ is the sum of the Casimirs of the two incoming
Born partons, $\sqrt{\hat s_B}$ is the partonic c.m.\ energy at the
Born level, and $\as$ is the ISR shower coupling at the evolution
scale $\ptz$. One may think of the ISR restoration profile as a
Sudakov suppression with $q_{ij}-q_0$ as the resolution scale. For $q_0<\ptz$,
$\psi_{ij}$ tends to zero as $q_{ij}\to q_0$ from above and joins
smoothly onto unity at $q_{ij}=\ptz$, since $1-x_{ij}$ cancels
the slope of $\log x_{ij}$ at $x_{ij}=1$.
The ISR restoration profile multiplies the restoration in
eq.~(\ref{mg:restore}) and the corresponding subtraction in
eq.~(\ref{mg:ordered}).
It enters neither $\Gamma_{ij}$ nor $\mgSud$.

\vskip 0.2truecm
\noindent $\bullet~${\em The generating functional.}
Summing over the three event classes we obtain
\beq
 \begin{aligned}
 \FDr^{\rm MG7}[u]
 =\int\phsp_n\,\Bigg\{&
 \mgSud(q_0)\,\densSrho{0}\,\FMC(\KS,q_0;u)\\
 &+\int d^3\meas\,\sum_{(i,j)}
 \Big[ \mgW_{ij}\,\FMC(\KH_{ij},q_{ij};u)\\
 &\hspace{23mm} +\mgF_{ij}\,\FMC(\KH_{ij},q^F_{ij};u)\Big]\Bigg\}\,.
 \end{aligned}
 \label{mg:gf}
\eeq

The second argument of $\FMC$ is the upper bound on the shower
starting scales on all colour lines in {\tt Pythia8}. For
$\mathbb F$ events we take $q^F_{ij}=\max(1~{\rm GeV},q_{ij})$
in FSR and
$q^F_{ij}=\max(1~{\rm GeV},\min(q_{ij},k_{\scriptscriptstyle T}))$ in ISR,
where $k_{\scriptscriptstyle T}$ is the transverse momentum of
the emitted parton.

Thus, at fixed $(i,j)$ and $\Phspnpo$, we have $q^F_{ij}<q_{ij}$
for ISR with $k_{\scriptscriptstyle T}<q_{ij}$ and $q_{ij}>q_0$.
To exhibit the effect of this difference, we rewrite the square
bracket in eq.~(\ref{mg:gf}) as
\beq
 \begin{aligned}
 &\left(\mgW_{ij}+\mgF_{ij}\right)\FMC(\KH_{ij},q_{ij};u)\\
 &\quad+\mgF_{ij}\left[
    \FMC(\KH_{ij},q^F_{ij};u)-\FMC(\KH_{ij},q_{ij};u)\right].
 \end{aligned}
 \label{mg:showerDifference}
\eeq
The second line of eq.~(\ref{mg:showerDifference}) has the same structure
as the last terms of
eqs.~(\ref{eq:generic}) and~(\ref{two:reshuffle}). In those
equations the coefficient of the difference of shower functionals
is of shower origin. Here it is the real-emission remainder.
In all three cases the difference vanishes for equal starting
conditions and, by unitarity, for $u=1$.

\vskip 0.2truecm
\noindent $\bullet~${\em The role of $r$.}
To see when the predictions are independent of $r$, let us
apply eqs.~(\ref{mg:W})--(\ref{mg:S}) to the simpler case of the
one-singularity model of sect.~\ref{sec:toyDR}. We take
$q=z>q_0=z_0$, $B>0$, positive real and trial densities and
$a_{ij}=\omega_{ij}=\lambda_{ij}=1$. Writing $R=d\sigmaE/dz$,
$M=d\sigmaMC/dz$ and $\bar R=\min(R,rM)$, we have $\Gamma=M/B$
and $\mgSud(z)=\Delta(z,1)$. Since $\mgOmega=0$, eq.~(\ref{mg:S})
gives $\Stot$ up to power corrections in $z_0$
(see eqs.~(\ref{eq:SiDdef})--(\ref{eq:DS})). With
$\dels=\Stot/B-1$ as in eq.~(\ref{delsdef}), we obtain
\beq
 \mgW(z)=\Delta(z,1)\left[\bar R+\dels M\right]\,,\qquad
 \mgF(z)=\Delta(z,1)\left[R-\bar R\right]\,.
 \label{mg:oneSplit}
\eeq
The dependence on $r$ cancels at each $z$, giving precisely
eq.~(\ref{dSDHS}),
\beq
 \mgW(z)+\mgF(z)=\Delta(z,1)\left[R+\dels M\right]
 =\density{\sigmaDHS}{z}\,.
 \label{mg:oneTotal}
\eeq
For $x_M(z)=z$ both contributions multiply the same shower
functional. This is why only their sum enters eq.~(\ref{eq:allphoton})
for any $u$. In QCD, $r$ can enter $\mgW_{ij}+\mgF_{ij}$ through
$\mgOmega_{ij}=(1-\omega_{ij})\mgPaired_{ij}$, as can be seen
from eq.~(\ref{mg:expansion}) below. When $q^F_{ij}\ne q_{ij}$,
varying $r$ can also change the weight $\mgF_{ij}$ multiplying
the difference of shower functionals in eq.~(\ref{mg:showerDifference}).

\vskip 0.2truecm
\noindent $\bullet~${\em Normalisation.}
At $u=1$ the $\clS$ term and the term proportional to
$\Gamma_{ij}$ in eq.~(\ref{mg:W}) give the average of
eq.~(\ref{mg:S}) over the first emission, including $t=0$.
The ordered subtraction then cancels the last term of eq.~(\ref{mg:F}).
The terms proportional to $a_{ij}\mgPaired_{ij}$ cancel between
eqs.~(\ref{mg:W}) and~(\ref{mg:F}). The remaining terms cancel
the rest of the integral in eq.~(\ref{mg:S}). Hence
\beq
 \mgSud(q_0)\,\densSrho{0}
 +\int d^3\meas\,\sum_{(i,j)}\left(\mgW_{ij}+\mgF_{ij}\right)
 =\density{\sigma_{\rm NLO}}{\phi_n}\,.
 \label{mg:norm}
\eeq
This identity holds at each $\KS$, before imposing the deferred
cuts $\Cdef$ of sect.~\ref{sec:cuts}. For this inclusive sample
the unitarity of the shower implies that $\FDr^{\rm MG7}[1]$ is
equal to the NLO cross section with the internal generation cuts.

\vskip 0.2truecm
\noindent $\bullet~${\em Relation to \Dmatch.}
Equations~(\ref{mg:gf}) and~(\ref{qcd:rho}) give the same total
rate ($u=1$). For $u\ne1$ the two functionals differ in general.

At fixed $\KS$, if MadGraph7 and {\tt Pythia8} use the same
differential rates for all competing branchings, with the same
phase-space maps and evolution limits, they also give the same
Sudakov factor, by eq.~(\ref{mg:unit}). It is then immaterial
which of the two programs generates the first resolved emission.
The MC counterterms of MadGraph7 provide an excellent approximation
to the branching kernels of {\tt Pythia8}. With comparable inputs
and evolution limits, we expect $\mgSud$ to approximate the
corresponding {\tt Pythia8} no-emission probability equally well.
We therefore expect only modest changes in most distributions
upon generating the first emission directly with {\tt Pythia8},
keeping the matching prescription and the subsequent evolution
unchanged.

In practice, the density $\mgSud(q_{ij})\Gamma_{ij}$ need not
coincide with the corresponding first-emission density of
eq.~(\ref{qcd:transfer}). In particular, the choices of PDFs and
coupling in $\lambda_{ij}$, the ISR regulator $\omega_{ij}$ and
the bound on the rate imposed through $\kappa_\ell$ enter both
$\Gamma_{ij}$ and the Sudakov exponent (see
eqs.~(\ref{mg:rate}) and~(\ref{mg:unit})).

A separate issue is the Sudakov factor multiplying the hard
contribution. Both terms in eq.~(\ref{mg:W}) carry
$\mgSud(q_{ij})$, whereas
the hard term in eq.~(\ref{qcd:W}) carries the matching factor
$\Delta_{ij}$ of eq.~(\ref{qcd:HC}).

To see why these factors can differ even for identical branching
kernels, consider the two-singularity model. In eqs.~(\ref{two:C1})
and~(\ref{two:C2}) a first emission at scale $z$ requires both legs
to have evolved down to $z$ without branching. The analogue of
$\mgSud(q_{ij})$ is therefore $\Delta_1(z,1)\Delta_2(z,1)$.
The matching factor in the hard term is
$\Delta_1(x,1)\Delta_2(1-x,1)$, where the photon energy $x$ is
$z$ or $1-z$ according to the emitting leg.

Finally, we include the whole of the first emission in $\mgW_{ij}$.
By itself, setting $v_{ij,h}=1$ in eq.~(\ref{qcd:rho}) would still
leave us with $T_h(\F_h[u]-\F_{ij}[u])$. This term is absent from
eq.~(\ref{mg:gf}) since we replace $\F_h$ by $\F_{ij}$. Generating
the branching $h$ with {\tt Pythia8} and then restarting the shower
from $\KH_{ij}$ instead of $\KH_h$ would entail precisely the
same replacement.

\vskip 0.2truecm
\noindent $\bullet$~{\em NLO accuracy.}
Consider now the expansion in $\as$ for resolved radiation.
Adding eqs.~(\ref{mg:W}) and~(\ref{mg:F}) for $q_{ij}>q_0$
and $\mgBorn>0$, we obtain
\beq
 \begin{aligned}
 \mgW_{ij}+\mgF_{ij}
 &=\mgSud(q_{ij})\Bigg[
   \mgReal_{ij}+a_{ij}(\lambda_{ij}-1)\mgMC_{ij}\\
 &\qquad+\Gamma_{ij}\left(\densSrho{q_{ij}}-\mgBorn\right)\\
 &\qquad+\left(\mgSud(q_{ij})\psi_{ij}-1\right)\mgOmega_{ij}
 \Bigg]\\
 &=\mgReal_{ij}+\ord\!\left(\as^2\mgBorn\right).
 \end{aligned}
 \label{mg:expansion}
\eeq

The last equality holds away from thresholds and Born zeros,
provided $\lambda_{ij}$ and $\psi_{ij}$ are both equal to $1+\ord(\as)$.
For $\lambda_{ij}$ this assumes a common expansion of the two
couplings and, for ISR, perturbative evolution of the PDFs within
a single set (see sect.~\ref{sec:MMr}). For $q_0<\ptz$ the expansion
of the ISR restoration profile $\psi_{ij}$ is not uniform as
$q_{ij}\to q_0$ from above. However, $0\le 1-\psi_{ij}\le
-\log\psi_{ij}$ and the logarithms in eq.~(\ref{mg:profile})
are integrable at $x_{ij}=0$. Hence
$\int_0^1 dx_{ij}\,(1-\psi_{ij})=\ord(\as)$ for fixed scales.

Equations~(\ref{mg:norm})
and~(\ref{mg:expansion}) imply NLO accuracy for an infrared-safe
observable provided that, to lowest order, the shower preserves
the kinematics of $\mathbb W$ and $\mathbb F$ events, and that
neither projecting radiation below $q_0$ onto the Born nor showering
$\clS$ events below $q_0$ appreciably affects the
observable\footnote{\label{ft:isr-cutoff}
Omitting the ISR restoration and its accompanying subtraction gives
rise to a cutoff effect analogous to the last term on the r.h.s.~of
eq.~(B.17) of the original MC@NLO paper~\cite{Frixione:2002ik}.}.
The preservation of logarithmic accuracy additionally
requires that the first-emission probability and the subsequent
conditional evolution reproduce the relevant logarithmic structure
of the original shower.

Since eq.~(\ref{qcd:rho}) is an identity for arbitrary $u$, it
preserves the logarithmic accuracy of \Dmatch\ for any observable
for which this has been established.
An attractive feature of this formulation in the context of NLL and
NNLL showers~\cite{Hamilton:2023dwb,vanBeekveld:2025lpz,vanBeekveld:2024wws}
is that one can use the first branching generated by the shower
itself, provided one has access to its probability density and can
resume the evolution from the full state left by that branching.
This would, for example, retain the spin information relevant to the
azimuthal correlations mentioned in item~7 of table~\ref{tab:features}
below. The logarithmic accuracy
of the MadGraph7 implementation, eq.~(\ref{mg:gf}), requires a
separate study.

\vskip 0.2truecm
\noindent $\bullet~${\em Positivity.}
For $\mgReal_{ij}\ge0$ one has $\mgF_{ij}\ge0$.
Indeed, both terms on the r.h.s.\ of eq.~(\ref{mg:splitF})
are non-negative, since $\mgPaired_{ij}\le\mgReal_{ij}$
and $0\le a_{ij}\le\omega_{ij}$. The last term of
eq.~(\ref{mg:F}) is also non-negative.
For $\Gamma_{ij}>0$ the analogue
of eq.~(\ref{one:sign2}) is
\beq
 \mgW_{ij}\ge0\qquad\Longleftrightarrow\qquad
 \frac{\mgPaired_{ij}}{\mgMC_{ij}}\ge
 1-\frac{\lambda_{ij}}{\mgBorn}\,\densSrho{q_{ij}}\,.
 \label{mg:positive}
\eeq
Thus the FKS-sum alone does not guarantee positivity.
The condition can be violated when the real matrix element is
much smaller than the MC counterterm, when the $\clS$-event
weight is small or negative, or when $\lambda_{ij}$ is small.
Fluctuations in the numerical estimate of eq.~(\ref{mg:S})
are a further source of negative weights, which folding reduces.
As we shall see in sect.~\ref{sec:res}, none of these possible
occurrences has a major impact on actual hadron-collision
results.

\vskip 0.2truecm
\noindent $\bullet~${\em What would change with the $kl$-sum?}
Going from case~\ccc{} to case~\ddd{} in sect.~\ref{sec:qcd:combine}
would repartition
the hard contribution at fixed $\Phspnpo$. Each term of shower
origin in eq.~(\ref{qcd:transfer}) retains its own underlying
Born configuration. The distinction matters in QCD. For example,
in $pp\to t\bar t g_1g_2$ either gluon may be interpreted as
radiation off an incoming leg. Removing $g_1$ leaves $g_2$ as the
Born jet, and vice versa. The two Born configurations can have
different luminosities, or only one of them may pass the cuts.

Replacing the MC counterterm in eq.~(\ref{mg:rate}) by a sum
over both histories, multiplied by $\Sc_{ij}$, would assign
both terms the scale $q_{ij}$ and the Born weight of the same
pair $(i,j)$. It would also change the exponent in
eq.~(\ref{mg:unit}). The identity $\sum_{(i,j)}\Sc_{ij}=1$
at fixed real kinematics does not undo either change at fixed
$\KS$. Furthermore, redistributing the hard terms alone can
spoil the local compensation between the two terms in
eq.~(\ref{mg:W}). Even at identical real momenta the colour
connections and the upper bounds on subsequent radiation can
depend on the history.

For unmerged samples, setting {\tt MCExplicitKLSum} to true in
\Drmatch\ enables a separate check. One then sums only the
hard remainder, including $\mgF_{ij}$,
in the common measure $\phspnpo$ and redistributes it with
weights $\Sc_{ij}$ normalised over the allowed histories. Each history
retains its own first-emission probability and the $\clS$
weight is unchanged. We keep this option switched off throughout.
The full prescription~\ddd{} of eq.~(\ref{qcd:rho}), including the
conditional showers, is not implemented.

\vskip 0.2truecm
\noindent $\bullet~${\em Event generation.}
At fixed $\KS$ we use the folded points $\meas$ to compute
eq.~(\ref{mg:nlo}) and both terms of eq.~(\ref{mg:F}). We generate
two lists of trial emissions, independently of one another and of
the folded points. For each list and each coloured Born leg~$\ell$
the trials form a Poisson process of density $g_\ell(\meas)$.

At a given trial the possible pairs and flavours are mutually
exclusive, each with probability $\Gamma_{ij}/g_\ell$. The
probability of rejecting the trial, $1-\sum\Gamma_{ij}/g_\ell$,
is non-negative by the choice of $\kappa_\ell$. The code sums
over these possibilities analytically. For example, the probability
that a trial on leg~$\ell$ gives no emission harder than $t$ is
\beq
 1-\sum_{(i,j):\,\ell(i,j)=\ell}
      \frac{\Gamma_{ij}}{g_\ell(\meas)}\,\Theta(q_{ij}>t)\,,
 \label{mg:trialSurvival}
\eeq
where the sum includes the real flavours. At fixed list we
multiply these probabilities over all trials on all legs.
Averaging the product over the Poisson lists gives $\mgSud(t)$.
To compute the probability that a given branching is the hardest
we multiply its own $\Gamma_{ij}/g_\ell$ by the product for the
{\em other} trials at $t=q_{ij}$. Averaging and summing over the
possible trials then gives the density $\mgSud(q_{ij})\Gamma_{ij}$.
In this way we avoid exponentiating a Monte Carlo estimate of the
integral in eq.~(\ref{mg:unit}).

To see why two lists are needed, let $t_1$ and $t_2$ denote
the scales of their hardest accepted emissions before averaging
over the possible outcomes of each trial. We set $t_a=0$ if no
trial in list $a$ is accepted ($a=1,2$).

With $t=t_1$ fixed by the first list, we use the folded points
and the independent second list to evaluate eq.~(\ref{mg:S}).
To see how, we rewrite the part of the square bracket independent
of $t$ in the form
\beq
 \begin{aligned}
 &\mgReal_{ij}\Theta(q_{ij}>q_0)-\mgOmega_{ij}-a_{ij}\mgMC_{ij}\\
 &\quad=a_{ij}\left(\mgPaired_{ij}-\mgMC_{ij}\right)\\
 &\qquad+\left[\mgReal_{ij}\Theta(q_{ij}>q_0)-\mgOmega_{ij}
                   -a_{ij}\mgPaired_{ij}\right]\,.
 \end{aligned}
 \label{mg:listSplit}
\eeq
Upon multiplication by $\mgSud(q_{ij})$, the two terms on the
r.h.s.\ of eq.~(\ref{mg:listSplit}) are the hard term of
eq.~(\ref{mg:W}) and the first line of eq.~(\ref{mg:F}),
respectively. We subtract both from the folded NLO weight.
We estimate the former with the second list and the latter on
the folds, retaining a folded point of scale $q=q_{ij}$ only
if $t_2\le q$.

For the ordered subtraction we also require $t_1\le q$.
Thus, for each pair of outcomes,
$\psi_{ij}\mgOmega_{ij}$ enters eqs.~(\ref{mg:F}) and~(\ref{mg:S})
with opposite signs and the same factor,
\beq
 \Theta(q\ge t_1)\,\Theta(q\ge t_2)\,.
 \label{mg:twoTrials}
\eeq
At fixed $t_1=t$, averaging over the second list gives
$\Theta(q\ge t)\mgSud(q)$, as in eq.~(\ref{mg:S}). Averaging
over both lists gives $\mgSudSq{q}$, as in eq.~(\ref{mg:F}).
Had we used the same outcome twice, the product of the two
$\Theta$ functions would have reduced to a single $\Theta$ function,
and its average would have given only one factor of $\mgSud(q)$.
For given trial points the average of eq.~(\ref{mg:twoTrials})
is the product of the two no-emission probabilities described
above, one per list. In all three variants of \Drmatch\ we
interchange the roles of the two lists and average the two
results. The average over Born colour flows is performed
outside the exponential in eq.~(\ref{mg:unit}).

The code checks eq.~(\ref{mg:norm}) for each draw, with the
folded estimate of eq.~(\ref{mg:nlo}) on the r.h.s. For the inclusive
sample ($\Cdef\equiv1$) this equality holds on average after
unweighting, up to the effect of weights exceeding the maximum
used for unweighting.

We use no folding for $\rho^r$ and $2\times2\times1$ Cartesian
folding for $\rho^{\text{folding}}$. For $\rho$ we use
$4\times4\times2$ folds on a shifted lattice\footnote{Cartesian
folding is based on the assignment by the integrator of the
values of the integration variables upon which the Riemann sum
which approximates the integral is carried out. The shifted
lattice is an alternative set of those values, optimised
by AI agents.\label{ft:shifted}}. For $\rho$ alone, we also
pool the trials from the two lists and average analytically over
all ways of assigning them to the two lists, keeping all pairs
and flavours of a trial together. We also add two terms of zero
integral to the ISR remnants. These last two operations reduce
statistical fluctuations and leave eq.~(\ref{mg:gf}) unchanged.
\begin{intextblock}{figure}
\renewcommand{\baselinestretch}{1}\selectfont
\centering
\phantomsection\label{fig:mg:flow}
\begingroup
\definecolor{mgblue}{RGB}{45,84,127}
\definecolor{mggreen}{RGB}{0,105,95}
\definecolor{mgochre}{RGB}{156,76,23}
\definecolor{mgplum}{RGB}{117,51,87}
\definecolor{mgink}{RGB}{38,52,65}
\definecolor{mgarrow}{RGB}{76,89,101}
\setlength{\unitlength}{1pt}
\setlength{\fboxrule}{.5pt}
\setlength{\fboxsep}{2.5pt}
\newcommand{\mgfile}[1]{{\fontsize{8.5}{10}\selectfont\ttfamily\color{mgblue}#1}}
\newcommand{\mgbox}[6]{%
 \put(#1,-#2){\makebox(0,0){%
 \fcolorbox{#5}{#5!4!white}{%
 \parbox[c][\dimexpr#4pt-6pt\relax][c]{\dimexpr#3pt-6pt\relax}{%
 \centering\color{mgink}\fontsize{9.5}{11.4}\selectfont #6\par}}}}}
\newcommand{\mgdown}[3]{\put(#1,-#2){\vector(0,-1){#3}}}
\newcommand{\mgrule}[3]{\put(#1,-#2){\line(1,0){#3}}}
\newcommand{\mgvert}[3]{\put(#1,-#2){\line(0,-1){#3}}}
\resizebox{.96\linewidth}{!}{%
\begin{picture}(430,595)(0,-595)
\color{mgarrow}\linethickness{.5pt}
\mgbox{215}{15}{428}{30}{mgblue}{%
 \textbf{Process and run parameters}\quad FKS pairs $(i,j)$, case~\ccc{}, folding and cuts\\
 \mgfile{run\_card.dat\quad FKS\_params.dat}}
\mgdown{215}{30}{13}
\mgbox{215}{59}{428}{32}{mgblue}{%
 \textbf{One Born configuration $\KS$}\quad $\phi_n$, flavours and colour flow\\
 \mgfile{mint\_module.f90\quad driver\_mintMC.f}}
\mgdown{104}{75}{15}\mgdown{326}{75}{15}
\mgbox{104}{105}{206}{30}{mgblue}{%
 \textbf{Folded points} $\meas$\\
 \mgfile{mint\_module.f90}}
\mgbox{326}{105}{206}{30}{mgblue}{%
 \textbf{Two Poisson lists} of trial emissions\\
 \mgfile{deltar\_local.f\quad deltar\_first.f90}}
\mgdown{65}{120}{19}\mgdown{199}{120}{19}
\mgdown{231}{120}{19}\mgdown{365}{120}{19}
\mgvert{177}{120}{9}\mgrule{177}{129}{166}\mgdown{343}{129}{10}
\mgbox{65}{167}{128}{56}{mgblue}{%
 \textbf{Projected terms}\\
 $\mgBorn$, $\mgVC$, $\mgCt_{ij}$\\on the folds\\
 \mgfile{fks\_singular.f}}
\mgbox{215}{167}{128}{56}{mgblue}{%
 \textbf{Real emission}\\
 $\mgReal_{ij}$ for each pair\\on folds and lists\\
 \mgfile{fks\_singular.f}}
\mgbox{365}{167}{128}{56}{mgblue}{%
 \textbf{MC counterterms}\\
 $\mgMC_{ij}$ of eq.~(\ref{mg:RM})\\at fixed $(i,j)$ and flavours\\
 \mgfile{montecarlocounter.f}}
\mgvert{65}{195}{8}\mgvert{215}{195}{8}\mgvert{365}{195}{8}
\mgrule{65}{203}{300}
\mgdown{104}{203}{10}\mgdown{326}{203}{10}
\mgbox{104}{244}{206}{62}{mggreen}{%
 \textbf{Real emission split} in eq.~(\ref{mg:rate})\\[1pt]
 $\mgPaired_{ij}=\min(\mgReal_{ij},r\,\mgMC_{ij})$\\[1pt]
 $\mgOmega_{ij}=(1-\omega_{ij})\mgPaired_{ij}$\\
 \mgfile{deltar\_first.f90}}
\mgbox{326}{244}{206}{62}{mggreen}{%
 \textbf{First-emission rate} in eq.~(\ref{mg:rate})\\[1pt]
 $\Gamma_{ij}=a_{ij}\lambda_{ij}\,\mgMC_{ij}/\mgBorn$\\[1pt]
 One $\kappa_\ell$ per emitting Born leg\\
 \mgfile{deltar\_local.f\quad deltar\_shower.cc}}
\put(223,-244){\vector(-1,0){16}}
\mgdown{65}{275}{16}\mgdown{365}{275}{16}
\mgbox{65}{322}{128}{62}{mggreen}{%
 \textbf{Folds}\\
 FKS-sum of eq.~(\ref{mg:nlo})\\
 and terms of eq.~(\ref{mg:F})\\
 \mgfile{deltar\_local.f}}
\mgbox{215}{322}{128}{62}{mggreen}{%
 \textbf{$\clS$ weight for one list}\\
 Eq.~(\ref{mg:S}) from the folds\\
 and the other list\\
 \mgfile{deltar\_first.f90}}
\mgbox{365}{322}{128}{62}{mggreen}{%
 \textbf{Each list}\\
 All pairs and legs compete\\
 Both terms of eq.~(\ref{mg:W})\\
 \mgfile{deltar\_first.f90}}
\put(129,-322){\vector(1,0){22}}\put(301,-322){\vector(-1,0){22}}
\mgvert{65}{353}{10}\mgvert{215}{353}{10}\mgvert{365}{353}{10}
\mgrule{65}{363}{300}
\mgdown{65}{363}{10}\mgdown{215}{363}{10}\mgdown{365}{363}{10}
\mgbox{65}{403}{128}{60}{mgochre}{%
 \textbf{$\clS$ events}\\
 $n$-body kinematics\\ No emission above $q_0$\\
 $\mgSud(q_0)\,\densSrho{0}$}
\mgbox{215}{403}{128}{60}{mgochre}{%
 \textbf{$\mathbb W$ events}\\
 Emission by MadGraph7\\
 $\mgW_{ij}$ of eq.~(\ref{mg:W})\\
 $(n+1)$-body kinematics}
\mgbox{365}{403}{128}{60}{mgochre}{%
 \textbf{$\mathbb F$ events}\\
 $\mgF_{ij}$ of eq.~(\ref{mg:F})\\
 Both lists enter $\mgSudSq{q}$\\
 $(n+1)$-body kinematics}
\mgdown{65}{433}{15}\mgdown{215}{433}{15}\mgdown{365}{433}{15}
\mgbox{215}{466}{428}{36}{mgplum}{%
 \textbf{Check eq.~(\ref{mg:norm})} for each draw, then apply $\Cdef$ with threshold $\ptdef$ if requested\\
 \mgfile{deltar\_local.f}}
\mgdown{215}{484}{18}
\mgbox{215}{520}{428}{36}{mgplum}{%
\textbf{Unweighting}\quad
$n$-body events labelled $\clS$,
$\mathbb W$ and $\mathbb F$ labelled $\clH$\\
 \mgfile{mint\_module.f90\quad write\_event.f}}
\mgdown{215}{538}{18}
\mgbox{215}{575}{428}{38}{mgplum}{%
 {\tt Pythia8}\quad $\clS$ events evolve from $q_0$, $\mathbb W$ from $q_{ij}$ and $\mathbb F$ from $q_{ij}^F$\\
 \mgfile{mcatnlo\_shower.py\quad mcatnlo\_pythia8.cc}}
\end{picture}}
\endgroup
\caption*{Generation of unmerged \Drmatch\ events in MadGraph7.
We average over which list supplies the first emission.
Each step indicates the principal source files.}
\end{intextblock}

\vskip 0.2truecm
\noindent $\bullet~${\em Generation cuts.}
The internal jet cut $\ptgen$ ({\tt ptj}) enters
eqs.~(\ref{mg:RM}) and~(\ref{mg:nlo}) as in sect.~\ref{sec:cuts}.
The real contribution $\mgReal_{ij}$ carries $C_{n+1}$, whereas
$\mgBorn$, $\mgVC$, $\mgCt_{ij}$ and the MC subtraction
$\mgMC_{ij}$ carry $C_n$ for the appropriate Born projection.
For unmerged samples the signed MC counterterms cancel in
eq.~(\ref{mg:nlo}) before one constructs the branching rate.

Suppose that $C_n=1$ and $C_{n+1}=0$. The fixed-order counterevents
still contribute to eq.~(\ref{mg:nlo}), but the condition
$\mgReal_{ij}>0$ in eq.~(\ref{mg:rate}) fails. Hence the point
gives neither a branching nor an independent negative $\clH$ event.
Conversely, for $C_n=0$ and $C_{n+1}=1$, the whole real contribution
enters $\mathbb F$, even below $q_0$, as in eq.~(\ref{mg:failed}).

For the events that pass the deferred cuts of sect.~\ref{sec:cuts},
the generating functional is given by eq.~(\ref{mg:gf}) with the
replacement
\beq
 \FMC(\K,Q;u)\;\longrightarrow\;\Cdef(\K)\,\FMC(\K,Q;u)\,,
 \label{mg:deferredShower}
\eeq
where $Q$ stands for $q_0$, $q_{ij}$ or $q^F_{ij}$. As in
eq.~(\ref{eq:deferred-cuts}), $\Cdef_n$ multiplies the no-emission
term, while $\Cdef_{n+1}$, evaluated on $\KH_{ij}$, multiplies
the entire square bracket in eq.~(\ref{mg:gf}). In
particular, $\mathbb W$ and $\mathbb F$ events with the same
kinematics pass or fail the deferred cuts together, even when
$q_{ij}\ne q^F_{ij}$.

For an unmerged sample with $m\geq1$ light Born jets we take
\beq
 \Cdef(\K)=\Theta\!\left(N_j(\K;\ptdef)\geq m\right),\qquad
 \ptdef\geq\ptgen\,,
 \label{mg:deferredJetCut}
\eeq
where $N_j(\K;p)$ is the number of jets with $\pt>p$ reconstructed
in $\K$ with the same jet definition as for the internal cuts.
A resolved event may thus pass the deferred cuts even if its
underlying Born configuration passes the cut at $\ptgen$ but
fails that at $\ptdef$. The lower threshold applies throughout
the internal calculation, including the real contribution. There
is no separate relaxation of the cut on the term of shower origin
in eq.~(\ref{mg:W}), nor is there a test on $r$ of eq.~(\ref{def:qr}).

MadGraph7 applies $\Cdef$ after checking eq.~(\ref{mg:norm}) and
before unweighting and any changes of parton masses for the shower.
Thus $\Cdef$ enters neither eq.~(\ref{mg:S}) nor the exponent in
eq.~(\ref{mg:unit}). Equation~(\ref{mg:norm}) holds for the sum of
accepted and rejected events.

We set {\tt deltar\_outer\_ptj} to $\ptdef$. The values 4 and 5 of
{\tt deltar\_outer\_sample} select the samples corresponding to
$\Cdef$ and $1-\Cdef$, respectively. The default value, zero, retains
all events. For $\ptdef>\ptgen$ one can shower the rejected sample
separately to assess migration across the analysis cut. We choose
$\ptcut$ sufficiently above $\ptdef$ that such migration should be
negligible.

Among the unmerged samples of sect.~\ref{sec:res} we impose deferred
cuts only for $\rho$ with light Born jets. The quoted rates for these
samples correspond to {\tt deltar\_outer\_sample} equal to 4.

\subsection{Prescription-specific implementation details\label{sec:MMr}}
\begin{table}[!t]
\fontsize{9.5}{11.4}\selectfont
\setlength{\tabcolsep}{4.5pt}
\setlength{\aboverulesep}{4pt}
\setlength{\belowrulesep}{4.5pt}
\renewcommand{\arraystretch}{1}
\begin{tabular}{@{}
  >{\raggedright\arraybackslash\bfseries}p{.154\linewidth}
  >{\raggedright\arraybackslash}p{.330\linewidth}
  >{\raggedright\arraybackslash}p{\dimexpr\linewidth-.154\linewidth-.330\linewidth-4\tabcolsep\relax}
  @{}}
\toprule
Ingredient & \textbf{MC@NLO and \Dmatch} & \textbf{\Drmatch} \\
\midrule
1. Real-emission weights
& The $\clH$ weight is $R-M$ in MC@NLO and $\Delta_{ij}(R-M)$ in
  \Dmatch. The latter transfers the balance to $\clS$. Either weight
  can be negative.
& Set $M_+=\max(M,0)$ and $\bar R=\min(R,1.5M_+)$.
  At first order above $q_0$, $\mathbb W$ carries $a\bar R$ and
  $\mathbb F$ carries $R-a\bar R$. Both are non-negative for $R\ge0$
  since $0\le a\le1$. \\
\midrule
2. First emission
& {\tt Pythia8} generates the first branching off $\clS$ with its
  competing ISR and FSR rates. The factor $\Delta_{ij}$ leaves this
  step unchanged.
& MadGraph7 reconstructs the {\tt Pythia8} ordering scale $q$ and
  uses the density $\mgSud(q)\Gamma$, with $\Gamma=a\lambda M_+/B$ on
  the allowed phase space. In $a=\kappa_\ell\omega$, $\kappa_\ell$
  bounds the rate per leg and $\omega$ is the ISR regulator. The factor $1.5$
  limits only $\bar R$. Both terms in $\mathbb W$ share $\mgSud(q)$. \\
\midrule
3. ISR PDFs
& Both use $r_P(q)$ in backward evolution. In $\Delta_{ij}$ each
  incoming leg contributes a hard PDF ratio at fixed $x_B$, with
  a weighted choice of stopping scales for a gluon.
& Before the rate bound, the emitting leg contributes
  $r_P(q)\,r_H(\mu_F)/r_P(\mu_F)$. The extra factor enters the rate
  and its exponent. It equals one if the hard-scale ratios agree.
  Low-scale PDF freezing can still differ. \\
\midrule
4. Coupling and evolution
& The shower settings determine $\as$ and the PDF evolution from
  the first branching onwards.
& A separate {\tt Pythia8} instance supplies the coupling in
  $\lambda$, $\as^{\rm PS}(q)$ for FSR and
  $\as^{\rm PS}(\sqrt{q^2+\ptz^2})$ for ISR. The subsequent shower
  has its own settings. \\
\midrule
5. Sudakov at low scales
& MC@NLO has only the shower Sudakov. In \Dmatch\ the PDF-independent
  colour-line tables are continued from $1.01$~GeV to zero at $0.5$~GeV.
& MadGraph7 exponentiates the integrated branching rate.
  The no-emission probability $\mgSud$ is constant below
  $q_0=\max(1~{\rm GeV},q_{\rm hf})$. An $\clS$ event can still
  radiate below $q_0$ in {\tt Pythia8}. The $\Delta$ tables serve
  only to adapt the integration grids. \\
\midrule
6. ISR near the cutoff
& {\tt Pythia8} regulates ISR internally. There is no separate
  restoration term in the matching weights.
& The ISR regulator is $\omega=q^2/(q^2+\ptz^2)$ with $\ptz=2$~GeV
  ($\omega=1$ for FSR). The ISR restoration profile $\psi$ rises
  from zero to one for $q_0<q<\ptz$. It enters only the term
  $\mgSudSq{q}\,\psi(1-\omega)\bar R$ in $\mathbb F$ and its
  ordered subtraction, leaving $\mgSud$ unchanged. \\
\midrule
7. Subsequent shower
& {\tt Pythia8} retains the branching history of $\clS$ events.
  An $\clH$ event enters as a hard $(n+1)$-body state and can
  lack this history.
& For $\mathbb W$ the upper scale is $q$. For $\mathbb F$ it is
  $\max(1~{\rm GeV},q)$ in FSR and $\max(1~{\rm GeV},\min(q,\pt))$
  in ISR. Both enter as hard events. Missing ancestry can
  change azimuthal correlations (sect.~\ref{sec:qcd:combine}). \\
\bottomrule
\end{tabular}
\caption{
\label{tab:features}
List of features for which the current matching prescriptions
implemented in MadGraph7 differ. See the text for details.
}
\end{table}
\par
\smallskip
\noindent
As was already discussed, the MadGraph7-based implementation of
\Drmatch\ has been handled by AI agents, whereas MC@NLO and
\Dmatch\ have been simply run as they are embedded in MadGraph7.
Because of this, and owing to the increased technical complexity
of \Drmatch\ w.r.t.~its predecessors, certain characteristics
of the matching prescription have been implemented following
a line of least resistance, obviously within the theoretical
requirements of this method. While these aspects will undergo
periodic reviews in the future, we thought it interesting
to present predictions generated with their
current first-version forms -- in this way, they could give one an
idea of the flexibility of the \Drmatch\ formalism, and possibly
uncover aspects to explore in future phenomenological analyses.

The list of these \Drmatch\ features is given in
table~\ref{tab:features}, where we use the following
abbreviations. For unmerged samples we write $B=\mgBorn$,
$R=\mgReal_{ij}$, $M=\mgMC_{ij}$ before the sign restriction, and
$\bar R=\mgPaired_{ij}$. In the table we assume $B>0$, take both
configurations to pass the internal cuts and give the undamped MC@NLO
formula (see sect.~\ref{sec:cuts}). All three matching prescriptions
use the hard PDFs ($H$) in the matrix elements and MC counterterms,
and the {\tt Pythia8} shower PDFs ($P$) in subsequent evolution. The
ratios $r_X=f_R^X/f_B^X$ refer to positive PDFs on the emitting
leg. As in sect.~\ref{sec:impl}, $q_{\rm hf}$ is $\sqrt{2}$ times the
larger incoming Born mass, and $\pt$ is the transverse momentum of the
emitted parton.

Although deprecated, the use of different PDF sets, $H\ne P$,
has been common since the early days of MC@NLO. For the first
ISR branching in MC@NLO and \Dmatch, we compare $r_H$ and $r_P$
at identical arguments and assume
\beq
 \frac{r_H}{r_P}=1+\ord(\as)\,.
 \label{mg:PDFcounting}
\eeq
For two independently fitted PDF sets this is a power-counting
assumption which does not follow from PDF evolution. Since the
branching probability is itself of $\ord(\as)$, the difference
between the two ratios then contributes only beyond NLO.

In MC@NLO and \Dmatch, {\tt Pythia8} generates the first branching off
an $\clS$ event. In all three variants of \Drmatch, MadGraph7 generates
the first resolved branching, i.e.~the one from which an $\clH$ event
originates (more precisely, that is now classified as a $\clW$ event).
As a result, even if the pair $(H,P)$ is
the same in all three prescriptions (as it is, in the predictions that
will follow), the PDF dependence of the first ISR branching can differ.
This may have more visible consequences in \Drmatch\ w.r.t.~the other
two prescriptions, owing to the fact that the $\clS$ vs $\clH$ split
in \Drmatch\ is vastly different from its analogues in MC@NLO and
\Dmatch. This fact also affects the short-distance cross sections
through the PDF dependence of the ISR Sudakov.
The situation is summarised here:
\begin{center}
  \small
  \setlength{\tabcolsep}{3pt}
  \renewcommand{\arraystretch}{1.22}
  \begin{tabular*}{\linewidth}{@{\extracolsep{\fill}}lccc@{}}
    \toprule
    Contribution & MC@NLO & \Dmatch & \Drmatch \\
    \midrule
    Matrix elements and MC counterterms & $H$ & $H$ & $H$ \\
    Additional matching Sudakov & --- & Tables $\times$ ratio ($H$) &
    $\mgSud$ ($H$ and $P$) \\
    First ISR branching off $\clS$ & $P$ & $P$ & $H$ and $P$ \\
    Subsequent shower & $P$ & $P$ & $P$ \\
    \bottomrule
  \end{tabular*}
\end{center}
In \Dmatch\ the tabulated Sudakov factors are independent of the
PDFs. For each incoming leg they are supplemented by a ratio of
hard-process PDFs evaluated at the stopping and starting scales,
at fixed underlying Born momentum fraction. This ratio enters the
short-distance cross sections.
To see what changes in \Drmatch, let $r_X(q)=f_R^X(q)/f_B^X(q)$,
with $X=H,P$ and the flavours and momentum fractions understood
as in sect.~\ref{sec:impl}. We write
$r_X(\mu_F)=f_R^X(\mu_{F,R})/f_B^X(\mu_{F,B})$.
For positive PDFs, the emitting-leg PDF factors in the first
branching rate, prior to imposing the bound of eq.~(\ref{mg:rate}),
read (see eq.~(\ref{mg:PDF}))
\beqn
 \begin{aligned}
 \text{MC@NLO and \Dmatch}\quad & r_P(q_{ij})\,,\\[3pt]
 \text{\Drmatch}\quad &
 r_H(\mu_F)\,\frac{r_P(q_{ij})}{r_P(\mu_F)}
 = r_P(q_{ij})\,
   \underbrace{\frac{r_H(\mu_F)}{r_P(\mu_F)}}_{\text{residual PDF factor}}\,.
 \end{aligned}
 \label{PDFsHP}
\eeqn
Only in \Drmatch\ does the residual factor enter the first
branching rate and hence the Sudakov exponent. It ensures that
the hard-scale ratio is $r_H(\mu_F)$, as in the MC counterterm.
Thus, for the PDF part of $\lambda_{ij}$ to have the expansion
assumed in eq.~(\ref{mg:expansion}), it suffices that
\beq
 \frac{r_P(q_{ij})}{r_P(\mu_F)}=1+\ord(\as)\,.
 \label{mg:PDFevolution}
\eeq
At fixed scales, away from thresholds and PDF zeros, this follows
from perturbative evolution within a single set and does not
require eq.~(\ref{mg:PDFcounting}).

Having said that, it is not difficult to impose $H=P$; we shall further
comment on this aspect in sect.~\ref{sec:res}.

We finally point out that the \Drmatch\ results which we are going
to report, for the specific aspect of their fraction of negative weights
being drastically reduced w.r.t.~that of standard MC@NLO and \Dmatch\
simulations, benefit significantly from employing folding.
As is known, such a technique is very computationally expensive, and
can hardly be used in mass production of complicated processes; however,
it is very well tested in MadGraph7, and in this preliminary phase
we felt we could solidly trust it. With that being said,
we are not suggesting that the eventual stable version
of \Drmatch\ within MadGraph7 will employ folding; in fact, we
plan on exploiting systematically the Machine-Learning techniques
recently proposed in ref.~\cite{Beccatini:2026jdh}, which have been
shown to be quite capable of achieving performances analogous to
those of folding, for a fraction of the cost.

\subsection{Comparison with ARCANE and MAcNLOPS
\label{sec:rho:comparison}}
Both ARCANE reweighting~\cite{Shyamsundar:2025nzn,Shyamsundar:2025mfw}
and the multiplicative--accumulative matching prescription
MAcNLOPS~\cite{Nason:2021xke} exploit the interplay between
$\clH$ events and the first emission off $\clS$ events.
In this section, we concentrate on this feature, which is
shared with \Drmatch, and compare the various methods in the
context of the toy model of sect.~\ref{sec:toy}, so as to
simplify the technicalities of the discussion. A direct
phenomenological comparison covering the processes of
sect.~\ref{sec:res} is presently unavailable. To the best of
our knowledge, the redistribution of
$\clH$- and $\clS$-event contributions by means of ARCANE
has so far been demonstrated only in $e^+e^-$ collisions,
whereas the only implementation of MAcNLOPS is that of
ref.~\cite{Che:2026mep} for $ZZ$ production in hadronic collisions.
Neither method has therefore been tested in the presence
of competing initial- and final-state QCD radiation in
hadronic collisions (nor in a fully automated framework,
or applied to merged samples).

We set $x_M(z)=z$, and we use the following shorthand notation:
$R=d\sigmaE/dz$, $M=d\sigmaMC/dz$, $H=R-M$, $H_< =\min(H,0)$ and
$H_> =\max(H,0)$. Identifying $R_s$ of ref.~\cite{Nason:2021xke}
with $M$ and writing $\Delta=\Delta(z,1)$, we obtain for the
hardest photon, at $z>z_0$,
\beq
 \begin{aligned}
 \left.\density{\sigma}{z}\right|_{\nlo}
   &=\frac{\Splain}{B}\,\Delta M+H_<+H_>\,,\\
 \left.\density{\sigma}{z}\right|_{\rm MAcNLOPS}
   &=\frac{\Splain}{B}\,\Delta M+\frac{\Splain}{B}\,\Delta H_<+H_>\,,\\
 \left.\density{\sigma}{z}\right|_{\text{\Drmatch}}
   &=\frac{\Stot}{B}\,\Delta M+\Delta H_<+\Delta H_>\,.
 \end{aligned}
 \label{eq-rho-comparison}
\eeq
The second line follows from eq.~(3.1) of ref.~\cite{Nason:2021xke}.
The third, obtained from eq.~(\ref{dSDHS}), is also the result
of \Dmatch\ in this model.
For $c=r$ the same $\min(R,rM)$ occurs in eq.~(4.1) of
ref.~\cite{Nason:2021xke} and in eq.~(\ref{mg:oneSplit}). In the
latter case $r$ drops out of the sum, eq.~(\ref{mg:oneTotal}).

To exhibit the connection between MAcNLOPS and
\Dmatch~\cite{Frederix:2020trv}, let us isolate the terms
proportional to $H_<$ and $H_>$ in eq.~(\ref{eq-rho-comparison}).
Starting from MC@NLO, the two prescriptions effectively make
the replacements
\beq
 \begin{aligned}
  \text{MAcNLOPS}\qquad & H_<+H_>
    \;\longrightarrow\; \frac{\Splain}{B}\,\Delta H_<+H_>\,,\\[4pt]
  \text{\Dmatch}\qquad & H_<+H_>
    \;\longrightarrow\; \Delta H_<+\Delta H_>\,.
 \end{aligned}
 \label{eq-rho-comparison:replacements}
\eeq
In \Dmatch\ the corresponding change of the $\clS$-event weight
is fixed by eqs.~(\ref{eq:S}) and~(\ref{eq:DS}),
\beq
 \Stot-\Splain=\int_0^1 dz\,\big[1-\Delta(z,1)\big]\,H(z)\,.
 \label{eq-rho-comparison:transfer}
\eeq
In the event-rejection prescription of eq.~(3.1) of
ref.~\cite{Nason:2021xke} there is no such compensating term.
Apart from this, in spite of their rather different motivations,
MAcNLOPS and \Dmatch\ share the feature of a Sudakov
suppression of the negative part of the hard-event contribution.
In the former prescription such a suppression arises implicitly
as a consequence of the rejection of showered $\clS$ events.

Consider now the region $R<M$, where the $\clH$ events of both
MC@NLO and \Dmatch\ have negative weights. Setting
$\delta^{(\clS)}=\Splain/B-1$ and recalling eq.~(\ref{delsdef}),
we can write the three spectra of eq.~(\ref{eq-rho-comparison}) as
\beq
 \density{\sigma}{z}=\Delta R+
 \begin{cases}
  (1-\Delta)H+\Delta\,\delta^{(\clS)}M
      & \text{MC@NLO}\,,\\[2pt]
  \Delta\,\delta^{(\clS)}R
      & \text{MAcNLOPS}\,,\\[2pt]
  \Delta\,\dels M
      & \text{\Dmatch\ and \Drmatch}\,.
 \end{cases}
 \label{eq:rho:comparison:sign}
\eeq
In both MAcNLOPS and \Drmatch\ the cancellation of the MC
counterterm leaves the same leading contribution $\Delta R$.
However, the higher-order correction is proportional to $R$ in MAcNLOPS
and to $M$ in \Drmatch. Thus, for $\Splain\geq0$, the MAcNLOPS spectrum is
non-negative, whereas that of \Drmatch\ is negative if and only
if $R/M<-\dels$, in agreement with eq.~(\ref{one:sign2}). This
has implications for both the presence of negative weights, and
the inclusion in the predictions of contributions beyond the
nominal accuracy of the methods.

ARCANE redistributes weights among histories leading to the same
state for subsequent showering\footnote{The treatment of unequal
starting scales proposed in appendix~A.1 of
ref.~\cite{Shyamsundar:2025mfw} is closely related to the veto of
sect.~\ref{sec:two:scales}.}. Applied to MC@NLO, it preserves the first
line of eq.~(\ref{eq:rho:comparison:sign}), including the contribution
$(1-\Delta)H$. It is the passage from MC@NLO to \Dmatch\ that
removes this term. When going from \Dmatch\ to \Drmatch, something
interesting happens.
Denote by $D_\Delta(z)=\Delta[R+\dels M]$ the spectrum in the last line of
eq.~(\ref{eq-rho-comparison}). Since for $x_M(z)=z$ the two
histories have identical subsequent showers, eq.~(\ref{eq:allphoton})
combines their contributions before unweighting. The sum of the
absolute values of the weights per unit $z$ is then $|D_\Delta(z)|$.
By the triangle inequality this is the smallest value compatible
with the \Dmatch\ spectrum.
Thus, in this model, an optimal application of ARCANE to \Dmatch\
can at best reproduce the cancellation achieved by \Drmatch.

Also, what has been said above does not imply equal unweighting
efficiencies for ARCANE and the various MC@NLO prescriptions.
Consider, for example, a sample of \Dmatch\ events
with weights $\pm w_0$ ($w_0>0$), obtained by unweighting the
$\clH$ and $\clS$ contributions separately. For this example
we assume that the integration in eq.~(\ref{eq:SiDdef}) has been
carried out before unweighting the $\clS$ events.
Setting $T=\Delta M\Stot/B$, the two histories at
fixed $z$ occur with frequencies proportional to $|\Delta H|$
and $|T|$, respectively. The optimal ARCANE weight, given by
the mean weight at fixed $z$ (see eq.~(23) of
ref.~\cite{Shyamsundar:2025nzn}), is therefore
\beq
 w_{\rm ARCANE}^*(z)
 = w_0\,\frac{\Delta H+T}{|\Delta H|+|T|}
 = w_0\,\frac{D_\Delta(z)}{|\Delta H|+|T|}\,.
 \label{eq:rho:comparison:unweight}
\eeq
Its absolute value generally depends on $z$. To recover an unweighted
sample one may accept events with probability
$|w_{\rm ARCANE}^*(z)|/w_0$, retaining the sign of the new weight.
With this choice the acceptance is smallest where the relative
cancellation is largest.

Alternatively, one can defer the sole unweighting step until
after the ARCANE reweighting, as suggested in
ref.~\cite{Shyamsundar:2025nzn}\footnote{The fraction of negative
  weights quoted in table~2 of ref.~\cite{Shyamsundar:2025mfw}
  estimates what this fraction would be after unweighting. It does
  not determine the corresponding acceptance probability.}.
In \Drmatch\ the cancellation is already incorporated in the
short-distance cross section; one thus unweights $D_\Delta(z)$
directly. A comparison of the computing costs per unweighted event
would require a study of the respective implementations.

\section{Results\label{sec:res}}
All of the results which follow are relevant to 13~TeV $pp$ collisions.
They have been obtained with MadGraph7~\cite{Argyropoulos:2026dte},
with the showering handled by
{\tt Pythia8}~\cite{Sjostrand:2014zea,Bierlich:2022pfr}.
The settings and run cards for all simulations shown here are available at
\mbox{\url{https://mcatnlo-rho.pages.dev/settings.html}}.
The reference revisions of the codes in sect.~\ref{sec:public} are
MadGraph7~\href{https://github.com/MadGraphTeam/madGraph7/commit/c50580cf93c43f89430d496e60934e60814b7f6e}{\texttt{c50580cf93c4}}
and our modified {\tt Pythia8}~8.318~\href{https://github.com/ValentinHirschi/pythia8/commit/b1e3e6287353872badb82f076dc520ef5a5277ae}{\texttt{b1e3e6287353}}.
For the nominal \Drmatch\ predictions in this section we set
\texttt{deltar\_shower\_start=0}, which is in keeping with the
shower starting scales of sect.~\ref{sec:impl}\footnote{The default
in the revision of MadGraph7 mentioned above is equal to \texttt{1}. The user
is encouraged to test the effects of this setting in his/her own analysis.}.
We work at parton level (i.e.~no hadronisation), with multiple parton
interactions, primordial $\kt$ and QED radiation switched off. For
Higgs production via gluon fusion we use the heavy-top effective theory.

Bottom quarks are treated as massive in $b\bar b$ and $b\bar b Z$
production. For a given process all matching prescriptions use the same
hard-process PDFs. For $b\bar b$, $b\bar b Z$,
$W^+W^-$, $W^+W^-Z$ and $W^+W^-j$ we employ the four-flavour scheme
with massive bottom quarks. For the last three processes, this
choice is consistent with us excluding channels with external bottom quarks
and thus avoid resonant top production. We use the NNPDF4.0 NLO
set~\cite{NNPDF:2021njg} corresponding to $\as^{(5)}(m_Z)=0.118$
(LHAPDF~334700) and its four-flavour running coupling.
For all other processes we use five flavours and the
positive-definite NNPDF2.3 NLO QED set~\cite{Ball:2013hta} with
$\as(m_Z)=0.119$ (LHAPDF~247200).
In both cases we use member~0. The central renormalisation and factorisation
scales for the unmerged samples are both equal to half the sum
of the transverse masses of the final-state particles in the hard
process. For FxFx we use the scales obtained by clustering.
For dijets and all FxFx components the shower uses the
same PDF grid as the hard process, with a lower bound of $2$~GeV
on the light-parton PDF scale in backward evolution. In all other
cases it uses the internal {\tt Pythia8} set~13 (NNPDF2.3 LO QED).
The corresponding choices for the first
resolved emission in \Drmatch\ are given in sect.~\ref{sec:impl}.
In the five-flavour case the hard set has $\as(m_Z)=0.119$, while
the auxiliary shower uses $0.118$. In the formal expansion of
eq.~(\ref{mg:expansion}) we count the difference of these input
couplings as higher order. For further details we refer the reader
to the material listed in sect.~\ref{sec:public}.

The following matching strategies are considered, with their
respective operational conditions:
\begin{itemize}
\item MC@NLO;
\item \Dmatch, shortened as $\Delta$;
\item \Dmatch\ with $2\times2\times1$ Cartesian folding, shortened
as $\Delta^{\text{folding}}$;
\item \Drmatch, without deferred cuts (see sect.~\ref{sec:cuts},
page~\pageref{pg:dcuts}), shortened as $\rho^r$;
\item \Drmatch, without deferred cuts and with $2\times2\times1$
Cartesian folding, shortened as $\rho^{\text{folding}}$;
\item \Drmatch, with deferred cuts and with $4\times4\times2$ folds on
a shifted lattice (see footnote~\ref{ft:shifted}), shortened as $\rho$.
\end{itemize}
All three variants of \Drmatch\ use case~\ccc{} of sect.~\ref{sec:impl}
(see table~\ref{tab:names}). In particular, the $kl$-sum is switched off.
The reason for running the three different versions of \Drmatch\
is that of assessing the impact on the reduction of negative weights
from each successive expected improvement.

Unmerged samples without light Born jets have no jet generation cut.
For unmerged samples with $m\geq1$ light jets at the Born level,
let $j_m$ be the $m$-th hardest jet in $\pt$. In the notation of
sect.~\ref{sec:cuts}, our generation cuts read schematically%
\phantomsection\label{pg:jets}
\beq
 \begin{aligned}
 C & = \big\{\text{inclusive }\kt,\ R=0.7,\ \pt(j_m)>\ptgen\big\},
 &\qquad \ptgen&=5~{\rm GeV}\,,\\
 \Cdef & = \big\{\text{inclusive }\kt,\ R=0.7,\ \pt(j_m)>\ptdef\big\},
 &\qquad \ptdef&=10~{\rm GeV}\,.
 \end{aligned}
 \label{ptgen}
\eeq
We impose no rapidity cut. For dijet production we set
$\ptgen=40$~GeV and $\ptdef=50$~GeV. All six matching prescriptions use
$C_n$ and $C_{n+1}$ in the computation of the weights. Only for
$\rho$ do we further impose the deferred cuts above.
For FxFx we use $\kt$-jet clustering with $R=1$ and
$Q_{\mathrm{merge}}=30\,\mathrm{GeV}$. We impose a lower bound
of $10$~GeV on the smallest of the FxFx renormalisation scales
and, where applicable, on the exclusive $\kt$ resolution scale
for the required jet multiplicity. For the components of the
$\rho$ FxFx samples with non-zero Born jet multiplicity, we lower
the internal bound to $5$~GeV. The deferred cuts $\Cdef$ then
impose the $10$~GeV bound on the same scales evaluated on the
completed event, before the matching veto in the shower.

We denote by $\ptcut$ the jet threshold imposed after showering
(i.e.~at the analysis level). This is done by respecting the hierarchy
$\ptgen\leq\ptdef<\ptcut$ (with $\ptdef$ relevant only to the nominal
selection in $\rho$) since, in order to avoid biasing the analysis,
the generation cuts must be loose enough that the events discarded at
generation contribute negligibly to the observables of interest.
This entails a loss of efficiency, since many of the events
generated will fail the analysis cuts.
The fraction of negative weights at the generation level
is generally larger than that at the analysis level. It is the
latter which enters the estimate of the statistical cost of the
analysis relative to a positive-only generation, according to
eq.~(\ref{fcost}). We specify the analysis cuts below.
Jets of relatively modest hardness can often be obtained
more efficiently as by-products of a merged sample.
From the viewpoint of physics, the definition of a process with jets
at the Born level is probably justified only if such jets have hardness
of the order of at least 100~GeV.

\begin{table}[!tp]
  \centering
  \includegraphics[width=0.95\textwidth]{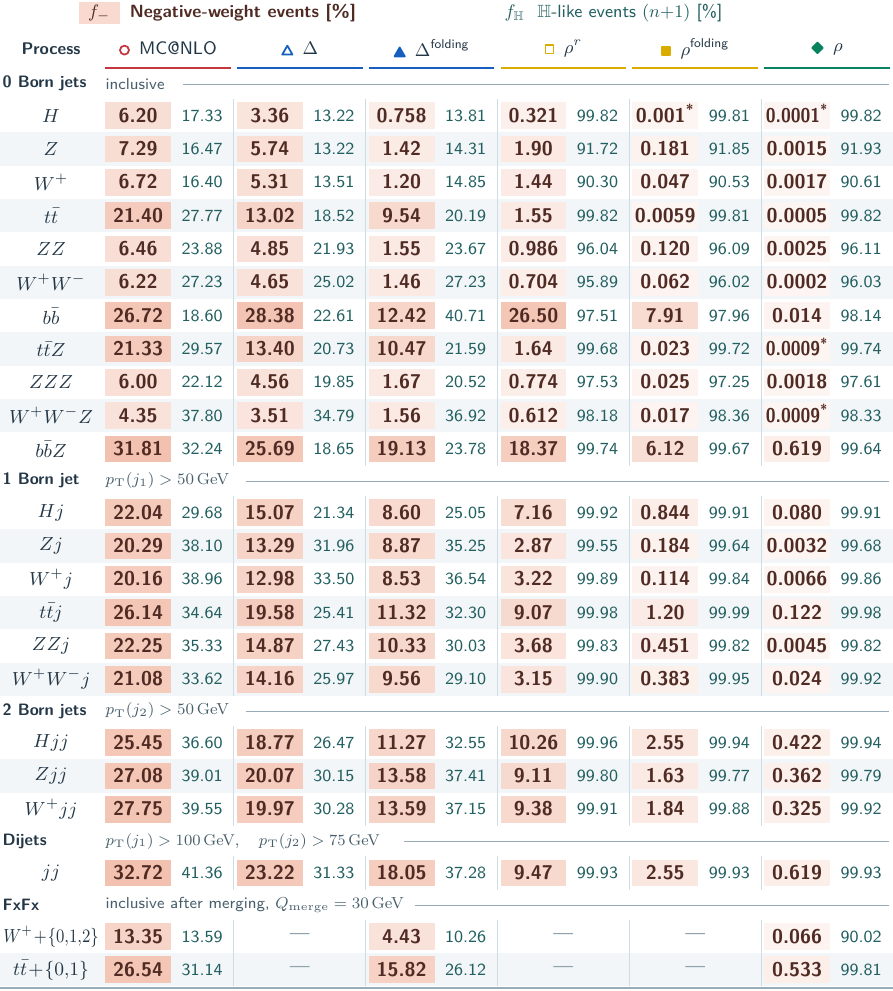}
  \caption{Event fractions after showering, in per cent.
  Dashes indicate unavailable samples. See the text for details.}
  \label{fig:benchmark-table}
\end{table}
Tables~\ref{fig:benchmark-table} and~\ref{fig:cross-section-table}
give the event fractions and cross sections, respectively, for the
same selections after showering. The eleven unmerged samples without
Born-level light jets, including $b\bar b$ and $b\bar b Z$, are
inclusive. For production in association with $m=1$ or 2 light jets
we require $\pt(j_m)>50$~GeV, on $\kt$-jets with
$R=0.7$, and no rapidity cuts, ordered in decreasing $\pt$. For dijets
we require $\pt(j_1)>100$~GeV and $\pt(j_2)>75$~GeV.
The two FxFx samples are inclusive after merging at
$Q_{\rm merge}=30$~GeV.

For each prediction in table~\ref{fig:benchmark-table} we retain the
excess weight of events above the unweighting bound and write
$N_X=\sum_{e\in X}|w_e|$ for all selected events ($X=\mathrm{sel}$),
those with negative weight ($X=-$) or those of type $\clH$
($X=\clH$). An event can contribute to both numerators in
$f_-=N_-/N_{\rm sel}$ and $f_{\clH}=N_{\clH}/N_{\rm sel}$, which
reduce to ratios of event counts for weights of equal magnitude. When
$N_-=0$ we quote, with an asterisk, the percentage corresponding to one
event in the generated sample. This gives an indication of the statistical
sensitivity of the simulation and has no confidence level associated
with it. The two starred entries for inclusive Higgs production
illustrate this convention. Neither sample contains a
negative weight, but we have generated $10^5$ events with
$\rho^{\mathrm{folding}}$ and $10^6$ with $\rho$.
\begin{table}[!tp]
  \centering
  \includegraphics[width=\textwidth]{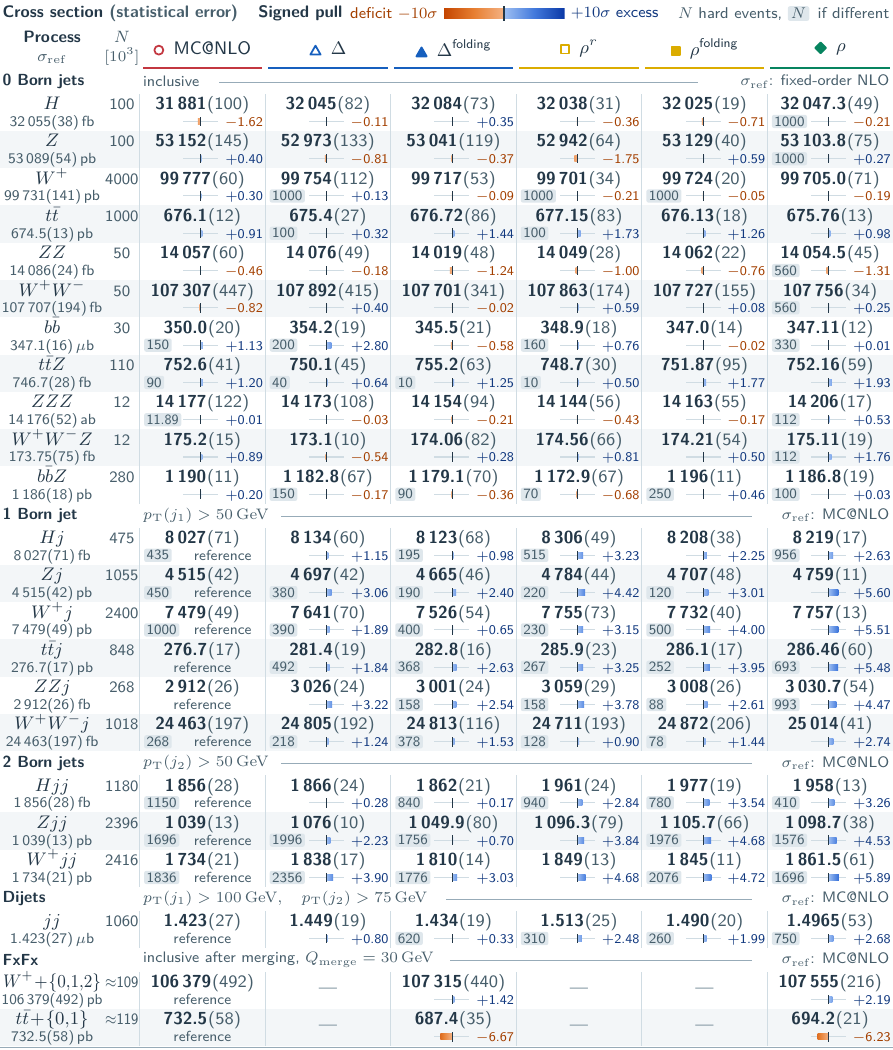}
  \caption{Cross sections and signed pulls.
  Dashes indicate unavailable samples. See the text for details.}
  \label{fig:cross-section-table}
\end{table}
The predominance of $\clS$ events in MC@NLO and \Dmatch\
($f_{\clH}\leq41.36\%$) is reversed in \Drmatch\
($f_{\clH}>90\%$, and at least $99.55\%$ for the ten unmerged
samples with Born-level light jets). The label refers to the event
{\em passed to} {\tt Pythia8}. Thus, an $\clS$ event that branches
in {\tt Pythia8} still counts as $\clS$. In \Drmatch, MadGraph7
combines the first resolved emission off $\clS$ with part of the
hard contribution at the same $(n+1)$-body kinematics.
Both $\mathbb W$ and $\mathbb F$ count as $\clH$
(see sect.~\ref{sec:impl}).

The example of $b\bar b$ production shows how little one can infer
about $f_-$ from $f_{\clH}$ alone. For $\rho^r$,
$\rho^{\mathrm{folding}}$ and $\rho$ we obtain $f_{\clH}=97.51\%$,
$97.96\%$ and $98.14\%$, respectively, while $f_-$ falls from
$26.50\%$ to $7.91\%$ and finally to $0.014\%$. The sign of a
$\mathbb W$ event depends on the sum of the two terms in
eq.~(\ref{mg:W}). Reducing the fluctuations of the $\clS$
contribution by folding can change the sign of this sum even when
the relative populations of the two event classes hardly change.

\begin{table}[!htbp]
  \centering\small
  \setlength{\tabcolsep}{0.018\linewidth}
  \renewcommand{\arraystretch}{1.25}
  \begin{tabular}{@{}l*{4}{r@{\,}r}@{}}
    \toprule
    Method & \multicolumn{2}{c}{$N$} & \multicolumn{2}{c}{Average}
           & \multicolumn{2}{c}{Median} & \multicolumn{2}{c@{}}{Maximum} \\
    \midrule
    MC@NLO                      & 23 & (13) & 18.667 & (14.184) & 21.330 &  (7.290) & 32.720 & (31.810) \\
    $\Delta$                    & 21 & (11) & 13.545 & (10.225) & 13.400 &  (5.310) & 28.380 & (28.380) \\
    $\Delta^{\mathrm{folding}}$ & 23 & (13) &  8.484 &  (6.264) &  9.540 &  (1.670) & 19.130 & (19.130) \\
    $\rho^r$                    & 21 & (11) &  5.817 &  (4.982) &  3.150 &  (1.440) & 26.500 & (26.500) \\
    $\rho^{\mathrm{folding}}$   & 21 & (11) &  1.250 &  (1.319) &  0.184 &  (0.047) &  7.910 &  (7.910) \\
    $\rho$                      & 23 & (13) & 0.1396 & (0.0955) & 0.0066 & (0.0017) &  0.619 &  (0.619) \\
    \bottomrule
  \end{tabular}
  \caption{Negative-weight fractions $f_-$ in per cent. Each of the $N$
    available samples carries equal weight. The results in parentheses
    exclude the ten unmerged samples with Born-level light jets, including
    dijets. Both sets include the two FxFx samples where available.
    We use the quoted values for entries marked with an asterisk and
    omit entries marked with a dash.}
  \label{tab:mcatnlo-negative-fractions}
\end{table}
\begin{table}[!htbp]
  \centering\small
  \setlength{\tabcolsep}{0.018\linewidth}
  \renewcommand{\arraystretch}{1.25}
  \begin{tabular}{@{}l*{4}{r@{\,}r}@{}}
    \toprule
    Method & \multicolumn{2}{c}{$N$} & \multicolumn{2}{c}{Average}
           & \multicolumn{2}{c}{Median} & \multicolumn{2}{c@{}}{Maximum} \\
    \midrule
    MC@NLO                      & 23 & (13) & 3.2864 & (2.5994) & 3.0415 & (1.3705) & 8.3724 & (7.5557) \\
    $\Delta$                    & 21 & (11) & 2.1797 & (1.9782) & 1.8663 & (1.2518) & 5.3485 & (5.3485) \\
    $\Delta^{\mathrm{folding}}$ & 23 & (13) & 1.5361 & (1.4051) & 1.5272 & (1.0703) & 2.6234 & (2.6234) \\
    $\rho^r$                    & 21 & (11) & 1.4277 & (1.4945) & 1.1390 & (1.0602) & 4.5269 & (4.5269) \\
    $\rho^{\mathrm{folding}}$   & 21 & (11) & 1.0584 & (1.0663) & 1.0074 & (1.0019) & 1.4112 & (1.4112) \\
    $\rho$                      & 23 & (13) & 1.0057 & (1.0039) & 1.0003 & (1.0001) & 1.0252 & (1.0252) \\
    \bottomrule
  \end{tabular}
  \caption{Statistical cost $c_i=(1-2f_{-,i})^{-2}$ for the samples
    of table~\ref{tab:mcatnlo-negative-fractions}. We convert each
    percentage to a fraction and compute $c_i$ for each sample before
    taking the average, median and maximum.}
  \label{tab:mcatnlo-negative-costs}
\end{table}
The $\rho$ prescription gives a smaller $f_-$ than MC@NLO in each
of the 23 samples. As can be seen from
table~\ref{tab:mcatnlo-negative-fractions}, the average decreases
from $18.667\%$ to $0.1396\%$ and the median from $21.330\%$ to
$0.0066\%$. For $\rho$ the average thus exceeds the median by more
than a factor of twenty. A few processes account for most of this
difference.

In nine of the eleven inclusive unmerged samples the value quoted
for $\rho$ is at most $0.0025\%$. The exceptions are $b\bar b$
($0.014\%$) and $b\bar b Z$ ($0.619\%$). For the six processes with
one Born-level light jet $f_-$ ranges from $0.0032\%$ to $0.122\%$,
and for $Hjj$, $Zjj$ and $W^+jj$ from $0.325\%$ to $0.422\%$.
Dijets and $b\bar b Z$ share the largest value, $0.619\%$, to the
accuracy quoted. For the FxFx samples we obtain $0.066\%$ for
$W^++\{0,1,2\}$ jets and $0.533\%$ for $t\bar t+\{0,1\}$ jets,
compared with $13.35\%$ and $26.54\%$, respectively, in MC@NLO.

To disentangle the effects of matching and folding we restrict
ourselves to the 21 unmerged samples, common to all six prescriptions.
Without folding, $\rho^r$ gives a smaller $f_-$ than both MC@NLO and
$\Delta$ in every case. With $2\times2\times1$ Cartesian folding,
$\rho^{\mathrm{folding}}$ likewise improves upon $\Delta^{\mathrm{folding}}$
in all 21 cases. Over this common set, folding reduces the average
$f_-$ from $13.545\%$ to $8.328\%$ in \Dmatch\ and from $5.817\%$
to $1.250\%$ in \Drmatch. Thus, even with identical folding, the
average fraction of negative weights is smaller by a factor of
$8.328/1.250\simeq 6.7$ in \Drmatch\ than in \Dmatch.
With $\rho$ the average decreases further, to $0.1244\%$.
In this last step we also change the folding grid,
average over the assignments of trials to the two lists and employ
the ISR control variates of sect.~\ref{sec:impl}. For the ten processes
with Born-level light jets we also impose the deferred cuts $\Cdef$.

For events of equal absolute weight, eq.~(\ref{fcost}) implies that
one must increase the sample size by a factor $c=(1-2f_-)^{-2}$ to
recover the statistical power of a positive-weight sample.
Table~\ref{tab:mcatnlo-negative-costs} gives an average $c$ over
the 23 samples of $3.2864$ for MC@NLO, $1.5361$ for
$\Delta^{\mathrm{folding}}$ and $1.0057$ for $\rho$. Thus, with $\rho$
the average and maximum increases are only $0.57\%$ and $2.52\%$,
respectively. The average drops to $0.39\%$ upon excluding the ten
unmerged samples with Born-level light jets. These estimates concern
the selected events alone. The CPU cost of folding and the loss of
efficiency due to the analysis cuts enter separately. Furthermore,
if events have different absolute weights, as can happen when
combining samples of different multiplicities, $f_-$ alone does
not determine the statistical error. In this case the entries of
table~\ref{tab:mcatnlo-negative-costs} quantify the cost one would
incur at the same $f_-$ with equal absolute weights.
With our cuts, the CPU time per effective selected event is about ten
times larger for $\rho$ than for MC@NLO in inclusive $W^+$
production, but several times smaller in $t\bar t j$ and dijet
production. These estimates include integration, event generation
and showering, and depend on the machines, the folding and the
generation cuts\footnote{Bear in mind that we plan to eventually
replace folding with the machine-learning techniques of
ref.~\cite{Beccatini:2026jdh}, which are much faster.}.

Table~\ref{fig:cross-section-table} gives the number $N$ of generated
hard events in thousands next to the process name. A shaded number
in a cell replaces the value of $N$ for that simulation.
For the two FxFx rows, $N$ is the mean number of hard
events over the three prescriptions, before the matching veto.
We shower each hard event four times at each merging scale. We define
the signed pull as
\mbox{$(\sigma-\sigma_{\rm ref})/\sqrt{\delta^2+\delta_{\rm ref}^2}$},
assuming independent statistical errors on the prediction and its
reference. Pulls in the same row are correlated through their common
reference. They give no measure of the theoretical uncertainties.

For the eleven inclusive unmerged processes the reference is the
fixed-order NLO cross section. In \Drmatch\ the equality of the
total rates follows from eq.~(\ref{mg:norm}) and shower unitarity.
Of the 66 pulls, only one exceeds two in absolute value, namely
that of $\Delta$ in $b\bar b$ production ($+2.80$). For $\rho$ the
largest absolute pull is $1.93$, in $t\bar t Z$ production.
In $H$, $W^+j$ and $W^+W^-j$ production, the matched
and fixed-order calculations omit the same infrared-finite real
channels that cannot be obtained by a QCD branching off the Born.
Their tree-level contribution is below $0.2\%$ of the fixed-order
rate for inclusive $H$ production and for $W^+j$ and $W^+W^-j$
with at least one $\kt$ jet of radius $0.7$ above $20$~GeV.

\begin{figure}[!tp]
  \centering
  \captionsetup{font=small}
  \includegraphics[width=.92\textwidth]{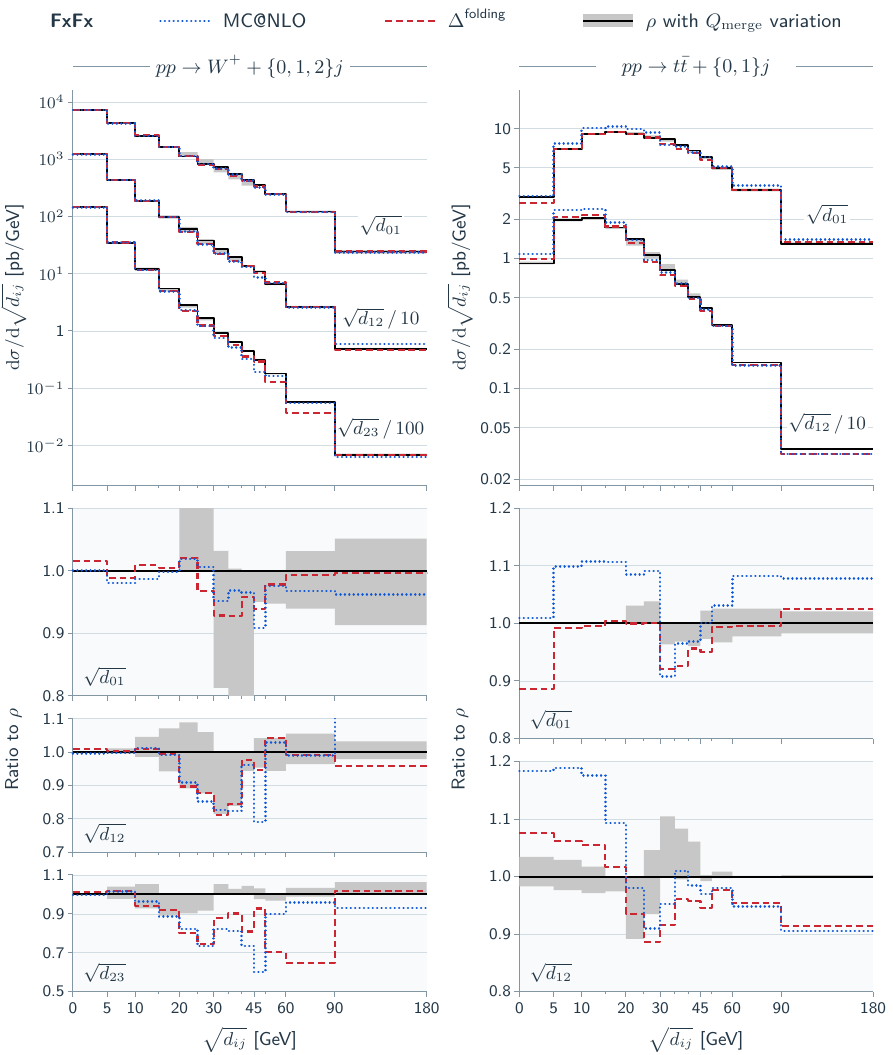}
  \caption{FxFx jet-resolution scales in $pp\to W^++\{0,1,2\}j$
    (left panel) and $pp\to t\bar t+\{0,1\}j$ (right panel).
    The grey bands show the effect of varying $Q_{\rm merge}$
    in the $\rho$ predictions.}
  \label{fig:fxfx-pt}
\end{figure}

For the two FxFx samples we compare with the corresponding merged
MC@NLO predictions. With $\rho$ the $W^+$ rate is $1.1\%$ higher
and the $t\bar t$ rate $5.2\%$ lower, with pulls of $+2.19$ and
$-6.23$, respectively. The deficit in $t\bar t$ production is
also present with $\Delta^{\mathrm{folding}}$ (pull $-6.67$). In fact,
the latter prediction and that of $\rho$ differ by only $6.8$~pb,
with a combined statistical error of $4.1$~pb. We remind the reader
that eq.~(\ref{mg:norm}) has been derived for unmerged samples.
In particular, the relative contributions of the various
multiplicities to a merged rate depend on the efficiencies of the
matching veto. We shall return to this point in connection with
fig.~\ref{fig:fxfx-pt}.

Finally, for the ten unmerged processes with Born-level light jets,
eq.~(\ref{mg:norm}) does not constrain the fraction of events passing
the jet cuts after showering. Here the reference is ordinary MC@NLO
with the same analysis cuts. All five other prescriptions give
larger central values in each of the ten cases. For $\rho$ the
excess ranges from $2.25\%$ for $W^+W^-j$ to $7.35\%$ for $W^+jj$.
Comparing the three \Drmatch\ predictions directly and adding their
statistical errors in quadrature, we find pairwise differences of
at most $1.7$ standard deviations in all ten processes, in spite of
the large differences in $f_-$. Rates at a single choice of cuts
do not suffice to establish how the shapes of the jet spectra differ.

\begin{figure}[tbp]
  \centering
  \includegraphics[width=\textwidth]{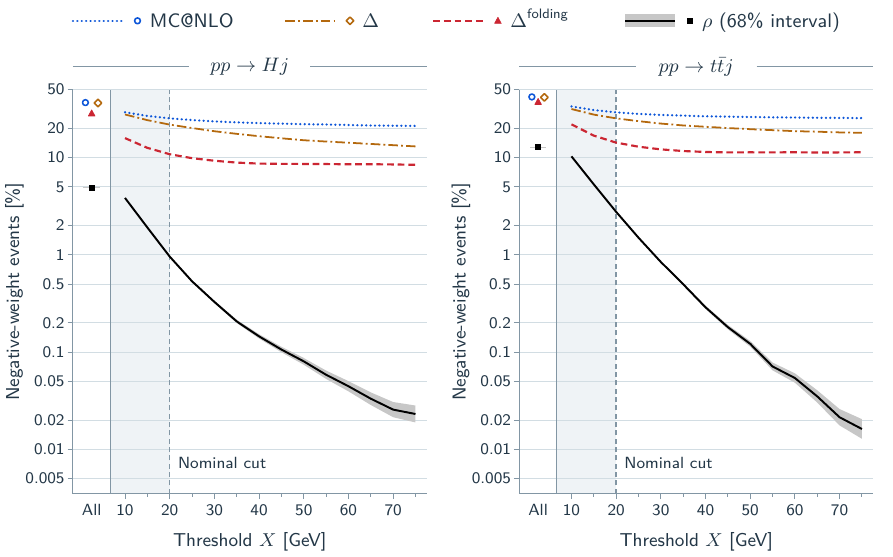}
  \caption{Fraction of negative-weight events after showering in
    $pp\to Hj+X$ (left panel) and $pp\to t\bar t j+X$ (right panel).}
  \label{fig:jet-thresholds}
\end{figure}
\begin{figure}[!th]
  \centering
  \includegraphics[width=\textwidth]{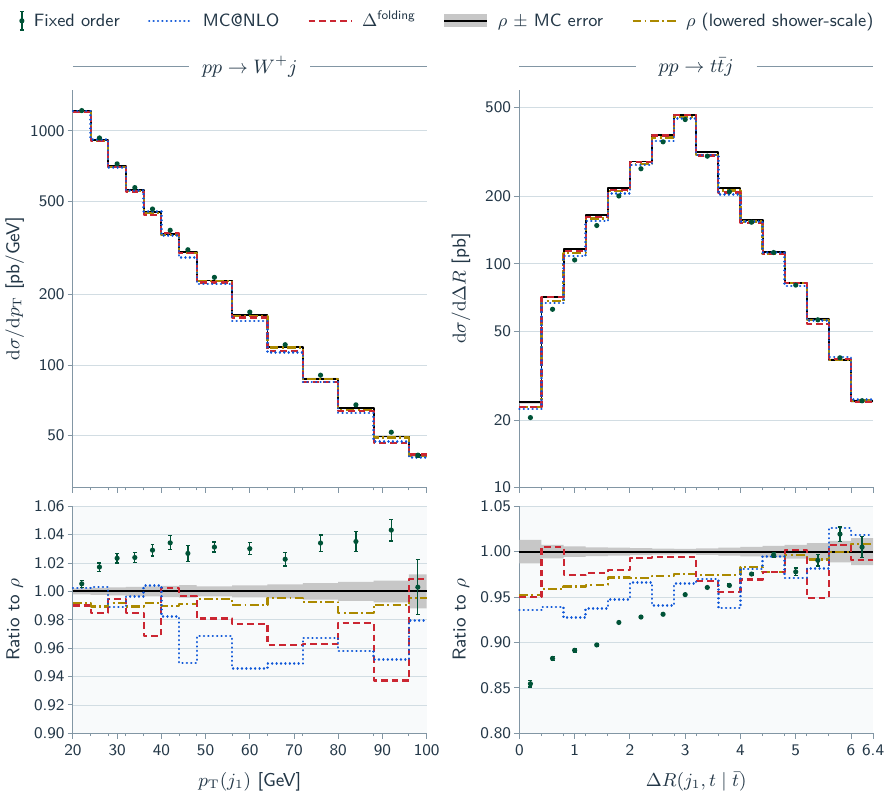}
  \caption{Leading-jet transverse momentum in $pp\to W^+j+X$ (left panel)
    and jet--(anti)top separation in $pp\to t\bar t j+X$ (right panel).}
  \label{fig:wpj-pt}
\end{figure}
\begin{figure}[!th]
  \centering
  \includegraphics[width=\textwidth]{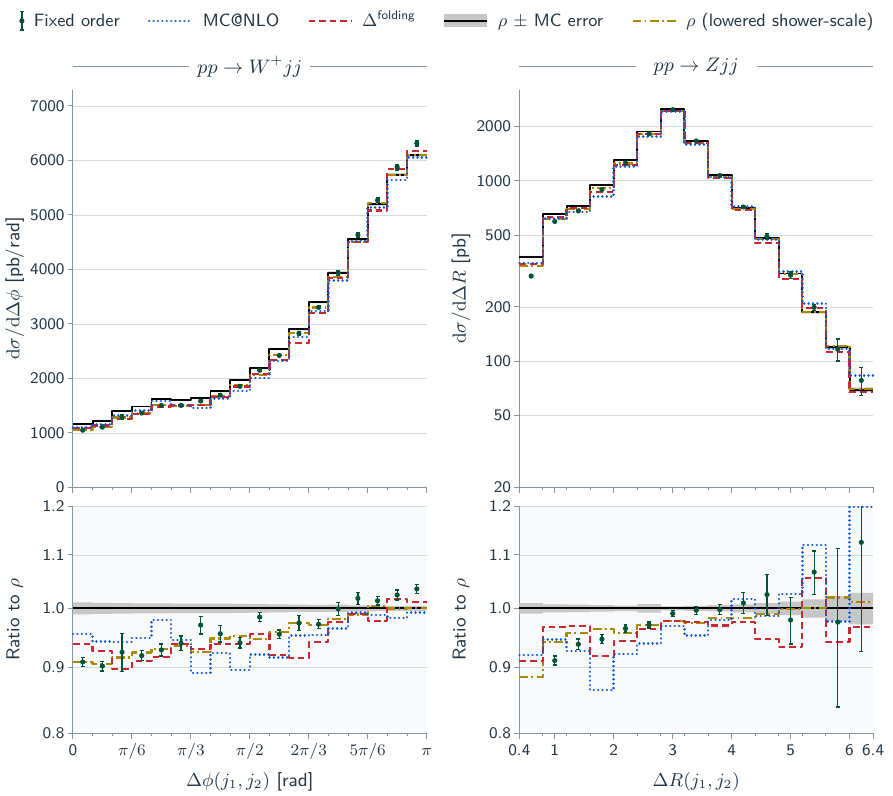}
  \caption{Azimuthal separation of the two leading jets in $pp\to W^+jj+X$
    (left panel) and their distance in the $(\eta,\phi)$ plane in
    $pp\to Zjj+X$ (right panel).}
  \label{fig:wpjj-pt}
\end{figure}

The results for processes which feature Born-level light jets deserve further
attention, for the reasons anticipated on page~\pageref{pg:jets}.
Specifically, for these processes the dependence of the fraction
of negative weights on the hard scale one wants to probe can be
quite different for different matching prescriptions.
In order to document this in fig.~\ref{fig:jet-thresholds} we show
the fraction of negative weights, for two processes representative
of this class, as a function of the threshold $X$ in the analysis
cut $\pt(j_1)>X$, with the same jet definition as in
table~\ref{fig:benchmark-table}. The generation cuts are those
of eq.~(\ref{ptgen}) with $m=1$.
The column marked \textsf{All} in fig.~\ref{fig:jet-thresholds}
includes every event in the corresponding sample, even those
without a reconstructed jet after showering. For $\rho$ all events
in this column have passed the deferred cuts before showering.
At each $X$ we compute
\beq
 f_-(X)=\frac{N_-\big(\pt(j_1)>X\big)}{N_{\rm sel}\big(\pt(j_1)>X\big)}\,,
 \label{res:negativeFraction}
\eeq
so that at $X=50$~GeV we recover the entries of
table~\ref{fig:benchmark-table}.
The dashed vertical lines mark the $20$~GeV threshold used in
the differential studies of figs.~\ref{fig:wpj-pt} and~\ref{fig:wpjj-pt}.
We show the results in the shaded region below this threshold
for diagnostic purposes. The bands give pointwise $68\%$ Wilson intervals.

The striking feature of fig.~\ref{fig:jet-thresholds}
is the steepness of the $\rho$ results relative to those of
MC@NLO, $\Delta$, and $\Delta^{\text{folding}}$. For example, with
$\rho$, upon increasing $X$ from 20 to 50~GeV, $f_-$ decreases from about
$0.96\%$ to $0.080\%$ in $Hj$ production and from about $2.8\%$
to $0.122\%$ in $t\bar t j$ production. The corresponding figures
for $\Delta^{\mathrm{folding}}$ are $10.8\%$ and $8.6\%$, and
$14.2\%$ and $11.3\%$, respectively. Clearly, the gain in statistical
power due to the reduction of $f_-$ has to be balanced against the
loss of efficiency due to increasing the value of \mbox{$X-\ptgen$}.

We stress that here we vary the analysis cut at fixed generation
cuts. In order to assess the bias due to the latter one must vary
them at fixed $X$. In the case of $\rho$ one can also assess the
effect of the deferred cuts directly, by showering the complementary
sample selected by $1-\Cdef$ and computing its signed contribution
to the cross section above $X$, as explained in sect.~\ref{sec:impl}.

\begin{figure}[tbp]
  \centering
  \includegraphics[width=\textwidth]{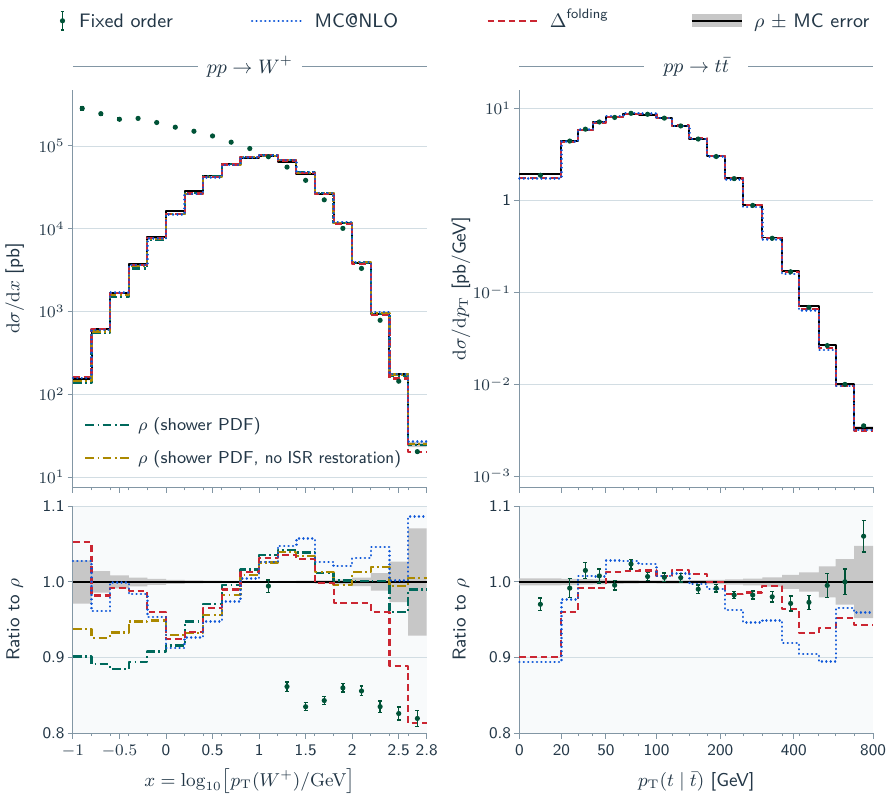}
  \caption{Transverse momentum of the $W^+$ in $pp\to W^++X$ (left panel)
    and the sum of the single-inclusive $t$ and $\bar t$ spectra
    in $pp\to t\bar t+X$ (right panel).}
  \label{fig:wp-tt-pt}
\end{figure}
We now turn to discussing a sample of differential distributions,
characterised by an increasing complexity of the final-state
structure. Figures~\ref{fig:wp-tt-pt}--\ref{fig:wpjj-pt} have the
same layout.
The $\rho$ predictions are shown as solid black histograms,
while MC@NLO and $\Delta^{\text{folding}}$ results correspond to
blue dotted and red dashed histograms, respectively. Fixed-order
results are overlaid as dark-green full circles, together with their
associated statistical uncertainties. Each plot has a main frame,
where we show the absolute differential cross sections, and a lower
inset, where we display the pointwise ratios of the other predictions
to their $\rho$ counterparts. In that inset, a grey band shows the
relative statistical uncertainty of the $\rho$ result, while the
error bars on the fixed-order ratios include only the uncertainty
affecting the numerator. In addition to these results, certain plots display
extra ones, which we shall detail case by case.
    
We start from fig.~\ref{fig:wp-tt-pt}, where we plot the transverse
momentum of the $W^+$ in $pp\to W^++X$ (left panel), differential in
$x=\log_{10}[p_{\mathrm T}(W^+)/\mathrm{GeV}]$, and the sum of the
single-inclusive $t$ and $\bar t$ $\pt$ spectra in $pp\to t\bar t+X$
(right panel), where the horizontal axis is logarithmic in
$p_{\mathrm T}+50\,\mathrm{GeV}$. We keep the $W^+$, $t$ and $\bar t$
stable, and impose no jet cuts at generation or analysis. At fixed
order the $W^+$ spectrum at non-zero $\pt$ is accurate to LO,
and the single-inclusive top spectrum to NLO. Because of this,
the transverse momenta shown for inclusive $W^+$ and $t\bar t$
production play quite different roles in testing the matching.
The $W^+$ has vanishing transverse momentum at the Born level, and
its $\pt$ spectrum therefore probes directly the recoil against QCD
radiation. In contrast, the top and antitop can each have a large
transverse momentum already at the Born level.

For the $W^+$, all three matched predictions exhibit a Sudakov
maximum in the same bin of $d\sigma/dx$, namely the one at
$1.0<x<1.2$. The fixed-order result instead diverges logarithmically
at small $\pt$. The ratios bring out a feature barely visible in the
absolute distributions. Ordinary MC@NLO and $\Delta^{\mathrm{folding}}$
behave very similarly on either side of the maximum. Both lie about
$6$--$9\%$ below $\rho$ at $\pt\simeq 1$--$2.5\,\mathrm{GeV}$,
and $3$--$6\%$ above it at $\pt\simeq 16$--$40\,\mathrm{GeV}$.
Thus, across the peak, the $W^+$ spectrum is slightly softer with
$\rho$ than with either of the other two prescriptions. This effect
is not large, but since it involves directly the region where the shower
resums logarithms of $\pt$ it is worth investigating.

To this end we have re-run $\rho$ employing, for the first ISR
branching, the same PDF dependence as in MC@NLO and $\Delta$,
i.e. by dropping the residual PDF factor in eq.~(\ref{PDFsHP})
and the corresponding ratio on the spectator leg. In a second
re-run we have, in addition, switched off the ISR restoration
and its accompanying subtraction by setting the
ISR restoration profile $\psi_{ij}$ to zero in
eqs.~(\ref{mg:F}) and~(\ref{mg:S}).
The corresponding results are displayed as dark-green and
dark-yellow dot-dashed histograms, respectively.
As discussed in sect.~\ref{sec:MMr}, the change of PDF prescription
affects both the branching rate and the Sudakov exponent of
eq.~(\ref{mg:unit}). Under the assumption of eq.~(\ref{mg:PDFcounting}),
also made for MC@NLO and \Dmatch, one still has
$\lambda_{ij}=1+\ord(\as)$, so that the last equality in
eq.~(\ref{mg:expansion}) holds for the first re-run.
At fixed PDF prescription, switching off the ISR restoration
leaves both $\mgSud$ and the normalisation of eq.~(\ref{mg:norm})
unchanged\footnote{In the second re-run the first-order resolved
density for $q_{ij}>q_0$ is $\mgReal_{ij}-\mgOmega_{ij}$.
As implied in footnote~\ref{ft:isr-cutoff}, NLO accuracy is then
retained up to power corrections in both $q_0$ and $\ptz$.
These corrections need not be small in the bins of
fig.~\ref{fig:wp-tt-pt} that probe recoil momenta of the order of
either cutoff.}.

These two exercises reproduce much of the change of shape across
the maximum. Differences remain, particularly at very small $\pt$.
In the first bin, for example, the result obtained by changing
the first-branching PDF prescription and switching off the ISR
restoration is about $10\%$ below the MC@NLO and
$\Delta^{\mathrm{folding}}$ predictions. We regard these runs
as a means of investigating the sensitivity of the spectrum to
the treatment of the first emission. Which settings are best
phenomenologically is a question we defer to future work.

For the single-inclusive top spectrum the three matched predictions
are generally within a few per cent of one another over the bulk of
the distribution. The first bin, $\pt<20\,\mathrm{GeV}$, is an
exception, with ordinary MC@NLO and $\Delta^{\mathrm{folding}}$
both lying about $10\%$ below $\rho$. It is interesting that
the same ordering is found at large $\pt$. For example, between
420 and 580~GeV the MC@NLO and $\Delta^{\mathrm{folding}}$ results
are about $10\%$ and $6$--$7\%$, respectively, below $\rho$.
Thus, the slight softening observed across the Sudakov peak in
$W^+$ production has no simple analogue in the single-inclusive
top spectrum.

For the processes with $m=1$ or 2 Born-level light jets in
figs.~\ref{fig:wpj-pt} and~\ref{fig:wpjj-pt}, the analysis
selection requires at least $m$ inclusive $\kt$ jets with $R=0.7$
and $\pt\geq 20$~GeV, with no rapidity cut. The jets entering the
observables are then reconstructed with the anti-$\kt$
algorithm~\cite{Cacciari:2008gp}.

In figure~\ref{fig:wpj-pt} we present the leading-jet transverse
momentum in $pp\to W^+j+X$ (left panel), and the jet--(anti)top
\mbox{$\Delta R=\sqrt{(\Delta\eta)^2+(\Delta\phi)^2}$}
pseudorapidity-azimuth separation in $pp\to t\bar t j+X$ (right panel) --
any selected top-pair event contributes both $\Delta R(j_1,t)$ and
$\Delta R(j_1,\bar t)$ to the result. In both analyses
$j_1$ denotes the hardest anti-$k_{\mathrm T}$ jet with $R=0.4$,
$\pt>20$~GeV, and $\abs{\eta}<4.5$. Stable tops are excluded from
clustering. In $W^+j$ production twelve infrared-finite
tree-level $W^+jj$ channels are omitted from the predictions compared
here: with at least one $\kt$ jet of radius $0.7$ and
$\pt>20$~GeV, their tree-level contribution amounts to only
$0.006\%$ of the fixed-order $W^+j$ rate.

In $W^+j$ production, all predictions are relatively close to
each other, spanning a band of roughly $\pm 5\%$ about the
$\rho$ result, with fixed order (the other two MCs) slightly
harder (softer) than $\rho$. On average,
$\Delta^{\mathrm{folding}}$ is closer to $\rho$ than MC@NLO.

As far as $\Delta R(j_1,t\vert\bar t)$ is concerned, the relative
positions of the three showered predictions are analogous to
what we have just seen, with pointwise differences only marginally
larger. Conversely, the fixed-order result exhibits larger
discrepancies w.r.t.~the MCs, notably for \mbox{$\Delta R<\pi$}.
In the first bin, for example, the fixed-order result is about
$15\%$ below $\rho$, while MC@NLO and $\Delta^{\mathrm{folding}}$
are about $6\%$ and $5\%$ below it, respectively. We point out
that values of $\Delta R$ smaller than $\pi$ are already accessible
at the Born level, since the antitop can recoil against the jet
and the top, and vice versa.

In order to investigate the role of subsequent shower emissions,
we have showered the same $\rho$ events again, imposing an
additional upper bound on the shower starting scale $q^F_{ij}$
of $\mathbb F$ events. We take the smallest relative transverse
momentum of any light final-state parton with respect to either
beam or another light parton, retaining the lower bound of
$1$~GeV on the starting scale. As is apparent
from eq.~(\ref{mg:showerDifference}), such a change leaves the
fully inclusive rate invariant by shower unitarity, but can affect
the cross section after cuts. The resulting predictions are shown
as dark-yellow dot-dashed histograms in fig.~\ref{fig:wpj-pt}.
In the case of $\pt(j_1)$ the effect is small, at most about
$1.5\%$. The shift is more pronounced for $\Delta R$, especially
at small separations, where it generally brings $\rho$ marginally
closer to $\Delta^{\mathrm{folding}}$. In the first bin the two results
now agree to within a fraction of a per cent.

Figure~\ref{fig:wpjj-pt} shows the azimuthal separation between the
two leading jets in $pp\to W^+jj+X$ (left panel) and the $\Delta R$
distance between the two leading jets in $pp\to Zjj+X$ (right panel).
As in fig.~\ref{fig:wpj-pt}, the jets entering the observables
are anti-$k_{\mathrm T}$ jets with $R=0.4$, $\pt\ge 20$~GeV,
and $\abs{\eta}<4.5$. The leftmost $Zjj$ bin, $0.4\leq\Delta R<0.8$,
straddles the Born boundary at $0.7$.

The origin of this boundary is worth recalling. At the Born level
two light partons with $0.4<\Delta R<0.7$ give rise to two
anti-$\kt$ jets with $R=0.4$, but to a single $\kt$ jet with
$R=0.7$, irrespective of how hard they are. Such configurations
therefore fail the two-jet requirement with the latter jet
definition. The same observation applies at small $\Delta\phi$
in $W^+jj$ production for sufficiently small $\abs{\Delta\eta}$.
The boundary is therefore part of the event selection. Were one
interested in a prediction subject solely to the anti-$\kt$ cuts,
lowering $\ptgen$ would not suffice, since one would also have
to change the jet definition used at generation.

The relative patterns of the predictions for these two observables
are quite similar, with fixed order, MC@NLO, and
$\Delta^{\mathrm{folding}}$ slightly tilted w.r.t.~$\rho$.
At the lower end of the spectra the differences are typically of
the order of $10\%$. In the first $Zjj$ bin the fixed-order result
is about $23\%$ below $\rho$ and lies outside the range of the
ratio plot. We have also applied the same upper bound on the
shower starting scale of $\mathbb F$ events as in
fig.~\ref{fig:wpj-pt}, here without the $1$~GeV lower bound.
The effect is particularly clear in $W^+jj$ production.
For example, the ratio of the cross section at $\Delta\phi<\pi/3$
to that at $\Delta\phi>2\pi/3$ decreases from about $0.294$ to
$0.272$, to be compared with $0.273$ for $\Delta^{\mathrm{folding}}$.

Finally, in fig.~\ref{fig:fxfx-pt} we display the jet-resolution
scales in FxFx-merged samples, specifically for $pp\to W^++\{0,1,2\}j$
and $pp\to t\bar t+\{0,1\}j$. We remind the reader that such scales,
generically denoted by $\sqrt{d_{ij}}$, mark the transition from
$j$ to $i=j-1$ jets. In this case, we have employed
a $\kt$ algorithm with $R=1$, and cluster all final-state light
coloured partons, without any phase-space restrictions. The merging
employs a central scale $Q_{\mathrm{merge}}=30\,\mathrm{GeV}$, and
the grey bands span the $\rho$ predictions at $Q_{\mathrm{merge}}=20$,
$30$ and $45\,\mathrm{GeV}$. In the upper frames we divide the
$\sqrt{d_{12}}$ and $\sqrt{d_{23}}$ densities by 10 and 100,
respectively, for the sake of visibility. The horizontal coordinate is
$\ln[1+\sqrt{d_{ij}}/(20\,\mathrm{GeV})]$.

In order to compare the predictions in the vicinity of the central
merging scale, it is instructive to integrate each of the spectra
of fig.~\ref{fig:fxfx-pt} between 20 and 40~GeV. In $W^+$ production
the MC@NLO and $\Delta^{\mathrm{folding}}$ results for $\sqrt{d_{01}}$
differ from $\rho$ by at most $3\%$. For $\sqrt{d_{12}}$ and
$\sqrt{d_{23}}$, on the other hand, both lie below $\rho$, by
about $13\%$ and $20\%$, respectively. Differences in individual
bins can be significantly larger. For example, in the range
$45<\sqrt{d_{23}}/{\rm GeV}<50$ the MC@NLO result is about $40\%$
below $\rho$. In $t\bar t$ production the differences between the
integrals over the same 20--40~GeV range are at most $8\%$, partly
owing to compensations on either side of $Q_{\rm merge}$ in the
case of the MC@NLO prediction for $\sqrt{d_{01}}$.

The fact that MC@NLO and $\Delta^{\mathrm{folding}}$ exhibit
very similar departures from $\rho$ for the second and third
jet-resolution scales in $W^+$ production deserves further
investigation; having said that, we are aware of the fact that
we have not attempted to fully align the FxFx merging prescriptions
for starting scale choices across the three merged simulations.
We stress that when choosing
consistent shower starting scales for individual processes
with fixed multiplicities we have found agreement among the
three matching prescriptions (see figs.~\ref{fig:wpj-pt}
and~\ref{fig:wpjj-pt}), implying that any residual differences
are very likely to stem from the merging prescription.
For the $W^+$ rate integrated over $20<\sqrt{d_{12}}/{\rm GeV}<40$,
varying $Q_{\rm merge}$ alone in $\rho$ gives a band comparable in
size to the spread among the three predictions; differences of this
size are thus to be expected.

\section{Conclusions and outlook\label{sec:concl}}
In this work we have reconsidered the MC@NLO and \Dmatch\ matching
formalisms, with an emphasis on the role of events with negative weights
that they generate. Building upon \Dmatch, we have defined a
new procedure that we have called \Drmatch, which reduces
to essentially zero the fractions of negative weights. We have
automated it within the MadGraph7 framework, and tested it on a large
set of hadronic processes.

The fundamental observation is that two contributions treated in
MC@NLO and \Dmatch\ as belonging to different event samples can be
combined at identical kinematics before unweighting. This fact
has three interesting implications: {\em a)} the mechanism responsible
for the reduction of negative weights is perturbative and can be
understood analytically in toy models; {\em b)} positivity emerges
naturally under typical perturbative conditions, without being
imposed as a constraint;
{\em c)} the procedure admits an exact formulation as a
reshuffling of \Dmatch, although the current MadGraph7
implementation introduces further approximations, whose effects
are beyond the nominal NLO accuracy under the conditions
discussed explicitly in sect.~\ref{sec:impl}.
Furthermore, the exact formulation preserves the logarithmic
accuracy of \Dmatch\ for all observables for which the latter
has been established. This feature makes it particularly
attractive in the context of NLL and NNLL parton showers.

The core of the results can be understood at a glance from
tables~\ref{tab:mcatnlo-negative-fractions}
and~\ref{tab:mcatnlo-negative-costs}. The average (median) fraction of
negative weights is equal to $18.67\%$ ($21.33\%$) in MC@NLO, and
is reduced to $0.14\%$ ($0.007\%$) in \Drmatch; this implies that
the average statistical cost equals $3.29$ in MC@NLO, but becomes
equal to $1.006$ in \Drmatch. The improvement is also extremely
significant w.r.t.~the performance of \Dmatch.

From the physics viewpoint, the results for inclusive rates provide a
successful test of correct NLO normalisation. Likewise, differential
predictions exhibit generally satisfactory agreement with their
benchmark references. Some of the most evident discrepancies w.r.t.~the
latter occur in shower-dominated regions;
those discrepancies never exceed the typical range of uncertainties
associated with parton-shower settings, and indeed we have shown in
a few explicit cases how a simple change of input parameters could
entirely absorb them, without any changes to the fraction of
negative weights in the hard-event samples. Having said that, some features
observed in FxFx merging, particularly for higher jet-resolution
scales, will be the subject of further investigations. However, it
appears that the fundamentals of the method for its use within
FxFx merging are solid: this gives one an effective way out of the
necessity of defining processes with Born-level jets, which at best
entails a loss of efficiency -- conversely, tested on $W+$jets and
$t\bar{t}+$jets, \Drmatch\ has led to extremely small fractions of
negative weights (equal to $0.07\%$ and $0.5\%$ respectively).

On the short-term horizon, three directions of development stand out:
firstly, the increase of computational efficiency, which we believe
will mostly result from replacing folding with machine-learning
methods, already established elsewhere; secondly, understanding
how to bypass certain working solutions, implemented by AI agents,
associated with the handling of the shower phase; and thirdly,
the pursuit of alternative solutions (such as the $kl$-sum) which
are seen to work well in the toy models, but lack practical
QCD implementations.

We salute the performance of the AI agents, which enabled us to
complete this project in less than two weeks -- working a few
hours on Christmas Day was one of the (unintended?) consequences.

For the processes and selections studied here, our results
suggest that the problem of negative weights in MC@NLO simulations
can, for all practical purposes, be reduced to one of computational
efficiency. The challenge is to achieve the performance documented
here at a cost compatible with large-scale event production, while
further improving the consistency of the matching with the
underlying parton shower.

\medskip
\noindent{\bf Acknowledgments.}
V.H. acknowledges support from the Swiss
National Science Foundation under grant PCEFP2\_203335.
The numerical work in this publication was facilitated by the UBELIX
cluster from the University of Bern.
S.F.~thanks the CERN TH Division for hospitality and technical support
during the course of this work, and is grateful to P.~Torrielli for
discussions.

\phantomsection
\addcontentsline{toc}{section}{References}
\bibliographystyle{JHEP}
\bibliography{mcatnlorho}
\end{document}